\RequirePackage{fix-cm}
\documentclass[%
 reprint,
superscriptaddress,
 amsmath,amssymb,
 aps,
prb,
]{revtex4-2}
\usepackage{graphicx}
\usepackage{tikz}
\usetikzlibrary{positioning,shapes.geometric,arrows.meta,calc,backgrounds}
\usepackage[colorlinks=true,linkcolor=blue,allcolors=blue]{hyperref}
\usepackage{microtype}
\usepackage{bbm}
\usepackage{physics}
\usepackage{xcolor}

\newcommand{\FF}{\mathcal{F}}
\newcommand{\ZZ}{\mathcal{Z}}
\newcommand{\id}{\mathbbm{1}}
\renewcommand{\op}{\operatorname{op}}

\DeclareMathOperator*{\poly}{poly}

\definecolor{tenfill}{RGB}{198,221,242}
\definecolor{tenedge}{RGB}{33,84,140}
\definecolor{zfill}{RGB}{150,190,226}
\definecolor{zedge}{RGB}{21,58,102}
\definecolor{msgfill}{RGB}{223,196,230}
\definecolor{msgedge}{RGB}{96,32,112}
\definecolor{varedge}{RGB}{70,74,80}
\definecolor{bondcol}{RGB}{40,48,58}
\definecolor{physcol}{RGB}{120,124,130}
\definecolor{opmaroon}{RGB}{238,211,216}
\tikzset{
  ten/.style   ={draw=tenedge, line width=1.4pt, circle, fill=tenfill,
                 minimum size=0.8cm, inner sep=0pt, font=\footnotesize},
  bra/.style   ={ten},
  zten/.style  ={ten, draw=zedge, fill=zfill},
  fac/.style   ={ten, minimum size=0.78cm},
  var/.style   ={draw=varedge, line width=1.3pt, rectangle, rounded corners=1.5pt,
                 fill=white, minimum size=0.46cm, inner sep=1.5pt, font=\footnotesize},
  msg/.style   ={draw=msgedge, line width=1.4pt, fill=msgfill, isosceles triangle,
                 isosceles triangle apex angle=45, minimum height=0.55cm, inner sep=1.5pt},
  bond/.style  ={draw=bondcol, line width=1.7pt},
  phys/.style  ={draw=physcol, line width=1.7pt, densely dotted},
  idx/.style   ={font=\footnotesize, inner sep=1.5pt},
  physidx/.style={idx, text=physcol},
  msgidx/.style={idx, text=msgedge},
  hole/.style  ={draw=bondcol!35, line width=1.1pt, densely dashed, circle,
                 minimum size=0.8cm, inner sep=0pt},
}

\definecolor{regcol}{RGB}{232,160,60}
\definecolor{eregcol}{RGB}{205,45,45}
\definecolor{loopred}{RGB}{200,40,40}
\tikzset{
  sz/.style  ={zten, minimum size=0.5cm, line width=1.2pt},
  sm/.style  ={msg, minimum height=0.31cm, line width=1pt, inner sep=0.8pt},
  sb/.style  ={bond, line width=1.4pt},
  pregion/.style={draw=regcol, line width=1pt, fill=regcol, fill opacity=0.13, rounded corners=6pt},
  ptitle/.style={font=\small\bfseries, anchor=south},
  psub/.style  ={font=\footnotesize, text=black!70, align=center},
  pflow/.style ={-{Stealth[length=3mm]}, line width=1.2pt, draw=black!55},
  pflowlab/.style={font=\footnotesize, text=black!70, fill=white, inner sep=1.5pt, align=center},
}
\tikzset{
  exc/.style ={draw=loopred, line width=1.7pt},
  proj/.style={draw=loopred, line width=1.4pt, fill=loopred!20, rectangle, rounded corners=1.5pt,
               minimum size=0.32cm, inner sep=0pt},
}
\definecolor{rulecol}{RGB}{166,176,184}
\tikzset{
  fr math/.style ={font=\normalfont\fontsize{10.2}{12}\selectfont},
  fr label/.style={font=\normalfont\fontsize{8.1}{9.3}\selectfont},
  fr tiny/.style ={font=\normalfont\fontsize{7.4}{8.4}\selectfont},
  fr tick/.style ={font=\normalfont\fontsize{7.5}{8}\selectfont},
  fr tag/.style  ={font=\normalfont\bfseries\fontsize{7.5}{8}\selectfont},
  fr leg/.style  ={draw=bondcol, line width=.58pt},
  fr fused/.style={draw=bondcol, line width=1.65pt},
  fr flow/.style ={->, draw=bondcol, line width=.8pt},
  fr site/.style ={draw=zedge, fill=zfill, line width=.9pt},
  fr card/.style ={draw=rulecol, line width=.55pt, rounded corners=2pt},
  pics/fr plane/.style={code={%
    \path[draw=zedge, fill=tenfill, line width=.75pt]
      (-.38,-.11)--(.19,-.11)--(.38,.11)--(-.19,.11)--cycle;}},
  pics/fr message/.style={code={%
    \path[draw=msgedge, fill=msgfill, line width=.9pt]
      (-.125,-.105)--(.125,0)--(-.125,.105)--cycle;}},
  pics/fr projector/.style={code={%
    \path[draw=loopred, fill=loopred!20, line width=.85pt, rounded corners=.7pt]
      (-.065,-.065) rectangle (.065,.065);}},
}
\tikzset{
  mpa/.style={circle, draw=msgedge, line width=1pt, fill=msgfill, minimum size=0.26cm, inner sep=0pt},
  mpc/.style={circle, draw=msgedge, line width=0.9pt, fill=white, minimum size=0.17cm, inner sep=0pt},
  chib/.style={draw=msgedge, line width=1.3pt},
  dualln/.style={draw=msgedge!45, line width=0.8pt, densely dashed},
}
\newcommand{\mpring}[4]{%
  \foreach \n/\dx/\dy in {E/1/0, N/0/1, W/-1/0, S/0/-1}
    \node[mpa] (#4\n) at (#1+\dx*#3, #2+\dy*#3) {};
  \foreach \n/\dx/\dy in {NE/1/1, NW/-1/1, SW/-1/-1, SE/1/-1}
    \node[mpc] (#4\n) at (#1+\dx*#3, #2+\dy*#3) {};
  \begin{scope}[on background layer]
    \draw[chib] (#4NE) -- (#4N) -- (#4NW) -- (#4W) -- (#4SW) -- (#4S) -- (#4SE) -- (#4E) -- (#4NE);
  \end{scope}}
\newcommand{\hmsgs}[3]{%
  \draw[sb] (#1+0.25,#2) -- (#1+0.48,#2);
  \draw[sb] (#1+#3-0.25,#2) -- (#1+#3-0.48,#2);
  \node[sm, shape border rotate=180, anchor=apex] at (#1+0.38,#2) {};
  \node[sm, shape border rotate=0,   anchor=apex] at (#1+#3-0.38,#2) {};}
\newcommand{\vmsgs}[3]{%
  \draw[sb] (#1,#2-0.25) -- (#1,#2-0.48);
  \draw[sb] (#1,#2-#3+0.25) -- (#1,#2-#3+0.48);
  \node[sm, shape border rotate=90,  anchor=apex] at (#1,#2-0.38) {};
  \node[sm, shape border rotate=270, anchor=apex] at (#1,#2-#3+0.38) {};}
\tikzset{msgpair/.style={msg, minimum height=0.24cm, line width=1pt, inner sep=0.8pt}}
\newcommand{\hmsgpair}[2]{%
  \draw[bond] (#1.east) -- ([xshift=0.22cm]#1.east);
  \draw[bond] (#2.west) -- ([xshift=-0.22cm]#2.west);
  \node[msgpair, shape border rotate=180, anchor=apex] at ([xshift=0.08cm]#1.east) {};
  \node[msgpair, shape border rotate=0,   anchor=apex] at ([xshift=-0.08cm]#2.west) {};}
\newcommand{\vmsgpair}[2]{%
  \draw[bond] (#1.south) -- ([yshift=-0.22cm]#1.south);
  \draw[bond] (#2.north) -- ([yshift=0.22cm]#2.north);
  \node[msgpair, shape border rotate=90,  anchor=apex] at ([yshift=-0.08cm]#1.south) {};
  \node[msgpair, shape border rotate=270, anchor=apex] at ([yshift=0.08cm]#2.north) {};}

\begin{document}

\title{Belief Propagation for Tensor Networks: A Free Energy Perspective}

\author{Joseph Tindall}
\email{jtindall@flatironinstitute.org}
\affiliation{Center for Computational Quantum Physics, Flatiron Institute, New York, NY 10010, USA}
\author{Johnnie Gray}
\affiliation{Division of Chemistry and Chemical Engineering, California Institute of Technology, Pasadena, CA 91125, USA}
\author{Siddhant Midha}
\affiliation{Princeton Quantum Initiative, Princeton University, Princeton, NJ 08544, USA}
\author{Matthew T. Fishman}
\affiliation{Center for Computational Quantum Physics, Flatiron Institute, New York, NY 10010, USA}
\author{Michael P. Zaletel}
\affiliation{Department of Physics, University of California, Berkeley, CA 94720, USA}
\affiliation{Materials Sciences Division, Lawrence Berkeley National Laboratory, Berkeley, CA 94720, USA}
\author{Dmitry A. Abanin}
\affiliation{Princeton Quantum Initiative, Princeton University, Princeton, NJ 08544, USA}
\affiliation{Department of Physics, Princeton University, Princeton, NJ 08544, USA}
\affiliation{Google Quantum AI, Mountain View, CA 94043, USA}
\author{Garnet Kin-Lic Chan}
\affiliation{Division of Chemistry and Chemical Engineering, California Institute of Technology, Pasadena, CA 91125, USA}
\author{E. Miles Stoudenmire}
\affiliation{Center for Computational Quantum Physics, Flatiron Institute, New York, NY 10010, USA}

\date{\today}

\begin{abstract}
Belief propagation (BP), long a workhorse of statistical inference and error correction, has emerged as a powerful tool for contracting and optimizing tensor networks. In this Perspective we present tensor network BP and its extensions from a single viewpoint: the region-based approximation of the free energy $\FF = -\log \ZZ$ associated with a tensor network. BP makes the simplest such approximation, the Bethe free energy, stationary. Its stationary point then provides the environments, gauges and gate updates at the heart of many practical tensor network algorithms used for quantum simulation. Building the free energy from larger regions opens up two routes beyond the Bethe approximation. One makes the corresponding enlarged free energy stationary, giving generalized message passing procedures within which algorithms such as CTMRG can be formulated. The other route evaluates the larger-region free energy at the BP messages, giving loop and cluster corrections whose convergence can, under suitable conditions, be rigorously established. We survey applications to quantum dynamics and to the equilibrium physics of challenging quantum models, and close with our outlook on the open problems and opportunities in the fields of many-body physics, quantum computation, error correction and statistical physics.
\end{abstract}

\maketitle

\section{Introduction}

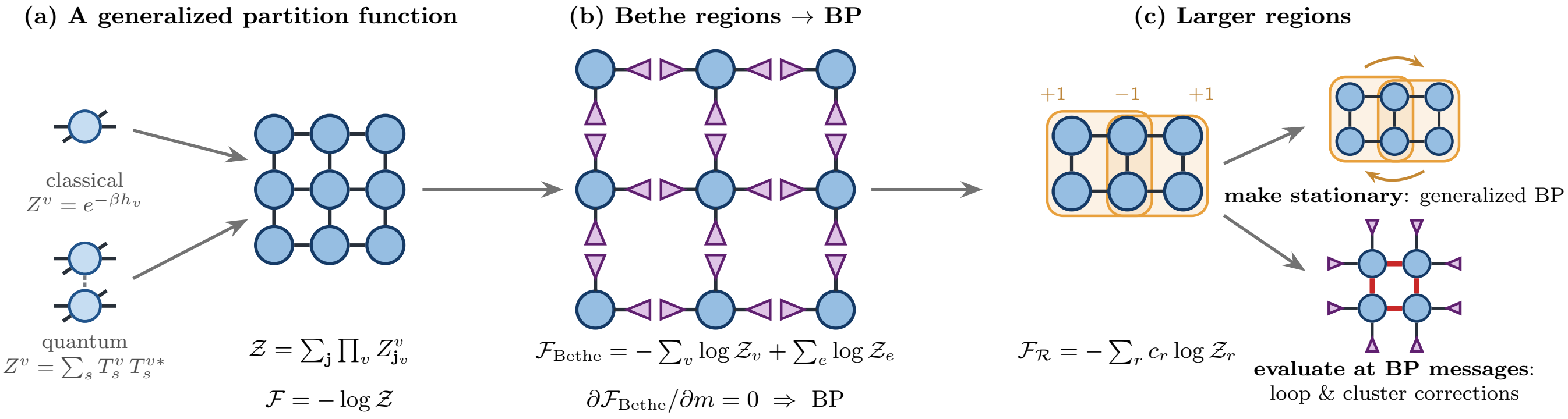
\begin{figure*}
\centering
\resizebox{\textwidth}{!}{%
\begin{tikzpicture}
\node[ptitle] at (1.0,2.05) {(a) A generalized partition function};
\begin{scope}[shift={(-1.1,0.85)}]
  \node[ten, minimum size=0.42cm, line width=1.1pt] (cl) at (0,0) {};
  \foreach \a/\l in {0/0.42,180/0.42,35/0.36,215/0.36} \draw[sb] (cl.\a) -- ($(cl)+(\a:\l)$);
  \node[psub, anchor=north] at (0,-0.5) {classical\\$Z^{v} = e^{-\beta h_{v}}$};
\end{scope}
\begin{scope}[shift={(-1.1,-1.25)}]
  \node[ten, minimum size=0.42cm, line width=1.1pt] (kt) at (0,0.32) {};
  \node[ten, minimum size=0.42cm, line width=1.1pt] (bt) at (0,-0.32) {};
  \draw[phys, line width=1.2pt] (kt) -- (bt);
  \foreach \n in {kt,bt}
    \foreach \a/\l in {0/0.42,180/0.42,35/0.36,215/0.36} \draw[sb] (\n.\a) -- ($(\n)+(\a:\l)$);
  \node[psub, anchor=north] at (0,-0.6) {quantum\\$Z^{v} = \sum_{s} T^{v}_{s}\,T^{v*}_{s}$};
\end{scope}
\begin{scope}[shift={(2.2,0)}]
  \foreach \r in {0,1,2} \foreach \c in {0,1,2}
    \node[sz] (a\r\c) at (0.75*\c-0.75,0.75-0.75*\r) {};
  \foreach \r in {0,1,2} { \foreach \c [evaluate=\c as \cn using int(\c+1)] in {0,1} {
    \draw[sb] (a\r\c) -- (a\r\cn); } }
  \foreach \c in {0,1,2} { \foreach \r [evaluate=\r as \rn using int(\r+1)] in {0,1} {
    \draw[sb] (a\r\c) -- (a\rn\c); } }
  \node at (0,-2.2) {$\ZZ = \sum_{\mathbf{j}}\prod_{v} Z^{v}_{\mathbf{j}_{v}}$};
  \node at (0,-2.85) {$\FF = -\log \ZZ$};
\end{scope}
\draw[pflow] (-0.45,0.8) -- (1.1,0.4);
\draw[pflow] (-0.45,-1.2) -- (1.1,-0.4);
\begin{scope}[shift={(7.4,0)}]
  \node[ptitle] at (0,2.05) {(b) Bethe regions $\to$ BP};
  \def\d{1.62}
  \foreach \r in {0,1,2} \foreach \c in {0,1,2}
    \node[sz] (b\r\c) at (\d*\c-\d,\d-\d*\r) {};
  \foreach \r in {0,1,2} { \foreach \c in {0,1} {
    \pgfmathsetmacro{\x}{\d*\c-\d}\pgfmathsetmacro{\y}{\d-\d*\r}
    \hmsgs{\x}{\y}{\d} } }
  \foreach \c in {0,1,2} { \foreach \r in {0,1} {
    \pgfmathsetmacro{\x}{\d*\c-\d}\pgfmathsetmacro{\y}{\d-\d*\r}
    \vmsgs{\x}{\y}{\d} } }
  \node at (0,-2.2) {$\FF_{\rm Bethe} = -\sum_{v}\log \ZZ_{v} + \sum_{e}\log \ZZ_{e}$};
  \node at (0,-2.85) {$\partial \FF_{\rm Bethe}/\partial m = 0 \;\Rightarrow\;$ BP};
\end{scope}
\begin{scope}[shift={(12.6,0)}]
  \node[ptitle] at (1.9,2.05) {(c) Larger regions};
  \def\d{0.75}
  \foreach \r in {0,1} \foreach \c in {0,1,2}
    \node[sz] (c\r\c) at (\d*\c-\d+0.35,0.5*\d-\d*\r+0.35) {};
  \foreach \r in {0,1} { \foreach \c [evaluate=\c as \cn using int(\c+1)] in {0,1} {
    \draw[sb] (c\r\c) -- (c\r\cn); } }
  \foreach \c in {0,1,2} { \draw[sb] (c0\c) -- (c1\c); }
  \begin{scope}[on background layer]
    \draw[pregion] ($(c00)+(-0.33,0.33)$) rectangle ($(c11)+(0.33,-0.33)$);
    \draw[pregion] ($(c01)+(-0.27,0.27)$) rectangle ($(c12)+(0.33,-0.33)$);
  \end{scope}
  \node[font=\scriptsize, text=regcol!80!black] at ($(c00)+(-0.25,0.55)$) {$+1$};
  \node[font=\scriptsize, text=regcol!80!black] at ($(c02)+(0.25,0.55)$) {$+1$};
  \node[font=\scriptsize, text=regcol!80!black] at ($(c01)+(0,0.55)$) {$-1$};
  \node at (0.35,-2.2) {$\FF_{\mathcal{R}} = -\sum_{r} c_{r}\log \ZZ_{r}$};
\end{scope}
\draw[pflow] (14.25,0.35) -- (15.35,0.85);
\draw[pflow] (14.25,-0.35) -- (15.35,-1.1);
\begin{scope}[shift={(16.55,0.95)}]
  \def\d{0.6}
  \foreach \r in {0,1} \foreach \c in {0,1,2}
    \node[sz, minimum size=0.36cm, line width=1pt] (g\r\c) at (\d*\c-\d,0.5*\d-\d*\r) {};
  \foreach \r in {0,1} { \foreach \c [evaluate=\c as \cn using int(\c+1)] in {0,1} {
    \draw[sb, line width=1.1pt] (g\r\c) -- (g\r\cn); } }
  \foreach \c in {0,1,2} { \draw[sb, line width=1.1pt] (g0\c) -- (g1\c); }
  \begin{scope}[on background layer]
    \draw[pregion] ($(g00)+(-0.27,0.27)$) rectangle ($(g11)+(0.25,-0.27)$);
    \draw[pregion] ($(g01)+(-0.22,0.22)$) rectangle ($(g12)+(0.27,-0.27)$);
  \end{scope}
  \draw[-{Stealth[length=2mm]}, line width=1.1pt, draw=regcol!85!black] ($(g00)+(0.2,0.4)$) to[bend left=30] ($(g02)+(-0.2,0.4)$);
  \draw[-{Stealth[length=2mm]}, line width=1.1pt, draw=regcol!85!black] ($(g12)+(-0.2,-0.4)$) to[bend left=30] ($(g10)+(0.2,-0.4)$);
  \node[psub, text=black] at (0,-1.05) {\textbf{make stationary}: generalized BP};
\end{scope}
\begin{scope}[shift={(16.55,-1.3)}]
  \def\d{0.6}
  \node[sz, minimum size=0.36cm, line width=1pt] (p1) at (-0.3,0.3) {};
  \node[sz, minimum size=0.36cm, line width=1pt] (p2) at (0.3,0.3) {};
  \node[sz, minimum size=0.36cm, line width=1pt] (p3) at (-0.3,-0.3) {};
  \node[sz, minimum size=0.36cm, line width=1pt] (p4) at (0.3,-0.3) {};
  \draw[line width=2pt, loopred] (p1) -- (p2) -- (p4) -- (p3) -- (p1);
  \foreach \p/\a/\r in {p1/90/270, p1/180/0, p2/90/270, p2/0/180, p3/270/90, p3/180/0, p4/270/90, p4/0/180}
    { \draw[sb, line width=1.1pt] (\p.\a) -- ($(\p)+(\a:0.45)$);
      \node[sm, minimum height=0.18cm, shape border rotate=\r, anchor=apex] at ($(\p)+(\a:0.36)$) {}; }
  \node[psub, text=black] at (0,-1.3) {\textbf{evaluate at BP messages}:\\loop \& cluster corrections};
\end{scope}
\draw[pflow] (3.45,0) -- (5.35,0);
\draw[pflow] (9.5,0) -- (11.0,0);
\end{tikzpicture}}
\caption{(a) The contraction $\ZZ$ of a tensor network can be understood as defining a generalized partition function. Its local tensors $Z^{v}$ may be single-layer Boltzmann weights of a classical model, with $h_{v}$ the energy terms assigned to tensor $v$, or double-layer tensors formed by contracting the ket and bra tensors of a quantum state over the physical index. In either case the free energy $\FF = -\log \ZZ$ is generally intractable on a graph with loops. (b) The Bethe approximation partitions the network into regions consisting of single tensors (counting number $+1$) and single edges ($-1$), coupled through message tensors. Making the resulting free energy stationary with respect to the messages yields the belief propagation algorithm (Sec.~\ref{sec:freeenergy}). (c) Larger, overlapping regions with counting numbers $c_{r}$ systematically capture the loops of the network and give a corrected free energy. Making their free energy stationary gives generalized versions of belief propagation, while evaluating the corrected free energy using the original BP messages gives loop and cluster corrections (Sec.~\ref{sec:corrections}).}
\label{Fig:Overview}
\end{figure*}

The task of computing the properties of a large many-body quantum system is, on its face, computationally intractable. For a system of $N$ constituent particles, the wavefunction contains $\sim e^N$ complex amplitudes, making its explicit storage and manipulation exponentially costly~\cite{Feynman1982,Poulin2011}. Even when the Hamiltonian governing a state admits a compact local description, estimating ground-state energies is hard in the worst case~\cite{kempe2006complexity}. Nevertheless, most states of physical interest possess \emph{structure} that enables approximate, efficient description and computation.

Tensor networks are an approach to simulating many-body quantum systems based on exploiting two related structural properties: bounded entanglement, which allows states to be represented compactly, and the structure of correlations, which plays a central role in how efficiently those representations can be contracted \cite{Hastings2007,Eisert2010}. By exploiting these properties through algorithms built on linear algebra primitives, tensor networks can overcome challenges that inhibit other computational methods when simulating large, correlated quantum systems \cite{Fannes1992,AKLT1987,Penrose1971,Verstraete2008,Schollwoeck2011,Orus2014,Bridgeman2017,Orus2019,cirac2021matrix}.

Tensor networks have historically been most effective for simulating quantum systems in one spatial dimension \cite{White1992,White1993,ostlund1995,Vidal2003,Vidal2004,schollwoeck2005}. They can also be applied to two- and three-dimensional systems \cite{VerstraeteCirac2004,Jordan2008,Stoudenmire2012,Corboz2014,Vlaar2021}, but face a much sharper tension between desired accuracy and computational cost. The main difficulty is the presence of loops. Tensor networks can be contracted exactly and efficiently on \emph{trees}, defined as graphs with no loops \cite{Shi2006}, but dealing with the loops inherent to systems in two or more dimensions can be challenging~\cite{Markov2005,Schuch2007,Gray2021,HaferkampAverage,Pan2022}. A crucial research direction is therefore finding contraction algorithms that strike the right balance between efficiency and accuracy. The established methods for two-dimensional networks, such as the corner transfer matrix renormalization group (CTMRG) \cite{Baxter1982,Nishino1996,Orus2009,Corboz2014,Fishman2018} and boundary matrix product states (MPS) algorithms \cite{VerstraeteCirac2004,Murg2007,Lubasch2014,Lubasch2014a}, typically account for loops accurately but at the price of representing the environment of each tensor with large bond dimensions. This, in turn, limits the feasible state bond dimensions. Real-space coarse-graining methods, beginning with the tensor renormalization group (TRG) and its successors~\cite{LevinTRG,XieTRG,EvenblyTRG}, form a third established family and face similar trade-offs.

Recently, the \emph{belief propagation} (BP) method, originally developed in the statistical inference communities, has been adapted to tensor networks \cite{Alkabetz2021,Sahu2022,Tindall2023Gauging}. It makes the opposite trade: loops are treated approximately, but so cheaply that tensor networks with very large bond dimensions become accessible, and what remains to correct is often small and local. The resulting algorithms are straightforward to implement and naturally parallel, offering results competitive with, or even superior to, other methods and scaling up to three-dimensional systems \cite{Tindall2024Efficient,begusic2023fast,tindall2026annealing,Park2025IFBP,Mello2026,Lukin2026}.

In this Perspective we take a direct and modern route into the subject of tensor networks and BP. We start by observing that the contraction of a quantum or classical tensor network can be interpreted as a generalized partition function $\ZZ$ with associated free energy $\FF = -\log \ZZ$, and approximate the free energy by a weighted sum of local free energies, one for each designated \emph{region} of the network \cite{Bethe1935,Kikuchi51,Yedidia2005}. Belief propagation then arises from making this approximate free energy stationary with respect to ``message tensors'' that replace the relevant partial contraction of the network. 
Figure~\ref{Fig:Overview} gives an overview of the belief propagation approach.

For a quantum state, the well-established Vidal gauge and the simple update algorithm built upon it~\cite{Vidal2003,Jiang2008} emerge as the simplest instance of the BP framework~\cite{Tindall2023Gauging}. The Vidal gauge corresponds to the BP fixed point, with the bond tensors acting as an effective environment, and simple update is gate application with truncation performed within the Bethe approximation. This places a commonly used technique, already applied to general and three-dimensional lattices~\cite{Jahromi2019,Jahromi2020,Jahromi2021}, on a variational footing. The BP perspective reaches much further, however, and is actively transforming the tensor network research landscape. Prominent reasons include:
\begin{itemize}
    \item Deep connections between tensor network contraction and the task of performing approximate statistical inference on graphical models, an idea long established in the statistical physics, error correction, and machine learning communities \cite{Gallager1962,Pearl1988,Murphy1999,Weiss2000,Yedidia2001,Kschischang2001,Yedidia2005,Poulin2008,MezardMontanari2009,KollerFriedman2009,Roffe2020,Panteleev2021}.
    \item A clearer separation between the method used to contract a tensor network and the full computational algorithm it is part of, such as simulating time evolution. Historically the two were often intertwined, as in simple update, whereas BP is purely a contraction method. Distinguishing the MPS ansatz from the DMRG algorithm brought similar clarity in one dimension~\cite{ostlund1995,schollwoeck2005}.
    \item A precise understanding of the approximation BP makes when contracting tensor networks, whose error can be quantified to understand the complexity of the network \cite{Tindall2024Efficient,EvenblyLoopSeries,Midha_Zhang_BP,Midha_Sommers_BP,Midha_Locality}.
    \item New tensor network contraction algorithms that improve on the BP approximation, including loop and cluster expansions around the BP fixed point, as well as \emph{generalized} belief propagation-based approaches \cite{ChertkovChernyakLoop1,EvenblyLoopSeries,Gray2025LoopCluster,Midha_Zhang_BP,Tindall2026GBP,Woolls2026MPBP,Lukin2026CTMRG}. Long-standing algorithms such as boundary MPS and CTMRG can be recast and improved within this framework (see Sec.~\ref{sec:corrections}).
\end{itemize}
In this sense BP offers a unifying perspective: ideas as seemingly different as the Vidal gauge, the CTMRG algorithm and a loop expansion all emerge from the concept of an approximate, region-based free energy. They differ only in the regions chosen and in how the free energy is evaluated or made stationary.

The structure of this Perspective is as follows. After briefly introducing the tensor network contraction problem in Sec.~\ref{sec:tn}, we present the region free energy for tensor networks in Sec.~\ref{sec:freeenergy}, derive BP from it, show that its messages give the environment of every tensor at once, and recover its original factor graph formulation. Section~\ref{sec:using} shows how these environments are used for gauging, gate application and expectation values in quantum simulation. Section~\ref{sec:corrections} enlarges the regions, either making the resulting free energy stationary to obtain generalized message passing algorithms, or evaluating it at the BP fixed point to obtain loop and cluster corrections. Section~\ref{sec:guarantees} discusses what can be proven about BP and these corrections, and what this implies for the computational complexity of tensor networks. We close with sections on software (Sec.~\ref{sec:software}), applications (Sec.~\ref{sec:applications}) and our outlook (Sec.~\ref{sec:outlook}) for the fields of many-body physics, quantum computation, (quantum) error correction and statistical physics.

\section{Tensor network contraction \label{sec:tn}}

Let us consider a scalar-valued (closed) tensor network defined on a graph $G = (V,E)$, with a tensor $Z^{v}$ on each vertex $v$ and an index on each edge $e = (v,v')$ shared by the two tensors $Z^{v}$ and $Z^{v'}$. Contracting the network means summing over all shared indices to obtain the scalar $\ZZ = \sum_{\mathbf{j}}\prod_{v}Z^{v}_{\mathbf{j}_{v}}$, where $\mathbf{j}_{v}$ denotes the indices of $Z^{v}$. Depending on the local tensors, $\ZZ$ may be the partition function of a classical model or the norm of a quantum state, and we will refer to it as a generalized partition function [Fig.~\ref{Fig:Overview}(a)]. The latter case is an example of frequent interest in quantum physics, where one represents a wavefunction $\vert\psi\rangle$ via a tensor network state with site tensors $T^{v}$ and considers the norm tensor network
\begin{equation}
\ZZ = \langle \psi \vert \psi \rangle = \sum_{\mathbf{j}}\prod_{v}Z^{v}_{\mathbf{j}_v}, \qquad Z^{v}_{\mathbf{i}_v, \mathbf{i}'_v} = \sum_{s_{v}}T^{v}_{\mathbf{i}_v, s_{v}} \big(T^{v}_{\mathbf{i}'_v, s_{v}}\big)^{*},
\label{Eq:NormNetwork}
\end{equation}
where each index $\mathbf{j}_{v} = (\mathbf{i}_{v}, \mathbf{i}'_{v})$ pairs a virtual bond of the ket, of \emph{bond dimension} $D$, with the corresponding bond of the bra. For a $3\times 3$ grid this \emph{norm network} can be drawn as:
\begin{equation*}
\resizebox{0.90\columnwidth}{!}{%
\begin{tikzpicture}[baseline=-0.5ex]
    \foreach \r in {0,1,2} {
      \foreach \c in {0,1,2} {
        \pgfmathtruncatemacro{\n}{\r*3+\c+1}
        \pgfmathsetmacro{\x}{1.3*\c}
        \pgfmathsetmacro{\y}{-1.3*\r}
        \node[zten] (z\r\c) at (\x,\y) {$Z^{\n}$};
      }
    }
    \foreach \r in {0,1,2} {
      \foreach \c [evaluate=\c as \cn using int(\c+1)] in {0,1} {
        \draw[bond] (z\r\c) -- (z\r\cn);
      }
    }
    \foreach \c in {0,1,2} {
      \foreach \r [evaluate=\r as \rn using int(\r+1)] in {0,1} {
        \draw[bond] (z\r\c) -- (z\rn\c);
      }
    }
    \node[ten] (kt) at (6.5,-0.7) {$T^{6}$};
    \node[bra] (br) at (5.3,-1.9) {$T^{6*}$};
    \draw[phys] (kt) -- (br) node[physidx, midway, right=2pt] {$s_{6}$};
    \begin{scope}[on background layer]
      \fill[zfill!30] ($(kt)!0.54!(br)$) ellipse[x radius=2.2cm, y radius=1.02cm, rotate=45];
    \end{scope}
    \foreach \a in {180,90,270} {
      \draw[bond] (kt.\a) -- ++(\a:0.5);
      \draw[bond] (br.\a) -- ++(\a:0.5);
    }
    \draw[-{Stealth[length=2.6mm]}, bondcol, line width=1.4pt]
          (4.4,-1.3) -- (3.15,-1.3);
\end{tikzpicture}}
\end{equation*}
where solid lines denote ``virtual bonds'' and dotted lines physical indices, a convention we adopt throughout. Almost every quantity of interest in a tensor network calculation---norms, expectation values and the environments needed to optimize the local tensors---can be derived from the free energy $\FF = -\log \ZZ$ or its derivatives with respect to the tensors. Exactly computing the free energy is, in general, a hopeless task, as the contraction of tensor networks with loops is a \#P-complete problem in the worst case~\cite{Markov2005, Schuch2007}. In two and three dimensions one must therefore make approximations, and established approaches such as boundary MPS \cite{VerstraeteCirac2004, Murg2007, Lubasch2014, Lubasch2014a} and CTMRG \cite{Nishino1996, Nishino2000, Nishino2001, Orus2009, Corboz2010, Corboz2014, Corboz2016, Fishman2018, Liao2019} do so by compressing the environment of a tensor into a lower-dimensional object. Belief propagation instead aims directly at $\mathcal{F}$, making a region-based approximation of it stationary, as we discuss next.

\section{Belief propagation from the free energy \label{sec:freeenergy}}

In the context of statistical inference, the modern formulation of belief propagation, due to Yedidia, Freeman and Weiss \cite{Yedidia2001, Yedidia2005}, is a variational one. Specifically, they showed that the fixed points of the BP algorithm---originally introduced by Judea Pearl for Bayesian networks \cite{Pearl1988}---are precisely the stationary points of an approximate free energy introduced decades earlier by Hans Bethe to study order-disorder transitions in alloys \cite{Bethe1935}. Kikuchi's cluster variation method \cite{Kikuchi51} generalizes Bethe's approximation to larger regions, and the same construction applies there. We will take this variational formulation as our definition of BP. It makes precise what is being approximated, provides an estimate of the free energy, and suggests natural generalizations. Cao and Vontobel first extended factor graphs and BP to complex-valued local functions with the positive semi-definite double-layer structure characteristic of the norm of quantum states \cite{Cao2017}, and Alkabetz and Arad \cite{Alkabetz2021} showed that the contraction of tensor networks fits directly into this framework. In this Perspective we will formulate everything in the language of tensor networks from the outset, with factor graphs appearing as a special case.

\subsection{Region free energies}

Take the tensor network $\ZZ = \sum_{\mathbf{j}}\prod_{v}Z^{v}_{\mathbf{j}_{v}}$ of Sec.~\ref{sec:tn}. A region-based approximation to $\FF = -\log \ZZ$ starts by designating a set of regions $\mathcal{R}$, each a connected set of vertices $v$ and edges $e$, and assigning every region $r$ an integer counting number $c_{r}$, which may be positive (``included'') or negative (``excluded''). The counting numbers are chosen so that every tensor and every edge is counted exactly once. That is, with $r \ni v$ running over the regions that contain a given vertex $v$, and similarly for an edge $e$, they obey the inclusion-exclusion principle
\begin{equation}
    \sum_{r \ni v} c_{r} = 1 \;\; \forall\, v \in V, \qquad \sum_{r \ni e} c_{r} = 1 \;\; \forall\, e \in E .
    \label{Eq:Counting}
\end{equation}
The region free energy is then
\begin{equation}
    \FF_{\mathcal{R}} = -\sum_{r \in \mathcal{R}} c_{r}\log \ZZ_{r},
    \label{Eq:RegionFreeEnergy}
\end{equation}
where $\ZZ_{r}$ is a local partition function associated with the region $r$.

The Bethe approximation corresponds to the simplest non-trivial choice of regions. There is one region $r_{v} = \{v\} \cup \{e : e \ni v\}$ for each vertex, containing the tensor at $v$ together with all of its incident edges, and one region $r_{e} = \{e\}$ for each edge, containing that edge alone. Their counting numbers are $c_{v} \equiv c_{r_{v}} = 1$ and $c_{e} \equiv c_{r_{e}} = -1$. Each vertex $v$ then lies only in its own region $r_{v}$, while each edge $e = (v,v')$ lies in $r_{v}$, $r_{v'}$ and $r_{e}$ and is counted $1 + 1 - 1 = 1$ times, so Eq.~(\ref{Eq:Counting}) is satisfied.

As an example, the diagram below shows the Bethe regions for a single square plaquette of tensors $A$, $B$, $C$ and $D$. Each vertex region contains one tensor and its two incident edges, while each edge region contains a single edge.

\begin{equation*}
\begin{tikzpicture}[
    vreg/.style={draw=regcol!85!black, line width=1pt, fill=regcol, fill opacity=0.18, rounded corners=8pt},
    ereg/.style={draw=eregcol!80!black, line width=1pt, fill=eregcol, fill opacity=0.18}]
  \def\s{2.7}\def\h{0.42}\def\a{1.23}
  \node[zten, minimum size=0.62cm] (A) at (0,\s)  {$A$};
  \node[zten, minimum size=0.62cm] (B) at (\s,\s) {$B$};
  \node[zten, minimum size=0.62cm] (C) at (\s,0)  {$C$};
  \node[zten, minimum size=0.62cm] (D) at (0,0)   {$D$};
  \draw[bond] (A) -- (B) -- (C) -- (D) -- (A);
  \begin{scope}[on background layer]
    \foreach \v/\rot in {D/0, C/90, B/180, A/270}
      \draw[vreg, shift={(\v)}, rotate=\rot]
        (-\h,-\h) -- (\a,-\h) -- (\a,\h) -- (\h,\h) -- (\h,\a) -- (-\h,\a) -- cycle;
    \foreach \u/\w in {A/B, B/C, C/D, D/A}
      \draw[ereg] ($(\u)!0.5!(\w)$) circle (0.36);
  \end{scope}
  \begin{scope}[shift={(\s+1.25,0.5*\s+0.45)}]
    \draw[vreg, rounded corners=2pt] (-0.2,-0.15) rectangle (0.2,0.15);
    \node[idx, anchor=west] at (0.3,0) {vertex region, $c_{v} = +1$};
    \draw[ereg] (0,-0.75) circle (0.17);
    \node[idx, anchor=west] at (0.3,-0.75) {edge region, $c_{e} = -1$};
  \end{scope}
\end{tikzpicture}
\end{equation*}

To define the local partition functions within the Bethe approximation, we then associate a message tensor $m^{v\rightarrow v'}$ with each direction of every edge. The messages approximate the parts of the network lying outside a given region, and $\ZZ_{r}$ is the contraction of the tensors in $r$ with the messages on the edges incident to it. The messages are determined by demanding that $\FF_{\mathcal{R}}$ be stationary with respect to them.

\begin{figure*}
\centering
$\displaystyle
-\log\left(
\begin{tikzpicture}[baseline=-0.5ex]
    \foreach \r in {0,1,2} {
      \foreach \c in {0,1,2} {
        \pgfmathtruncatemacro{\n}{\r*3+\c+1}
        \node[zten] (g\r\c) at (1.15*\c,1.15-1.15*\r) {$Z^{\n}$};
      }
    }
    \foreach \r in {0,1,2} {
      \foreach \c [evaluate=\c as \cn using int(\c+1)] in {0,1} {
        \draw[bond] (g\r\c) -- (g\r\cn);
      }
    }
    \foreach \c in {0,1,2} {
      \foreach \r [evaluate=\r as \rn using int(\r+1)] in {0,1} {
        \draw[bond] (g\r\c) -- (g\rn\c);
      }
    }
\end{tikzpicture}
\right)
\;\;\approx\;\;
-\sum_{v}\log\left(
\begin{tikzpicture}[baseline=-0.5ex]
    \node[zten] (zv) at (0,0) {$Z^{v}$};
    \node[msg, shape border rotate=270, anchor=apex] (mN) at (0, 0.85) {};
    \node[msg, shape border rotate=90,  anchor=apex] (mS) at (0,-0.85) {};
    \node[msg, shape border rotate=180, anchor=apex] (mE) at (0.85,0)  {};
    \node[msg, shape border rotate=0,   anchor=apex] (mW) at (-0.85,0) {};
    \begin{scope}[on background layer]\draw[bond] (mN.center) -- (zv.north);\end{scope}
    \begin{scope}[on background layer]\draw[bond] (mS.center) -- (zv.south);\end{scope}
    \begin{scope}[on background layer]\draw[bond] (mE.center) -- (zv.east);\end{scope}
    \begin{scope}[on background layer]\draw[bond] (mW.center) -- (zv.west);\end{scope}
    \begin{scope}[on background layer]
      \draw[pregion] (-1.25,-1.25) rectangle (1.25,1.25);
    \end{scope}
\end{tikzpicture}
\right)
\;+\;\sum_{e}\log\left(
\begin{tikzpicture}[baseline=-0.5ex]
    \begin{scope}[on background layer]
      \draw[draw=black!45, fill=black!7, dashed, line width=1pt, rounded corners=6pt] (-1.45,-0.6) rectangle (1.45,1.0);
    \end{scope}
    \node[msg, shape border rotate=0,   anchor=apex] (ml) at (-0.4,0) {};
    \node[msg, shape border rotate=180, anchor=apex] (mr) at (0.4,0)  {};
    \begin{scope}[on background layer]\draw[bond] (ml.center) -- (mr.center);\end{scope}
    \node[msgidx, above=1pt] at (ml.north) {$m^{v\rightarrow v'}$};
    \node[msgidx, above=1pt] at (mr.north) {$m^{v'\rightarrow v}$};
\end{tikzpicture}
\right)
$
\caption{The Bethe free energy, Eq.~(\ref{Eq:TNBetheFreeEnergy}), for a $3 \times 3$ tensor network. The free energy of the full network is approximated by a sum of local free energies: one for each tensor region, in which the tensor is contracted with its incoming messages ($c_{v} = 1$), and one for each edge region, in which the two messages on that edge are contracted with each other ($c_{e} = -1$). The messages are fixed by demanding that this approximation be stationary with respect to them.}
\label{Fig:BetheDecomposition}
\end{figure*}
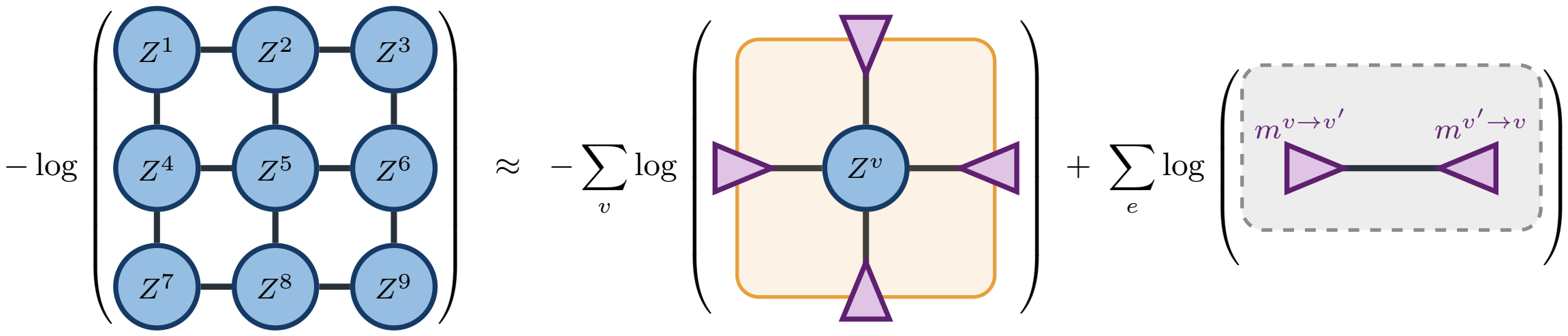

In more detail, the local partition functions are
\begin{equation}
    \ZZ_{v} = Z^{v}\prod_{u \in N(v)}m^{u \rightarrow v}, \qquad \ZZ_{e} = m^{v\rightarrow v'}\cdot m^{v'\rightarrow v},
\end{equation}
where $e = (v,v')$, products denote tensor contraction, and $N(v)$ is the set of neighbors of $v$. In other words, $\ZZ_{v}$ is the tensor $Z^{v}$ contracted with all of its incoming messages, and $\ZZ_{e}$ is the overlap or inner product of the two messages on the edge $e$. The Bethe free energy is then
\begin{equation}
    \FF_{\rm Bethe}[m] = - \sum_{v}\log \ZZ_{v} + \sum_{e \in E}\log \ZZ_{e}.
    \label{Eq:TNBetheFreeEnergy}
\end{equation}
This decomposition is shown diagrammatically in Fig.~\ref{Fig:BetheDecomposition}.
Using $\partial \ZZ_{e}/\partial m^{u\rightarrow v} = m^{v\rightarrow u}$ for $e = (u,v)$ and demanding $\partial \FF_{\rm Bethe}/\partial m^{u\rightarrow v} = 0$ gives
\begin{equation}
    m^{v \rightarrow u} \propto Z^{v} \prod_{w \in N(v) \setminus u}m^{w \rightarrow v},
    \label{Eq:TNMessageUpdate}
\end{equation}
which is the tensor network BP update rule. It has a simple interpretation: each outgoing message is the gradient of a local partition function with respect to the corresponding incoming message. For example, in the $3\times 3$ norm network of Sec.~\ref{sec:tn} the update rule for the message $m^{4\rightarrow 5}$ is
\begin{equation}
\begin{tikzpicture}[baseline=-0.5ex]
    \node[zten] (z6) at (0,0) {$Z^{4}$};
    \draw[bond] (z6.east) -- ++(0.55,0);
    \node[msg, shape border rotate=270, anchor=apex] (m36) at (0,0.82) {};
    \begin{scope}[on background layer]\draw[bond] (z6.north) -- (m36.center);\end{scope}
    \node[msgidx, right=1pt] at (0.25,1.05) {$m^{1\rightarrow4}$};
    \node[msg, shape border rotate=90, anchor=apex] (m96) at (0,-0.82) {};
    \begin{scope}[on background layer]\draw[bond] (z6.south) -- (m96.center);\end{scope}
    \node[msgidx, right=1pt] at (0.25,-1.05) {$m^{7\rightarrow4}$};
    \node at (1.7,0) {$\propto$};
    \node[msg, shape border rotate=0, anchor=apex, fill=msgedge!70, draw=msgedge!80!black] (m65) at (2.95,0) {};
    \begin{scope}[on background layer]\draw[bond] (m65.center) -- ($(m65.apex)+(0.5,0)$);\end{scope}
    \node[msgidx] at (2.6,-0.55) {$m^{4\rightarrow5}$};
\end{tikzpicture}
\label{Diag:MessageUpdate}
\end{equation}

The messages themselves are the exponentiated Lagrange multipliers which enforce consistency between overlapping regions when the free energy is made stationary \cite{Yedidia2005}. For a tree network, the message $m^{v\rightarrow v'}$ is simply the contraction of the subtree on the $v$ side of the edge $(v,v')$.

A few properties of $\FF_{\rm Bethe}$ are worth noting. It is invariant under rescaling any message, and it is exact on trees. Moreover, its stationary point can be understood in terms of the BP ``beliefs''. The beliefs $b^{v}$ are approximations of the marginals of the distribution $p_{\mathbf{j}} = \prod_{v}Z^{v}_{\mathbf{j}_{v}}/\ZZ$ defined by the tensor network, which is in general complex-valued. Crucially, the beliefs are formed with Hadamard (elementwise) products (for which we use $\odot$) rather than contractions, so that every index remains open. The belief for a vertex $v$ is
\begin{equation}
    b^{v} = \frac{1}{\ZZ_{v}}\, Z^{v} \odot \bigotimes_{u \in N(v)} m^{u \rightarrow v},
\end{equation}
and that of an edge $e$ is $b^{e} = m^{v\rightarrow v'} \odot m^{v'\rightarrow v} / \ZZ_{e}$, with the local partition functions of $\FF_{\rm Bethe}$ appearing as their normalizations. Stationarity is then nothing more than the statement that the beliefs are mutually consistent: summing $b^{v}$ over all of its indices except those on an incident edge $e$ gives $b^{e}$.

Each update involves only a single tensor and the messages incident to it, so a full sweep costs time linear in the number of tensors and can be performed entirely in parallel. One important difference from classical statistical inference is that the tensors $Z^{v}$ do not typically have any restrictions on their elements and can be complex-valued. In the case of a norm network they are, however, positive semi-definite (PSD) when viewed as matrices from ket to bra indices, and Eq.~(\ref{Eq:TNMessageUpdate}) preserves this property. As a result, $\FF_{\rm Bethe}$ is guaranteed to be real at every step of the algorithm provided the messages are initialized as PSD, a structure first studied in the factor graph setting by Cao and Vontobel~\cite{Cao2017}. Classical networks with non-negative tensors enjoy an analogous property, with messages that remain non-negative. Positivity does not by itself guarantee convergence, but it keeps the free energy real and the messages well-conditioned, and is a major reason why BP is so robust for quantum states. It is absent for more general networks, such as the operator networks of the Heisenberg picture or classical models with negative or complex weights, where BP can still be applied but the free energy may be complex and convergence is less reliable.

The Bethe approximation is only the simplest choice of regions. Larger regions, which systematically capture the loops of the network, are the subject of Sec.~\ref{sec:corrections}. Similarly, iterating Eq.~(\ref{Eq:TNMessageUpdate}) is not the only way of making $\FF_{\rm Bethe}$ stationary. Damping and message scheduling \cite{Murphy1999, Elidan2006}, long used in the statistical inference communities to help accelerate or stabilize the message updates, carry over directly to tensor networks. Methods which instead minimize the free energy directly, such as Kikuchi's natural iteration method \cite{Kikuchi1974, Pelizzola2005} and double-loop algorithms \cite{Yuille2002, Heskes2003}, come with convergence guarantees but rely on the free energy being real and bounded below. For norm networks with PSD messages the first condition holds, but the second does not, since $\FF_{\rm Bethe}$ diverges to $-\infty$ when the two messages on an edge become orthogonal. Whether such guarantees can be extended to tensor networks remains an open question.

\subsection{Environments as free energy gradients \label{sec:environments}}

Once the messages have converged, BP provides more than an estimate of $\FF$. Consider the environment of a tensor $Z^{v}$, defined as $\partial \ZZ/\partial Z^{v}$, which is the contraction of every tensor in the network except $Z^{v}$. Up to a factor of $\ZZ$, the environment is just the gradient $-\partial \FF/\partial Z^{v}$ of the free energy. The BP approximation to the environment is the same gradient taken of $\FF_{\rm Bethe}$. Because the messages are stationary they do not contribute to this derivative, and only the explicit dependence through $\ZZ_{v}$ survives,
\begin{equation}
    -\frac{\partial \FF_{\rm Bethe}}{\partial Z^{v}} = \frac{1}{\ZZ_{v}}\prod_{u \in N(v)}m^{u \rightarrow v},
\end{equation}
which is proportional to the outer product of the incoming messages. Diagrammatically, for the central tensor of the $3\times 3$ norm network of Sec.~\ref{sec:tn}, we have
 \begin{equation}
\resizebox{0.88\columnwidth}{!}{%
\begin{tikzpicture}[baseline={([yshift=-0.5ex] current bounding box.center)}]
    \foreach \r in {0,1,2} {
      \foreach \c in {0,1,2} {
        \pgfmathtruncatemacro{\n}{\r*3+\c+1}
        \pgfmathsetmacro{\x}{1.3*\c}
        \pgfmathsetmacro{\y}{-1.3*\r}
        \ifnum\n=5
          \node[hole] (z\r\c) at (\x,\y) {};
        \else
          \node[zten] (z\r\c) at (\x,\y) {$Z^{\n}$};
        \fi
      }
    }
    \draw[bond] (z00) -- (z01);  \draw[bond] (z01) -- (z02);
    \draw[bond] (z20) -- (z21);  \draw[bond] (z21) -- (z22);
    \draw[bond] (z00) -- (z10);  \draw[bond] (z10) -- (z20);
    \draw[bond] (z02) -- (z12);  \draw[bond] (z12) -- (z22);
    \draw[bond] (z01.south) -- ++(0,-0.62);
    \draw[bond] (z10.east)  -- ++(0.62,0);
    \draw[bond] (z12.west)  -- ++(-0.62,0);
    \draw[bond] (z21.north) -- ++(0,0.62);
    \node at (3.60,-1.3) {$\approx$};
    \begin{scope}[shift={(6.60,-1.3)}]
      \node[hole] (h) at (0,0) {};
      \node[msg, shape border rotate=270, anchor=apex] (mN) at (0, 0.95) {};
      \node[msg, shape border rotate=90,  anchor=apex] (mS) at (0,-0.95) {};
      \node[msg, shape border rotate=180, anchor=apex] (mE) at (0.95,0)  {};
      \node[msg, shape border rotate=0,   anchor=apex] (mW) at (-0.95,0) {};
      \begin{scope}[on background layer]\draw[bond] (mN.center) -- (0,0.28);\end{scope}
      \begin{scope}[on background layer]\draw[bond] (mS.center) -- (0,-0.28);\end{scope}
      \begin{scope}[on background layer]\draw[bond] (mE.center) -- (0.28,0);\end{scope}
      \begin{scope}[on background layer]\draw[bond] (mW.center) -- (-0.28,0);\end{scope}
      \node[msgidx, anchor=west]  at ($(mN.apex)!0.5!(mN.lower side)+(0.19,0)$) {$m^{2 \rightarrow 5}$};
      \node[msgidx, anchor=west]  at ($(mS.apex)!0.5!(mS.lower side)+(0.19,0)$) {$m^{8 \rightarrow 5}$};
      \node[msgidx, anchor=south] at ($(mE.apex)!0.5!(mE.lower side)+(0,0.26)$) {$m^{6 \rightarrow 5}$};
      \node[msgidx, anchor=south] at ($(mW.apex)!0.5!(mW.lower side)+(0,0.26)$) {$m^{4 \rightarrow 5}$};
    \end{scope}
\end{tikzpicture}}
\label{Diag:BPDerivative}
\end{equation}
The same holds for any contiguous region of the network, whose BP environment is the product of the messages on the edges cut by its boundary. Crucially, because the messages are converged on every edge, the environments are available everywhere in the network simultaneously, which helps make the computations described in Sec.~\ref{sec:using} so efficient.

\subsection{Factor graphs as tensor networks}

Region free energies were formulated for factor graphs by Yedidia, Freeman and Weiss \cite{Yedidia2005}, and it is worth seeing how that setting is recovered from the tensor network language above. A factor graph \cite{Frey1998} describes a partition function $\ZZ = \sum_{\mathbf{x}}\prod_{a}f_{a}(\mathbf{x}_{a})$, where each factor $f_{a}$  is a function that depends on a subset $\mathbf{x}_{a}$ of the variables. The main difference from a tensor network is that a variable $x_{j}$ (which is commonly referred to as an ``index'' in the tensor network community) may be shared by any number $d_{j}$ of factors, rather than exactly two. This difference disappears if we represent each variable in a factor graph by a \emph{copy tensor} $\delta^{(j)}$ with $d_{j}$ indices, which equals one when all of its indices take the same value and zero otherwise \cite{Robeva2019}. 
Any factor graph is then a tensor network whose tensors are the factors $f_{a}$ and the copy tensors $\delta^{(j)}$, and whose edges each join a factor to a copy tensor. For example,

\begin{equation*}
\begin{tikzpicture}[baseline=-0.5ex, x=0.6cm, y=0.6cm,
    fgf/.style={fac, minimum size=0.36cm, line width=1pt},
    fgv/.style={var, minimum size=0.26cm, inner sep=0pt, line width=1pt},
    fgd/.style={circle, fill=bondcol, minimum size=0.17cm, inner sep=0pt},
    fgb/.style={bond, line width=1.2pt}]
  \foreach \sh/\vs in {0/fgv, 6.2/fgd} {
    \begin{scope}[shift={(\sh,0)}]
      \node[\vs] (v1) at (0,0) {};
      \node[\vs] (v2) at (2,0) {};
      \node[\vs] (v3) at (0,-2) {};
      \node[\vs] (v4) at (2,-2) {};
      \node[\vs] (v5) at (4,-1) {};
      \node[fgf] (fh) at (-0.75,0.6) {};
      \node[fgf] (fa) at (1,0) {};
      \node[fgf] (fb) at (0,-1) {};
      \node[fgf] (fc) at (1,-1) {};
      \node[fgf] (fd) at (1,-2) {};
      \node[fgf] (fe) at (3,-0.5) {};
      \node[fgf] (fg) at (3,-1.5) {};
      \begin{scope}[on background layer]
        \foreach \u/\w in {fh/v1, fa/v1, fa/v2, fb/v1, fb/v3, fc/v2, fc/v3, fc/v4,
                           fd/v3, fd/v4, fe/v2, fe/v5, fg/v4, fg/v5}
          \draw[fgb] (\u.center) -- (\w.center);
      \end{scope}
    \end{scope}
  }
  \node[idx] at (2.45,0.4) {$x_j$};
  \node[idx] at (8.55,0.4) {$\delta^{(j)}$};
  \node[idx, anchor=east] at (-1.0,0.6) {$f_a$};
  \node[idx, anchor=east] at (5.2,0.6) {$f_a$};
  \draw[pflow] (4.55,-1) -- (5.35,-1);
  \node[psub, anchor=base] at (1.6,-2.95) {factor graph};
  \node[psub, anchor=base] at (7.8,-2.95) {tensor network};
\end{tikzpicture}
\end{equation*}

\par We can apply Eq.~(\ref{Eq:TNBetheFreeEnergy}) to such a tensor network, with factors and copy tensors both forming tensor regions ($c=1$) and each factor--variable edge forming an edge region ($c=-1$). Denoting the messages by $\mu^{a\rightarrow j}$ and $\mu^{j\rightarrow a}$, the local partition functions of the factors, copy tensors and edges are
\begin{align}
    \ZZ_{a} &= \sum_{\mathbf{x}_{a}} f_{a}(\mathbf{x}_{a})\prod_{j \in N(a)}\mu^{j\rightarrow a}(x_{j}), \notag \\
    \ZZ_{j} &= \sum_{x_{j}}\prod_{a \in N(j)}\mu^{a\rightarrow j}(x_{j}), \\
    \ZZ_{aj} &= \sum_{x_{j}}\mu^{a\rightarrow j}(x_{j})\,\mu^{j\rightarrow a}(x_{j}), \notag
\end{align}
and the Bethe free energy becomes
\begin{equation}
    \FF_{\rm Bethe}[\mu] = -\sum_{a}\log \ZZ_{a} - \sum_{j}\log \ZZ_{j} + \sum_{(a,j)}\log \ZZ_{aj}.
    \label{Eq:BetheFreeEnergy}
\end{equation}
The update rule of Eq.~(\ref{Eq:TNMessageUpdate}), applied to a factor and to a copy tensor respectively, gives
\begin{align}
    \mu^{a \rightarrow j}(x_{j}) &\propto \sum_{\mathbf{x}_{a} \setminus x_{j}}f_{a}(\mathbf{x}_{a})\prod_{k \in N(a) \setminus j}\mu^{k \rightarrow a}(x_{k}), \notag \\
    \mu^{j \rightarrow a}(x_{j}) &\propto \prod_{b \in N(j) \setminus a}\mu^{b \rightarrow j}(x_{j}) ,
    \label{Eq:MessageUpdate}
\end{align}
which are exactly the BP equations familiar from statistical inference \cite{Yedidia2001}. At the fixed point $\ZZ_{aj} = \ZZ_{j}$, and eliminating $\mu^{j\rightarrow a}$ recovers the commonly-used form $\FF_{\rm Bethe} = -\sum_{a}\log \ZZ_{a} + \sum_{j}(d_{j}-1)\log \ZZ_{j}$. Conversely, when every variable has $d_{j} = 2$ the copy tensors are simply identities and can be removed. This is the observation of Alkabetz and Arad \cite{Alkabetz2021}, and shortly afterwards Sahu and Swingle \cite{Sahu2022}, that a tensor network is a factor graph in which every variable is shared by exactly two factors. For a norm network $\langle \psi \vert \psi \rangle$ each such variable is a ket--bra pair of indices, giving what Cao and Vontobel first termed a ``double-edge factor graph'' \cite{Cao2017}. Belief propagation on factor graphs and on tensor networks is therefore one and the same algorithm, differing only in which tensors appear in the network.

\section{Using BP inside tensor network algorithms \label{sec:using}}

Many tensor network algorithms for quantum simulation, which use a tensor network state $\vert \psi \rangle$ to represent the wavefunction, can be built from just three routine computations: gauging a tensor network, applying gates under truncation, and evaluating observables. Each requires environments, and BP can be used to supply all of them at once from its converged messages. 

\emph{Gauging.}\label{sec:gauging} Inserting a matrix and its inverse, $X X^{-1}$, on any edge leaves the state or scalar a tensor network represents unchanged and, with the messages transformed correspondingly, simply moves the BP fixed point without changing $\FF_{\rm Bethe}$. Factorizing the converged messages lets one fix this freedom in a useful way \cite{Tindall2023Gauging}, bringing the network $\vert \psi \rangle$ into the \emph{Vidal gauge} \cite{Vidal2003,Jiang2008}, also termed the super-orthogonal form \cite{Ran2012}: a positive diagonal bond tensor $\Lambda_{e}$ sits on every edge, and each site tensor is isometric once all but one of its incident bond tensors are absorbed into it. Absorbing $\Lambda_{e}^{1/2}$ into the tensor on either side instead gives the \emph{symmetric gauge}, in which the messages are diagonal, positive, identical in both directions and equal to $\Lambda_{e}$.

\emph{Gate application and truncation.} Applying a two-site gate $G$ across an edge $(v,v')$ of a state $\vert \psi \rangle$, as in Trotterized real or imaginary time evolution, enlarges the bond, which must then be truncated back to a pair of tensors $\tilde{T}^{v}$ and $\tilde{T}^{v'}$. The optimal truncation maximizes the squared overlap $C$ between the gate-applied and truncated states, and BP replaces the environment of the pair in this overlap by the product of the messages on its remaining edges (Sec.~\ref{sec:environments}). This approximate problem is solved optimally by absorbing the square roots of the messages into the pair, performing a singular value decomposition, and removing them again with their inverses. The messages are perturbed only locally and typically re-converge within a few sweeps. In the Vidal gauge this is precisely the simple update algorithm \cite{Jiang2008}, with a few BP iterations providing a faster and more principled way to restore the gauge after each gate than earlier approaches \cite{Tindall2023Gauging}.

\emph{Expectation values.} For an operator $O$ acting on site $v$, the networks $\ZZ[O] = \langle \psi \vert O \vert \psi \rangle$ and $\ZZ[\id] = \langle\psi\vert\psi\rangle$ differ only in the tensor at $v$, and the expectation value is the ratio $\langle O \rangle = \ZZ[O]/\ZZ[\id]$ or, when it is non-zero, the exponential of a free energy difference, $\langle O \rangle = \exp(-[\FF[O] - \FF[\id]])$. Keeping the messages frozen at their values for $\ZZ[\id]$, only $\ZZ_{v}$ changes and
\begin{equation}
\langle O \rangle_{\rm BP} = \frac{Z^{v}(O)\prod_{u \in N(v)}m^{u \rightarrow v}}{Z^{v}(\id)\prod_{u \in N(v)}m^{u \rightarrow v}},
\label{Eq:BPExpectation}
\end{equation}
a ratio of two local contractions which extends straightforwardly to any region and needs only one run of BP to measure any number of observables. Alternatively, making $\FF_{\rm Bethe}[O]$ stationary in its own right,
\begin{equation}
\langle O \rangle_{\rm BP} = \exp\left(-\left[\FF_{\rm Bethe}[O] - \FF_{\rm Bethe}[\id]\right]\right),
\label{Eq:BPGlobalExpectation}
\end{equation}
lets the messages respond to the observable and places no restriction on the support of $O$, as needed for long-range correlators or arbitrary projected entangled pair operators (PEPOs)~\cite{begusic2023fast}. This requires BP to be re-converged per observable and, since $Z^{v}(O)$ is generally not positive semi-definite, can cause convergence difficulties. Splitting $O$ into positive components and evaluating them individually typically helps, as was done to measure the spin-glass order in recent three-dimensional simulations of quantum annealing~\cite{tindall2026annealing}.

\section{Beyond Bethe: larger region approximations \label{sec:corrections}}

The region free energy of Eq.~(\ref{Eq:RegionFreeEnergy}) does not require regions to be individual tensors, and taking them to be larger connected clusters captures more structure of the network. A canonical choice of counting numbers, due to Kikuchi \cite{Kikuchi51}, is obtained by closing $\mathcal{R}$ under intersections and setting
\begin{equation}
    c_{r} = 1 - \sum_{r' \in \mathcal{R},\, r' \supsetneq r} c_{r'},
    \label{Eq:Kikuchi}
\end{equation}
which automatically satisfies Eq.~(\ref{Eq:Counting}). The Bethe approximation is then simply the case where the largest regions are single tensors. With larger regions there are two natural ways to proceed. The first is to demand stationarity of $\FF_{\mathcal{R}}$ once again, which gives generalized message passing algorithms that treat the loops inside each region self-consistently \cite{Yedidia2001, Yedidia2005, Tindall2026GBP, Woolls2026MPBP}. The second is to keep the ordinary BP messages and simply \emph{evaluate} $\FF_{\mathcal{R}}$ at them, which is typically cheaper, directly inherits the convergence properties of BP itself, and leads to the loop and cluster corrections discussed below.

Not every tensor network contraction method falls into one of the two categories above. Tensor network message passing \cite{Wang2024TNMP}, for instance, contracts the local neighborhood of each tensor exactly and passes messages between neighborhoods, so that loops within a neighborhood are captured exactly while those extending beyond it are treated as in BP. Conventional CTMRG and boundary MPS contraction can likewise be phrased as message passing, with the environments compressed into matrix product states playing the role of the messages \cite{Lukin2026CTMRG}. In their conventional form, however, these schemes are not derived from a free energy, and in the following we focus on methods that are, including the recent ``matrix product belief propagation'' \cite{Woolls2026MPBP}, which lets one recast boundary MPS and CTMRG as proper generalizations of BP with an associated free energy. Table~\ref{tab:methods} compares various conventional methods for contracting tensor networks as well as the free-energy-based methods discussed in this work, together with hyperoptimized approximate contraction \cite{Gray2024HAC}, a general-purpose alternative which does not use message passing.

\begin{table*}
\caption{Approximate tensor network contraction methods viewed through the region free energy. ``Stationary'' methods solve for new messages which make $\FF_{\mathcal{R}}$ stationary, ``evaluated'' methods keep the BP messages and evaluate a larger region free energy at them (the loop series instead expands $\ZZ$ itself about the BP fixed point), and methods marked --- are not, in their conventional form, derived from a free energy. We use $\chi$ to denote the virtual dimension of the MPS messages or environments or, more generally, of the compressed intermediate tensors during the contraction. All methods scale, although to different degrees, with the bond dimension $D$ of the network being contracted.}
\label{tab:methods}
\footnotesize
\setlength{\tabcolsep}{4pt}
\renewcommand{\arraystretch}{1.15}
\newcommand{\tc}[2]{\parbox[t]{#1}{\raggedright\strut#2\strut\rule[-6pt]{0pt}{0pt}}}
\begin{tabular}{@{}llllll@{}}
\hline\hline
\tc{92pt}{Method} & \tc{64pt}{Free energy} & \tc{34pt}{Graphs} & \tc{64pt}{Cost set by} & \tc{108pt}{Main strengths} & \tc{108pt}{Main limitations} \\
\hline
\tc{92pt}{BP} & \tc{64pt}{Bethe, stationary} & \tc{34pt}{General} & \tc{64pt}{Coordination number} & \tc{108pt}{Cheap, fully parallelizable, very large bond dimensions possible} & \tc{108pt}{Misses all loops, fixed point can be unstable} \\
\tc{92pt}{Generalized BP, incl.\ block BP \cite{Yedidia2005,Tindall2026GBP,Guo2023BlockBP}} & \tc{64pt}{Kikuchi, stationary} & \tc{34pt}{General} & \tc{64pt}{Largest region} & \tc{108pt}{Short loops treated self-consistently} & \tc{108pt}{Growing cost with region size. Overlapping region choices have convergence difficulties for quantum networks} \\
\tc{92pt}{Stationary CTMRG (matrix product BP) \cite{Woolls2026MPBP}} & \tc{64pt}{Kikuchi on dual lattice, stationary} & \tc{34pt}{Planar} & \tc{64pt}{MPS messages, $\chi$} & \tc{108pt}{Controllable accuracy with a stationary free energy} & \tc{108pt}{Cost in $\chi$ limits the bond dimension $D$} \\
\tc{92pt}{Loop series \cite{ChertkovChernyakLoop1,EvenblyLoopSeries}} & \tc{64pt}{Series for $\ZZ$ , evaluated about $\ZZ_{\rm BP}$} & \tc{34pt}{General} & \tc{64pt}{Largest loop} & \tc{108pt}{Simple, systematic corrections to BP} & \tc{108pt}{Not extensive, can degrade for large system sizes and inherits convergence failures of BP} \\
\tc{92pt}{Cluster expansion \cite{Gray2025LoopCluster,Midha_Zhang_BP}} & \tc{64pt}{Kikuchi, evaluated with BP messages} & \tc{34pt}{General} & \tc{64pt}{Largest region} & \tc{108pt}{Extensive, parallelizable, provably convergent in some regimes (Sec.~\ref{sec:guarantees})} & \tc{108pt}{Inherits convergence failures of BP, slow convergence near criticality} \\
\hline
\tc{92pt}{Conventional CTMRG, boundary MPS \cite{Nishino1996,Orus2009,Corboz2014,VerstraeteCirac2004,Lubasch2014}} & \tc{64pt}{---} & \tc{34pt}{Planar} & \tc{64pt}{MPS environments, $\chi$} & \tc{108pt}{Long loops captured accurately, mature algorithms} & \tc{108pt}{Cost in $\chi$ limits the bond dimension $D$} \\
\tc{92pt}{Hyperoptimized contraction \cite{Gray2024HAC}} & \tc{64pt}{---} & \tc{34pt}{General} & \tc{64pt}{Compressed bonds, $\chi$} & \tc{108pt}{Arbitrary geometry, automated strategy} & \tc{108pt}{Global contraction, environments need extra contractions} \\
\hline\hline
\end{tabular}
\end{table*}
\subsection{Generalized message passing}

\emph{Generalized BP.} The most direct way of making $\FF_{\mathcal{R}}$ stationary follows Yedidia, Freeman and Weiss \cite{Yedidia2005} and was recently applied to tensor networks in Ref.~\cite{Tindall2026GBP}. One chooses a set of overlapping parent regions $a$, for instance the plaquettes of the tensor network, and builds a hierarchy beneath them by repeatedly taking intersections, giving child regions $b$ with counting numbers fixed by Eq.~(\ref{Eq:Kikuchi}). The free energy
\begin{equation}
    \FF_{\mathcal{R}} = -\sum_{a}\log \ZZ_{a} - \sum_{b}c_{b}\log \ZZ_{b}
\end{equation}
is then made stationary by demanding that the belief of every parent marginalizes onto those of its children. This condition can be solved by iterating fixed point equations for messages passed between them, which are again the exponentiated Lagrange multipliers enforcing consistency \cite{Kappen2001}. With single tensors as parents the only children are edges and BP is recovered exactly. Taking non-overlapping blocks of tensors as parents meanwhile gives block BP \cite{Guo2023BlockBP}, which is BP on a coarse-grained network. For translationally invariant networks, similar fixed point equations appeared earlier, without reference to BP, as network contractor dynamics \cite{Ran2013}. When the blocks are the columns of a graph $G$ extended along one direction, such as the time direction of a quantum dynamics problem, the messages between them can be compressed as MPS along that direction, as in the influence functional approach of Ref.~\cite{Park2025IFBP} (see Sec.~\ref{sec:applications}). 

Selecting overlapping parents in the generalized BP framework instead lets one treat the loops they share self-consistently. For tensor networks with (predominantly) positive elements this yields substantial improvements over BP, and can significantly improve upon the loop and cluster based methods of Secs.~\ref{sec:loopseries} and \ref{sec:clusters} when the BP fixed point itself becomes unstable---such as for frustrated classical partition functions. For more ``quantum'' networks, however, the generalized BP updates, unlike those of ordinary BP, do not preserve positive semi-definiteness of the messages. This means the free energy can become complex and convergence difficulties arise in the presence of a significant number of non-positive tensor elements.

\emph{CTMRG in terms of a stationary generalized free energy.} The well-established boundary MPS \cite{VerstraeteCirac2004,Murg2007,Lubasch2014,Lubasch2014a, carignano2025} and CTMRG \cite{Nishino1996,Orus2009,Corboz2010,Corboz2014,Fishman2018} algorithms are conventionally formulated as iterative compression schemes, in which rows or corners of the network are absorbed into the environment and truncated back to bond dimension $\chi$. Woolls et al.~\cite{Woolls2026MPBP} showed that, with an appropriate choice of projectors, the two can be unified into a single scheme which makes a Kikuchi free energy stationary at any level of compression.
For a planar network the regions are defined on the dual lattice (dashed), e.g., for a square lattice
\begin{equation*}
\begin{tikzpicture}[baseline=(current bounding box.center)]
  \def\s{0.85}\def\o{0.5}
  \foreach \i in {0,1,2} {
    \draw[sb] (-\o*\s-0.25,\s*\i) -- (2*\s+\o*\s+0.25,\s*\i);
    \draw[sb] (\s*\i,-\o*\s-0.25) -- (\s*\i,2*\s+\o*\s+0.25);
  }
  \foreach \i in {0,...,3} {
    \draw[dualln] (\s*\i-0.5*\s,-0.5*\s-0.3) -- (\s*\i-0.5*\s,2.5*\s+0.3);
    \draw[dualln] (-0.5*\s-0.3,\s*\i-0.5*\s) -- (2.5*\s+0.3,\s*\i-0.5*\s);
  }
  \foreach \r in {0,1,2} \foreach \c in {0,1,2}
    \node[sz, minimum size=0.42cm] (p\r\c) at (\s*\c,\s*\r) {};
  \begin{scope}[on background layer]
    \draw[pregion] (0.5*\s,0.5*\s) rectangle (1.5*\s,1.5*\s);
  \end{scope}
  \mpring{\s}{\s}{0.5*\s}{r}
  \begin{scope}[shift={(3.35*\s,2.2*\s)}, every node/.append style={fr label}]
    \def\dy{0.5}
    \node[sz, minimum size=0.32cm] at (0,0) {};
    \node[anchor=west] at (0.3,0) {tensor};
    \draw[sb] (-0.25,-\dy) -- (0.2,-\dy);
    \node[anchor=west] at (0.3,-\dy) {virtual bond};
    \draw[dualln] (-0.25,-2*\dy) -- (0.2,-2*\dy);
    \node[anchor=west] at (0.3,-2*\dy) {dual lattice};
    \draw[pregion, rounded corners=2pt] (-0.17,-3*\dy-0.15) rectangle (0.13,-3*\dy+0.15);
    \node[anchor=west] at (0.3,-3*\dy) {parent region};
    \node[mpa] at (0,-4*\dy) {};
    \node[anchor=west] at (0.3,-4*\dy) {edge tensor};
    \node[mpc] at (0,-5*\dy) {};
    \node[anchor=west] at (0.3,-5*\dy) {corner matrix};
  \end{scope}
\end{tikzpicture}
\end{equation*}
where each tensor is enclosed by a plaquette of the dual lattice.
Taking these plaquettes as parent regions, their intersections are the dual edges and vertices, with counting numbers $-1$ and $+1$ from Eq.~(\ref{Eq:Kikuchi}).
To define the local partition functions $\ZZ_{r}$, we introduce rank-3 ``edge'' tensors and $\chi \times \chi$ ``corner'' matrices, where the dimension $\chi$ determines the accuracy of the free energy estimate.
The edge tensors and corner matrices are the variational parameters, analogous to the messages of BP, and are chosen to make $\FF_{\mathcal{R}}$ stationary.
The resulting free energy is 
\begin{equation}
\textstyle
\FF_{\mathcal{R}} = -\sum\limits_{v}\log\!\left(
\begin{tikzpicture}[baseline=-0.5ex, scale=0.66, transform shape]
  \begin{scope}[on background layer]
    \draw[pregion] (-0.5,-0.5) rectangle (0.5,0.5);
  \end{scope}
  \node[sz] (zv) at (0,0) {};
  \mpring{0}{0}{0.5}{v}
  \foreach \n in {E,N,W,S} \draw[sb] (zv) -- (v\n);
\end{tikzpicture}\right)
+\sum\limits_{e}\log\!\left(
\begin{tikzpicture}[baseline=-0.5ex, scale=0.66, transform shape]
  \foreach \x/\p in {-0.18/l, 0.18/r} {
    \node[mpc] (\p t) at (\x,0.5) {};
    \node[mpa] (\p m) at (\x,0) {};
    \node[mpc] (\p b) at (\x,-0.5) {};
  }
  \begin{scope}[on background layer]
    \draw[chib] (lt) -- (lm) -- (lb) -- (rb) -- (rm) -- (rt) -- (lt);
  \end{scope}
  \draw[sb] (lm) -- (rm);
\end{tikzpicture}\right)
-\sum\limits_{f}\log\!\left(
\begin{tikzpicture}[baseline=-0.5ex, scale=0.66, transform shape]
  \node[mpc] (f1) at (0.22,0.22) {};  \node[mpc] (f2) at (-0.22,0.22) {};
  \node[mpc] (f3) at (-0.22,-0.22) {}; \node[mpc] (f4) at (0.22,-0.22) {};
  \begin{scope}[on background layer]
    \draw[chib] (f1) -- (f2) -- (f3) -- (f4) -- (f1);
  \end{scope}
\end{tikzpicture}\right)
\label{eq:mpbp}
\end{equation}
for the square lattice, where the second term is shown for a horizontal bond and the third, at a vertex of the dual lattice, contracts the four corner matrices which meet there. At $\chi = 1$ BP is recovered, while as $\chi \to \infty$ the contraction becomes exact. For infinite, reflection-symmetric networks the stationarity conditions coincide with the fixed points of conventional boundary MPS and CTMRG, a connection already present in Baxter's variational formulation of the corner transfer matrix~\cite{Baxter1982}. Away from this case, achieving stationarity of $\FF_{\mathcal{R}}$ can asymptotically double the number of accurate digits in observables relative to conventional boundary MPS and CTMRG schemes \cite{Woolls2026MPBP}, and, because the messages are updated through linear-algebraic truncations rather than the element-wise updates of generalized BP \cite{Tindall2026GBP}, it avoids the instabilities of the latter on complex-valued networks. This construction extends directly to arbitrary planar networks and their dual lattices, for which CTMRG has also recently been formulated as a message passing algorithm \cite{Lukin2026CTMRG}.

\subsection{The loop series \label{sec:loopseries}}
Rather than solving for new messages on larger regions, we can instead keep the BP messages and ask: how do we quantify the error made by BP in approximating the partition function? 
Here, we will briefly switch from the free energy to the partition function $\ZZ$ itself and show that it can be organized as a series with BP as the zeroth order term:
\begin{equation} \label{eq:loopseries}
  \ZZ = \ZZ_{\rm{BP}}\left(1 + \sum_{\ell}
  Z_\ell \right),
\end{equation}
akin to a \emph{loop-gas expansion}~\cite{ChertkovChernyakLoop1,ChertkovChernyakLoop2}. Here, $Z_\ell$ are correction terms, defined on \emph{generalized loops} $\ell$: edge-induced subgraphs $\ell$ in which every vertex has degree at least two. To see this, let us first rescale the self-consistent messages as well as the tensors so that $m^{v\rightarrow v'} \cdot m^{v'\rightarrow v} = 1$ for all $(v,v') \in E$ and $Z^v \prod_{v' \in N(v)}m^{v'\rightarrow v} = 1$ for all $v \in V$, which pulls out the overall factor $\ZZ_{\rm BP} = e^{-\FF_{\rm Bethe}}$. Graphically,
\begin{equation}
\begin{tikzpicture}[baseline=-0.5ex, scale=0.65, transform shape]
    \node[msg, shape border rotate=0,   anchor=apex] (ml) at (-0.4,0) {};
    \node[msg, shape border rotate=180, anchor=apex] (mr) at (0.4,0)  {};
    \begin{scope}[on background layer]\draw[bond] (ml.center) -- (mr.center);\end{scope}
\end{tikzpicture}
\;=\; 1,
\quad
\begin{tikzpicture}[baseline=-0.5ex, scale=0.65, transform shape]
    \node[zten] (zv) at (0,0) {$Z^{v}$};
    \node[msg, shape border rotate=270, anchor=apex] (mN) at (0, 0.8) {};
    \node[msg, shape border rotate=90,  anchor=apex] (mS) at (0,-0.8) {};
    \node[msg, shape border rotate=180, anchor=apex] (mE) at (0.8,0)  {};
    \node[msg, shape border rotate=0,   anchor=apex] (mW) at (-0.8,0) {};
    \begin{scope}[on background layer]\draw[bond] (mN.center) -- (zv.north);\end{scope}
    \begin{scope}[on background layer]\draw[bond] (mS.center) -- (zv.south);\end{scope}
    \begin{scope}[on background layer]\draw[bond] (mE.center) -- (zv.east);\end{scope}
    \begin{scope}[on background layer]\draw[bond] (mW.center) -- (zv.west);\end{scope}
\end{tikzpicture}
\;=\; 1 .
\label{eq:bp-normalization}
\end{equation}
We can then perform a simple resolution of the identity on each edge of the tensor network in terms of (i) a message projector $m^{v'\rightarrow v} \otimes m^{v \rightarrow v'}$ and (ii) an excitation projector onto its complement, $\mathcal{P}_{vv'}=\mathbf{1} - m^{v'\rightarrow v} \otimes m^{v \rightarrow v'}$,
\begin{equation}
\begin{tikzpicture}[baseline=-0.5ex, scale=0.65, transform shape]
    \draw[bond] (0,0) -- (1.8,0);
\end{tikzpicture}
\;=\;
\begin{tikzpicture}[baseline=-0.5ex, scale=0.65, transform shape]
    \node[msg, shape border rotate=180, anchor=apex] (ml) at (0.6,0) {};
    \node[msg, shape border rotate=0,   anchor=apex] (mr) at (2.3,0) {};
    \begin{scope}[on background layer]\draw[bond] (0,0) -- (ml.center);\end{scope}
    \begin{scope}[on background layer]\draw[bond] (mr.center) -- (2.9,0);\end{scope}
\end{tikzpicture}
\;+\;
\begin{tikzpicture}[baseline=-0.5ex, scale=0.65, transform shape]
    \draw[exc] (0,0) -- (1.8,0);
    \node[proj] at (0.9,0) {};
\end{tikzpicture}
\;.
\label{eq:bp-excitation-projector}
\end{equation}
The contraction $\mathcal Z$ is then exactly the sum over all $2^{|E|}$ ways of placing either a message or an excitation projector on each bond. Owing to the self-consistency condition of Eq.~(\ref{Eq:TNMessageUpdate}), most of these terms vanish. Self-consistency ensures that the messages are orthogonal to $\mathcal{P}$, and so any configuration in which a tensor has exactly \emph{one} incident excitation contracts to zero:
\begin{equation}
\begin{tikzpicture}[baseline=-0.5ex, scale=0.65, transform shape]
    \node[zten] (zv) at (0,0) {$Z^{v}$};
    \node[msg, shape border rotate=270, anchor=apex] (mN) at (0, 0.8) {};
    \node[msg, shape border rotate=90,  anchor=apex] (mS) at (0,-0.8) {};
    \node[msg, shape border rotate=0,   anchor=apex] (mW) at (-0.8,0) {};
    \begin{scope}[on background layer]\draw[bond] (mN.center) -- (zv.north);\end{scope}
    \begin{scope}[on background layer]\draw[bond] (mS.center) -- (zv.south);\end{scope}
    \begin{scope}[on background layer]\draw[bond] (mW.center) -- (zv.west);\end{scope}
    \draw[exc] (zv.east) -- (2.2,0);
    \node[proj] at (1.3,0) {};
\end{tikzpicture}
\;=\;
\begin{tikzpicture}[baseline=-0.5ex, scale=0.65, transform shape]
    \node[msg, shape border rotate=0, anchor=apex] (m) at (0,0) {};
    \begin{scope}[on background layer]\draw[bond] (m.center) -- (0.3,0);\end{scope}
    \draw[exc] (0.3,0) -- (2.1,0);
    \node[proj] at (1.2,0) {};
\end{tikzpicture}
\;=\; 0 .
\label{eq:bp-excitation-overlap}
\end{equation}
The only surviving configurations are therefore the generalized loops. For example on a small $2 \times 3$ network, only $5$ of the $2^{7}=128$ possible configurations  are non-zero:
\begin{equation}
\resizebox{0.84\columnwidth}{!}{%
\begin{tikzpicture}[baseline={([yshift=-0.5ex] current bounding box.center)}, 
    sb/.append style={line width=2pt},
    le/.style={exc, line width=2pt},
    lp/.style={proj, minimum size=0.22cm, line width=1pt}]
  \def\d{1.62}
  \def\ladder{%
    \foreach \r in {0,1,2} \foreach \c in {0,1}
      \node[sz] (n\r\c) at (\d*\c,-\d*\r) {};}
  \ladder
  \foreach \u/\v in {n00/n01, n10/n11, n20/n21, n00/n10, n10/n20, n01/n11, n11/n21}
    \draw[sb] (\u) -- (\v);
  \node[font=\Large] at (2.32,-\d) {$=$};
  \begin{scope}[shift={(3.02,0)}]
    \ladder
    \foreach \r in {0,1,2} { \hmsgs{0}{-\d*\r}{\d} }
    \foreach \r in {0,1} { \vmsgs{0}{-\d*\r}{\d} \vmsgs{\d}{-\d*\r}{\d} }
  \end{scope}
  \node[font=\Large] at (5.34,-\d) {$+$};
  \begin{scope}[shift={(6.04,0)}]
    \ladder
    \foreach \u/\v in {n10/n11, n20/n21, n10/n20, n11/n21}
      \draw[le] (\u) -- (\v) node[lp, midway] {};
    \hmsgs{0}{0}{\d}
    \vmsgs{0}{0}{\d} \vmsgs{\d}{0}{\d}
  \end{scope}
  \node[font=\Large] at (8.36,-\d) {$+$};
  \begin{scope}[shift={(9.06,0)}]
    \ladder
    \foreach \u/\v in {n00/n01, n10/n11, n00/n10, n01/n11}
      \draw[le] (\u) -- (\v) node[lp, midway] {};
    \hmsgs{0}{-2*\d}{\d}
    \vmsgs{0}{-\d}{\d} \vmsgs{\d}{-\d}{\d}
  \end{scope}
  \node[font=\Large] at (11.38,-\d) {$+$};
  \begin{scope}[shift={(12.08,0)}]
    \ladder
    \foreach \u/\v in {n00/n01, n20/n21, n00/n10, n10/n20, n01/n11, n11/n21}
      \draw[le] (\u) -- (\v) node[lp, midway] {};
    \hmsgs{0}{-\d}{\d}
  \end{scope}
  \node[font=\Large] at (14.40,-\d) {$+$};
  \begin{scope}[shift={(15.10,0)}]
    \ladder
    \foreach \u/\v in {n00/n01, n10/n11, n20/n21, n00/n10, n10/n20, n01/n11, n11/n21}
      \draw[le] (\u) -- (\v) node[lp, midway] {};
  \end{scope}
\end{tikzpicture}}
\label{eq:bp-loop-series-small-example}
\end{equation}

\subsection{From loops to clusters \label{sec:clusters}}

Although the \emph{loop series} Eq.~(\ref{eq:loopseries}) is formally exact, truncating it can lead to poor approximations for large systems. The reason is elementary: partition functions change \emph{multiplicatively} under local perturbations, and so products of disconnected loops proliferate as the system grows. The natural object to expand is instead the free energy $\FF = -\log \ZZ$, which is extensive. Taking the logarithm reorganizes the series into a sum over geometrically \emph{connected} clusters,
\begin{equation} \label{eq:clusterexpinformal}
    \FF = \FF_{\rm Bethe} + \sum_{\text{connected clusters}} \FF_{\text{cluster}},
\end{equation}
where each $\FF_{\text{cluster}}$ can be expressed as tensor network contractions restricted to the cluster. Several variants exist in the literature, differing in the precise form of the cluster contribution, such as the Koteck\'y--Preiss~\cite{Kotecky1986}, cluster-cumulant~\cite{Welling2012CCE}, region-based~\cite{Gray2025LoopCluster} and partitioned~\cite{Evenbly2025Partitioned} expansions.

One practical approach is to choose a set of regions $\mathcal{R}$ and, for each region $r$, form a local \emph{cluster} by contracting its tensors exactly with the normalized BP messages on its boundary edges.
This gives the local partition function $\ZZ_r$ of Eq.~(\ref{Eq:RegionFreeEnergy}) with BP messages as its environment, and each can be computed independently.
If the regions are disjoint, the free energy is naturally approximated by the sum of their local free energies, $\FF \approx -\sum_r \log \ZZ_r$, so that the network is contracted as a product of independent clusters.
For example, splitting a $4\times4$ grid into four $2\times2$ regions gives
\begin{equation}
\resizebox{0.85\linewidth}{!}{%
\begin{tikzpicture}[baseline=-0.5ex,
    cmsg/.style={sm, minimum height=0.15cm, line width=0.8pt, inner sep=0.5pt}]
  \def\px#1{0.75*#1 + (#1>1)*0.35}
  \def\py#1{1.3 - 0.75*#1 - (#1>1)*0.35}
  \foreach \r in {0,...,3} { \foreach \c in {0,...,3} {
    \node[sz] (a\r\c) at ({\px{\c}},{\py{\r}}) {}; } }
  \foreach \r in {0,...,3} { \foreach \c [evaluate=\c as \cn using int(\c+1)] in {0,1,2} {
    \draw[sb] (a\r\c) -- (a\r\cn); } }
  \foreach \c in {0,...,3} { \foreach \r [evaluate=\r as \rn using int(\r+1)] in {0,1,2} {
    \draw[sb] (a\r\c) -- (a\rn\c); } }
  \begin{scope}[on background layer]
    \foreach \r/\c in {0/0, 0/2, 2/0, 2/2} {
      \pgfmathtruncatemacro{\rn}{\r+1}
      \pgfmathtruncatemacro{\cn}{\c+1}
      \draw[pregion] ($(a\r\c)+(-0.38,0.38)$) rectangle ($(a\rn\cn)+(0.38,-0.38)$);
    }
  \end{scope}
  \node[text=regcol!80!black] at ($(a00)+(-0.5,0.55)$) {$r$};
  \node[anchor=east] at (-0.5,0) {$\ZZ \;=$};
  \node at (3.3,0) {$\approx$};
  \begin{scope}[shift={(4.0,0)}]
    \foreach \r in {0,...,3} { \foreach \c in {0,...,3} {
      \node[sz] (b\r\c) at ({\px{\c}},{\py{\r}}) {}; } }
    \foreach \r in {0,...,3} { \draw[sb] (b\r0) -- (b\r1); \draw[sb] (b\r2) -- (b\r3); }
    \foreach \c in {0,...,3} { \draw[sb] (b0\c) -- (b1\c); \draw[sb] (b2\c) -- (b3\c); }
    \foreach \i in {0,...,3} {
      \draw[sb] (b\i1) -- ++(0.45,0);  \node[cmsg, shape border rotate=180, anchor=apex] at ($(b\i1)+(0.3,0)$) {};
      \draw[sb] (b\i2) -- ++(-0.45,0); \node[cmsg, shape border rotate=0,   anchor=apex] at ($(b\i2)+(-0.3,0)$) {};
      \draw[sb] (b1\i) -- ++(0,-0.45); \node[cmsg, shape border rotate=90,  anchor=apex] at ($(b1\i)+(0,-0.3)$) {};
      \draw[sb] (b2\i) -- ++(0,0.45);  \node[cmsg, shape border rotate=270, anchor=apex] at ($(b2\i)+(0,0.3)$) {};
    }
    \draw[regcol, line width=1pt, dashed, rounded corners=6pt]
      ($(b00)+(-0.38,0.38)$) rectangle ($(b11)+(0.55,-0.55)$);
    \node[text=regcol!80!black] at ($(b00)+(-0.5,0.6)$) {$\ZZ_{r}$};
  \end{scope}
\end{tikzpicture}}
\label{eq:bp-cluster-approx}
\end{equation}
Each cluster is itself a sum of the BP term and the loop corrections it contains. Their product therefore already includes every combination of these corrections across regions, which a truncated loop series would have to enumerate individually.

To capture all of the short loops, however, we need \emph{overlapping} regions.
Unlike the loop series, the sum $-\sum_r \log \ZZ_r$ then over-counts contributions shared between regions.
To correct for this we close the regions under intersection and weight the free energy of each cluster by its counting number, given by Eq.~(\ref{Eq:Kikuchi}).
This yields the region-based loop cluster expansion:
\begin{equation}
\FF \approx -\sum_{r \in \mathcal{R}} c_r \log \ZZ_r~,
\label{eq:region-cluster}
\end{equation}
which is precisely the region free energy $\FF_{\mathcal{R}}$ of Eq.~\eqref{Eq:RegionFreeEnergy}, now evaluated at the BP messages rather than made stationary. It breaks an intractable global contraction into many small, independent local contractions which can be performed in parallel.

As in the loop series, using converged BP messages on the boundary brings a major simplification.
Any tree-like part of a region can be absorbed into the boundary messages by repeated use of the fixed point equations, so that $\ZZ_r$ reduces exactly to the contraction of the largest generalized loop contained in $r$. For example:
\begin{equation}
\resizebox{0.6\linewidth}{!}{%
\begin{tikzpicture}[baseline=-0.5ex,
    dbox/.style={draw=black!45, dashed, line width=1pt, rounded corners=4pt}]
  \def\bmsg#1#2{%
    \draw[sb] (#1.#2) -- ($(#1)+(#2:0.45)$);
    \pgfmathsetmacro{\rot}{#2+180}
    \node[sm, shape border uses incircle, shape border rotate=\rot, anchor=apex] at ($(#1)+(#2:0.36)$) {};}
  \node[sz] (h1) at (0,0.9) {};
  \node[sz] (a) at (1.5,0.9) {};
  \node[sz] (b) at (1.5,-0.9) {};
  \node[sz] (c) at (2.9,0) {};
  \node[sz] (h2) at (4.0,-1.1) {};
  \foreach \u/\v in {h1/a, a/b, a/c, b/c, c/h2} \draw[sb] (\u) -- (\v);
  \foreach \n/\ang in {h1/90, h1/180, h1/270, a/90, b/180, b/270, c/30, h2/0, h2/225}
    { \bmsg{\n}{\ang} }
  \foreach \n in {h1, h2}
    \draw[dbox] ($(\n)+(-0.85,-0.85)$) rectangle ($(\n)+(0.85,0.85)$);
  \node[font=\Large] at (5.2,0) {$=$};
  \begin{scope}[shift={(5.0,0)}]
    \node[sz] (a) at (1.5,0.9) {};
    \node[sz] (b) at (1.5,-0.9) {};
    \node[sz] (c) at (2.9,0) {};
    \foreach \u/\v in {a/b, a/c, b/c} \draw[sb] (\u) -- (\v);
    \foreach \n/\ang in {a/90, a/180, b/180, b/270, c/30, c/-45}
      { \bmsg{\n}{\ang} }
  \end{scope}
\end{tikzpicture}}
\label{eq:bp-cluster-gloop-reduction}
\end{equation}
Thus we only need generalized loops as our largest regions in $\mathcal{R}$, and any region generated when closing $\mathcal{R}$ under intersection likewise reduces to the largest generalized loop it contains, meaning many such regions combine or cancel.

\begin{figure}
    \centering
    \includegraphics[width=0.75\linewidth]{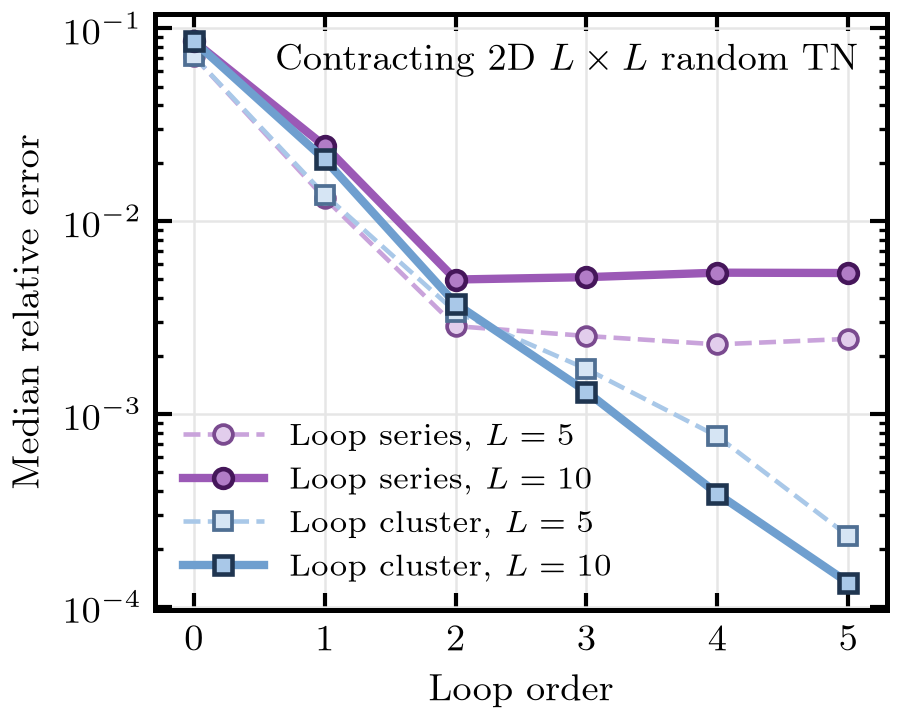}
    \caption{
    Median relative error in $\ZZ$, over 50 samples, of the loop series and loop cluster expansions for random $L{\times}L$ square-lattice tensor networks with bond dimension $D = 4$, whose tensor entries are drawn from a Gaussian distribution with mean 0.6 and variance 1. 
    At loop order $m$ the generalized loops (regions) are all edge-connected unions of up to $m$ plaquettes, with $m = 0$ corresponding to BP. 
    Calculations were performed with \texttt{quimb}~\cite{gray2018quimb}.
    }
    \label{fig:loop-series-vs-cluster}
\end{figure}

Figure~\ref{fig:loop-series-vs-cluster} compares the loop series and loop cluster expansions for contracting random $L{\times}L$ tensor networks. 
Both are organized by \emph{loop order} $m$: the generalized loops, or regions, are all edge-connected unions of up to $m$ plaquettes, with $m = 0$ corresponding to BP. 
Both expansions initially reduce the error rapidly, but the loop series plateaus from $m = 2$, since the products of disconnected loops it omits proliferate with system size. 
The cluster expansion, which includes these products automatically, instead keeps improving with $m$ and shows no loss of accuracy at larger $L$.
This is consistent with the behavior expected whenever the loop contributions decay sufficiently quickly with their size, a condition made precise in Sec.~\ref{sec:guarantees}, where a closely related cluster expansion is provably convergent.

Both expansions apply readily to expectation values $\langle O \rangle = \exp(-[\FF[O] - \FF[\id]])$ of a local operator $O$, evaluated with the BP messages of $\ZZ[\id] = \langle\psi\vert\psi\rangle$. Loops and regions which do not intersect the support of $O$ contribute equally to both free energies and cancel in the difference, so only corrections near $O$ are needed. The fixed point condition is, however, broken on the sites where $O$ acts, so generalized loops with degree one at those sites also contribute.

\section{Guarantees and foundational results \label{sec:guarantees}}

Given the success of BP in practice, it is natural to ask under what conditions it should be a good approximation, and what kinds of physics it can capture. The loop series of Sec.~\ref{sec:corrections} \cite{ChertkovChernyakLoop1,ChertkovChernyakLoop2,gomez2007truncatingloopseriesexpansion,Sudderth2008,EvenblyLoopSeries} describes a ``loop gas'' around the BP fixed point, and reorganizing it into the cluster expansion of Eq.~(\ref{eq:clusterexpinformal}) allows rigorous techniques from lattice statistical mechanics~\cite{Kotecky1986,FriedliVelenik2017,Helmuth_2019} to be brought to bear on these questions~\cite{Midha_Zhang_BP,Midha_Sommers_BP}. The results below take a ``cluster'' to be a geometrically connected collection of generalized loops, following Koteck\'y and Preiss; we expect similar guarantees to hold for the region-based form of Eq.~(\ref{eq:region-cluster}).

\subsection{Provably efficient cluster-corrected BP}
The cluster expansion consists of geometrically connected collections of generalized loops. Because these excitations are connected, only $O(\Delta^m)$ clusters of weight at most $m$ touch any given vertex of a graph of degree $\Delta=O(1)$, where the weight of a cluster is the total number of edges in its loops. As a result, we can expect convergence of the expansion when the loop contributions $Z_\ell$ of Sec.~\ref{sec:loopseries} decay faster than the exponential growth of the number of clusters.  This is captured by the \emph{decay of loops} condition of Ref.~\cite{Midha_Zhang_BP},
\begin{equation} \label{eq:decayofloops}
  |Z_\ell| \leq e^{-c|\ell|}, \qquad c > c_0 = O(\log \Delta),
\end{equation}
which implies the Koteck\'y--Preiss convergence criterion~\cite{Kotecky1986}. Truncating the free energy expansion of Eq.~(\ref{eq:clusterexpinformal}) to clusters of total weight at most $m$ gives the guarantee:
\begin{equation}
  \left|\FF_m - \FF\right| \leq O\left(N e^{-(c-c_0)(m+1)}\right)
\end{equation}
at a computational cost of $N e^{O(m)}$ for $N$ tensors. The Bethe free energy is the zeroth-order term, $\FF_0 = \FF_{\rm Bethe}$, so BP alone approximates the free energy density $\FF/N$ to within $O(e^{-(c-c_0)})$. Further, clusters up to $m = O(\log N)$ reach an additive free-energy error of $1/\poly(N)$, enabling $\poly(N)$ contraction time given decay of loops~\cite{Helmuth_2019,Borgs2020,borgs2022,Midha_Zhang_BP}.

The cluster expansion also makes the \emph{locality} of BP explicit~\cite{Helmuth_2019,Mann2024,Wild2023,Midha_Locality}. Consider an observable $O_A$ (normalized to $\|O_A\|_{\op} = 1$) on a connected region $A$. The log expectation value $\log\expval{O_A}$ can be computed by analyzing the cluster expansion of $-(\FF[O_A] - \FF[\id])$ using the BP messages of $\ZZ[\id] = \langle\psi\vert\psi\rangle$. Here, clusters not touching $A$ cancel out, and decay of loops applied to the remaining clusters gives $\expval{O_A}$ to within a multiplicative error $\eta$ in time $\poly(1/\eta, N)$~\footnote{Technically, to show this we need to account for \emph{strings} that can terminate on the observable insertion and may not vanish, and establish their decay as well. Usually, the decay of loops and the decay of these strings go hand in hand; see~\cite{Midha_Sommers_BP} for details.}. The same argument, when applied to the connected correlator $C_\psi(O_A,O_B) = \expval{O_AO_B} - \expval{O_A}\expval{O_B}$ shows that only clusters spanning from $A$ to $B$ survive in the expansion~\cite{Midha_Sommers_BP}. For instance, $C_\psi(O_1,O_{16})$ on a $4\times4$ grid has clusters of the form:

\begin{equation*}
\scalebox{0.6}{%
\begin{tikzpicture}[
  baseline={([yshift=-0.65ex] current bounding box.center)},
  zten/.style={circle, draw=black, line width=1pt, fill=tenfill,
    minimum size=8mm, inner sep=0pt, text=black},
  opten/.style={circle, draw=black, line width=1pt, fill=opmaroon,
    minimum size=8mm, inner sep=0pt, text=black}
]
\def\dx{1.9}
\def\dy{1.9}
\foreach \r in {0,...,3}{
  \foreach \c in {0,...,3}{
    \pgfmathtruncatemacro{\n}{\r*4+\c+1}
    \node[zten] (z\c\r) at (\c*\dx,-\r*\dy) {$Z^{\n}$};
  }
}
\node[opten] (z00) at (0,0) {$Z^{1}$};
\node[opten] (z33) at (3*\dx,-3*\dy) {$Z^{16}$};
\foreach \a/\b in {z00/z10, z10/z20, z20/z30, z30/z31, z31/z32, z32/z33,
    z00/z01, z01/z02, z02/z12, z12/z22, z22/z23, z23/z33,
    z11/z21, z21/z22, z12/z11}
  \draw[exc] (\a) -- (\b) node[proj, midway] {};
\foreach \a/\b in {z01/z11, z21/z31, z22/z32, z03/z13, z13/z23} {\hmsgpair{\a}{\b}}
\foreach \a/\b in {z02/z03, z10/z11, z12/z13, z20/z21} {\vmsgpair{\a}{\b}}
\end{tikzpicture}%
}
\end{equation*}
These spanning clusters have weight $m \geq {\rm dist}(A,B)$ and, provided the strings terminating on the insertions decay like the closed loops~\cite{Midha_Sommers_BP}, magnitude suppressed by $\sim e^{-cm}$, with $c>c_0$ outweighing the growth of such clusters, resulting in:
\begin{equation}
  |C_\psi(O_A,O_B)| \leq O\left(e^{-{\rm dist}(A,B)/\xi}\right),
\end{equation}
with $\xi \leq O\left(1/(c-c_0)\right)$, the analogue of a gapped transfer matrix for a matrix product state~\cite{FriedliVelenik2017,Kliesch2014}. Therefore, critical states whose correlations decay algebraically cannot satisfy this decay of loops and strings, consistent with the slow convergence of BP expansions near the critical point of the two-dimensional transverse field Ising model~\cite{Midha_Sommers_BP} (see also Sec.~\ref{sec:outlook}).

\subsection{Rigorous guarantees for injective PEPS}
\begin{figure}[t]
\centering
\begin{tikzpicture}[x=4.8cm, y=0.8cm, font=\footnotesize,
    gbar/.style={draw=zedge, line width=0.8pt, rounded corners=1.5pt},
    hbar/.style={draw=loopred, line width=0.8pt, fill=loopred!15, rounded corners=1.5pt},
    guide/.style={draw=black!35, densely dotted, line width=0.6pt},
    rowlab/.style={anchor=east, align=right, text width=2.9cm, inner sep=0pt}]
  \def\ess{0.18}\def\es{0.42}\def\eh{0.72}
  \def\h{0.25}
  \draw[guide] (\es,-0.75)  -- (\es,2-\h);
  \draw[guide] (\ess,-0.75) -- (\ess,1-\h);
  \draw[guide] (\eh,-0.75)  -- (\eh,0-\h);
  \draw[guide] (1,-0.75)    -- (1,3-\h);
  \node[rowlab] at (-0.05,3) {fixed point exists};
  \draw[gbar, fill=tenfill!45] (0,3-\h) rectangle (1,3+\h);
  \node[rowlab] at (-0.05,2) {unique fixed point,\\ found efficiently};
  \draw[gbar, fill=zfill!50] (0,2-\h) rectangle (\es,2+\h);
  \node[rowlab] at (-0.05,1) {decay of loops,\\ efficient contraction};
  \draw[gbar, fill=zfill] (0,1-\h) rectangle (\ess,1+\h);
  \node[rowlab] at (-0.05,0) {\textsf{postBQP}-complete\\ contraction};
  \draw[hbar] (\eh,0-\h) rectangle (1,0+\h);
  \draw[-{Stealth[length=2mm]}, line width=0.7pt] (0,-0.75) -- (1.09,-0.75) node[right=1pt] {$\varepsilon$};
  \foreach \x/\l in {0/0, \ess/{\varepsilon_{**}}, \es/{\varepsilon_{*}}, \eh/{\varepsilon_{h}}, 1/1} {
    \draw[line width=0.6pt] (\x,-0.63) -- (\x,-0.87);
    \node[anchor=north, inner sep=2pt] at (\x,-0.87) {$\l$};
  }
  \node[anchor=north west, inner sep=0pt, text=black!65, font=\scriptsize, align=left] at (0,-1.45) {$\leftarrow$ high $T$,\\ \phantom{$\leftarrow$} deep within a phase};
  \node[anchor=north, inner sep=0pt, text=black!65, font=\scriptsize] at (1,-1.45) {not injective};
\end{tikzpicture}
\caption{Rigorous guarantees for BP on an $\varepsilon$-injective PEPS, for constant bond dimension and degree (Sec.~\ref{sec:guarantees})~\cite{Midha_Locality}. Each bar shows the range of $\varepsilon$ over which a property is guaranteed. Here $\varepsilon = 0$ corresponds to isometric tensors and $\varepsilon < 1$ to injectivity. Injectivity guarantees existence of BP fixed points, and \emph{strong injectivity} $\varepsilon < \varepsilon_{*}$ guarantees uniqueness and the rapid convergence of message passing to the fixed point. For $\varepsilon < \varepsilon_{**}$ decay of loops also holds, so the free energy and local observables can be computed in polynomial time and correlations decay exponentially. For $\varepsilon > \varepsilon_{h}$ contraction is \textsf{postBQP}-complete~\cite{harley2025computationalcomplexityinjectiveprojected} in the worst case. Small $\varepsilon$ corresponds to high-temperature states and states deep within a gapped phase. Threshold positions are schematic.}
\label{fig:foundational}
\end{figure}
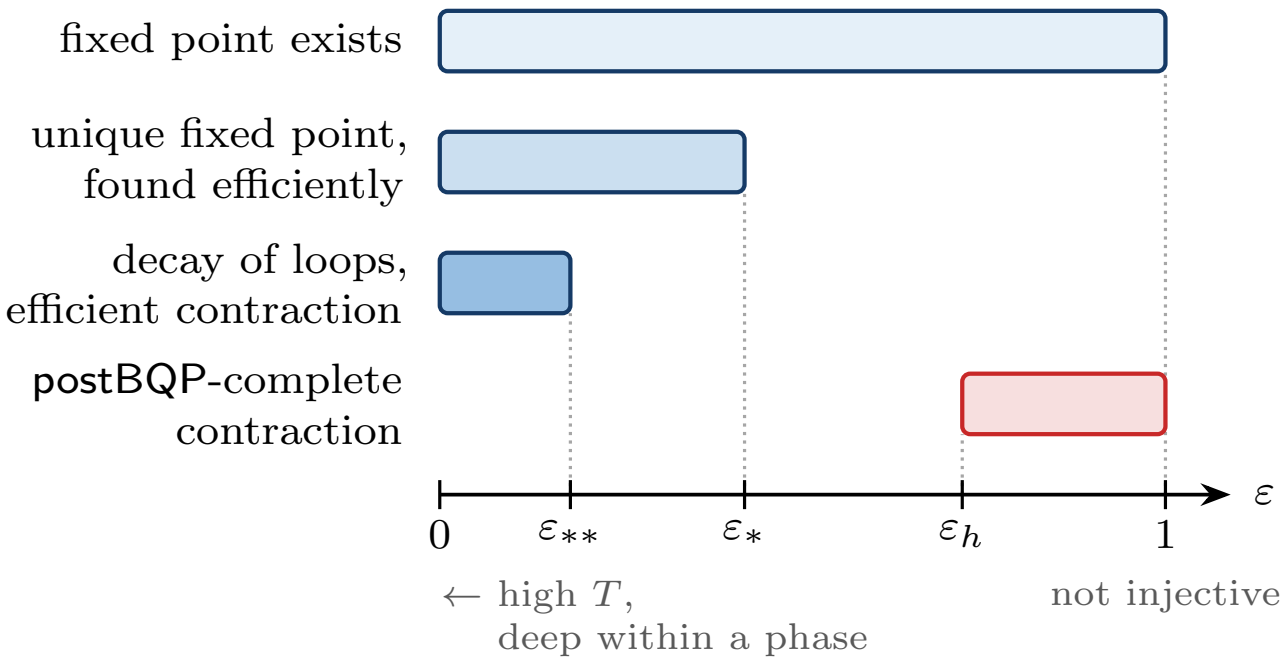

Which quantum many-body states, represented as PEPS, have (i) a BP fixed point and (ii) decay of loops around it? Rather than tackle the \emph{representation problem} of rigorously converting, for example, a ground or thermal state into a tensor network, one can ask which local conditions on the tensors of a PEPS guarantee (i) and (ii). The natural one is \emph{injectivity}: viewing each $T^{v}$ making up a TN representation of $\vert \psi \rangle$ as a matrix from its virtual indices to its physical index, with leading singular value one, a PEPS is $\varepsilon$-injective if $(1-\varepsilon)I \preceq T^{v\dagger} T^{v} \preceq I$ for every $v$. Here $\varepsilon = 0$ corresponds to isometric tensors and $\varepsilon < 1$ to injectivity.

Injective PEPS are unique ground states of local parent Hamiltonians~\cite{PerezGarcia2008,cirac2021matrix}, which are gapped for $\varepsilon \ll 1$~\cite{schuch2011classifying}, so small $\varepsilon$ corresponds to states deep within a phase or to purified thermal states above a threshold temperature. For constant bond dimension and degree there are thresholds $\varepsilon_{**} \leq \varepsilon_* < 1$ such that $\varepsilon < 1$ guarantees the \emph{existence} of a BP fixed point, $\varepsilon < \varepsilon_*$ its \emph{uniqueness} and the rapid convergence of message passing to it, generalizing classical conditions for loopy BP~\cite{Tatikonda2002,heskes2004uniqueness,Mooij2005}. Finally, $\varepsilon < \varepsilon_{**}$ ensures decay of loops, while above a further threshold $\varepsilon_h$ contraction is \textsf{postBQP}-complete in the worst case~\cite{Anshu_2024,harley2025computationalcomplexityinjectiveprojected} (summarized in Fig.~\ref{fig:foundational}).

These thresholds are \emph{worst-case} and do not set the boundary of convergence in practice. Certain high-temperature Gibbs states, noisy quantum circuits and random Gaussian PEPS of large physical dimension provably satisfy them~\cite{Midha_Locality}, consistent with the convergent cluster expansions known for high-temperature quantum Gibbs states~\cite{Kliesch2014,Harrow2020,Mann2024}.

\section{Software and computational frameworks \label{sec:software}}

One of the appeals of the belief propagation framework is its simplicity. The algorithm consists of a single local update, Eq.~(\ref{Eq:TNMessageUpdate}), repeated until convergence, and so it is straightforward to implement on top of any library capable of contracting a handful of tensors.
For the same reason it is easy to apply BP to networks of, for instance, sparse, (non-)Abelian symmetric or fermionic tensors \cite{Mortier2025Fermionic,Gao2025Fermionic}.

A number of open-source packages now provide BP and its extensions as core functionality for tensor networks of arbitrary geometry. In Python, the \texttt{quimb} library \cite{gray2018quimb} supports BP-based contraction, gauging and compression of general tensor networks alongside the loop series \cite{EvenblyLoopSeries} and loop cluster expansions \cite{Gray2025LoopCluster} discussed in Sec.~\ref{sec:corrections}, as well as boundary MPS and generalized BP \cite{Woolls2026MPBP,Tindall2026GBP}. In Julia, the \texttt{ITensorNetworks.jl} \cite{ITensorNetworks} and \texttt{TensorNetworkQuantumSimulator.jl} \cite{TNQS} packages, built on \texttt{ITensors.jl} \cite{Fishman2022ITensor}, provide BP-based contraction, gauging and time evolution on general graphs. \texttt{TensorNetworkQuantumSimulator.jl} is geared towards the simulation of quantum circuits and dynamics and has a number of extensions beyond BP such as CTMRG and boundary MPS, implemented from the perspective of message passing. The \texttt{PEPSKit.jl} package \cite{Brehmer2026PEPSKit}, aimed at infinite PEPS, uses BP to gauge states and to initialize CTMRG environments, with native support for symmetric and fermionic tensors. In terms of code design, the fact that so many tensor network contraction algorithms can be formulated in the language of BP, as exemplified by this Perspective, means that more code and data structures can be shared across different algorithms.

The structure of BP is also particularly well suited to modern hardware. Each message update involves only a single tensor and its incident messages, and all updates within a sweep are independent of one another. A sweep therefore amounts to a large batch of small, dense contractions, which is exactly the workload graphics processing units (GPUs) are designed for. The same is true of the loop and cluster corrections of Sec.~\ref{sec:corrections}, where every region is contracted independently with messages on its boundary, and of CTMRG, when formulated as message passing \cite{Lukin2026CTMRG, Woolls2026MPBP}. This combination of parallelism and locality means BP-based approaches are well suited to adoption on modern high performance computing architectures.

\begin{figure}
    \centering
    \includegraphics[width=0.9\linewidth]{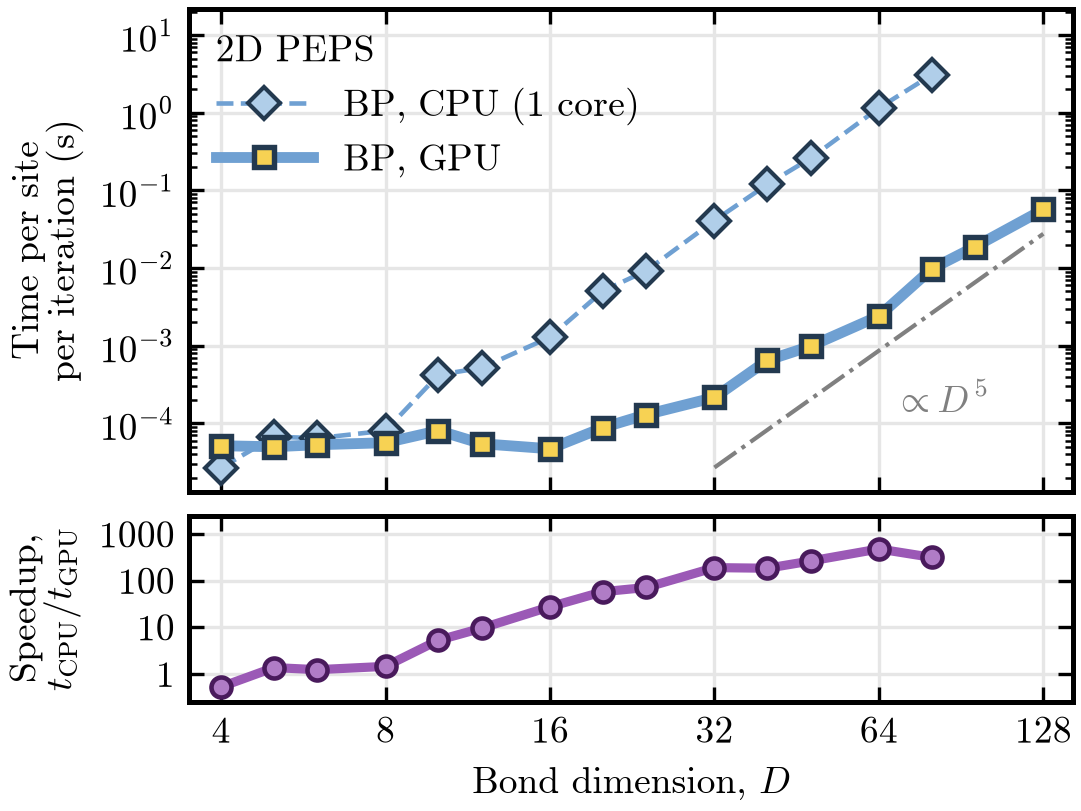}
    \caption{
    Time per site of a single belief propagation (BP) iteration on CPU and GPU (top), and the resulting GPU speedup (bottom), as a function of bond dimension, $D$, for the norm of a 2D square PEPS. 
    Timings were taken on an NVIDIA GH200 Grace Hopper Superchip, using a single core of its 72-core Grace CPU (Arm Neoverse V2, 3.4 GHz) and its H100 GPU, in float32 with \texttt{quimb}~\cite{gray2018quimb} and \texttt{jax}~\cite{jax2018github}.
    }
    \label{fig:su-vs-bp-cpu-vs-gpu}
\end{figure}

In Fig.~\ref{fig:su-vs-bp-cpu-vs-gpu} we compare the CPU and GPU performance of BP iterations on the norm of a large square lattice tensor network state of bond dimension $D$.
We show the time required for a single BP iteration per site, which scales as $D^{5}$. Moving to the GPU reduces the cost of a BP iteration by over two orders of magnitude at large $D$, bringing substantial PEPS bond dimensions of $D = 128$ within reach at a fraction of a second per site.

\section{Applications \label{sec:applications}}

Tensor network belief propagation is flexible enough to treat systems in two or three dimensions, or on arbitrary graphs, both in and out of equilibrium. It is therefore being rapidly adopted for the study of challenging physical models, for the simulation of quantum circuits and, increasingly, for classical inference tasks. Below we focus on some recent examples.

\subsection{Quantum circuit and quantum dynamics simulation}

\begin{figure}
\centering
\includegraphics[width=\columnwidth]{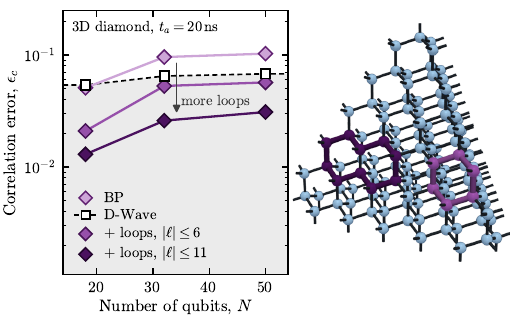}
\caption{Error $\epsilon_c$ in the two-point correlations after quantum annealing of an Ising spin glass on the three-dimensional diamond lattice, for D-Wave's quantum processor \cite{King2025} and for tensor network simulations using BP, with correlators $\langle \sigma^{z}_{i}\sigma^{z}_{j} \rangle$ measured using loop corrections with up to 6 and 11 edges. The shaded region lies below the error of the processor. Right: the norm network $\ZZ = \langle\psi|\psi\rangle$ on the diamond lattice, with a 6-edge and a 10-edge loop highlighted. Data from Ref.~\cite{tindall2026annealing} and obtained using the \texttt{TensorNetworkQuantumSimulator.jl} package.}
\label{Fig:DWave}
\end{figure}

The simulation of quantum dynamics is where tensor network BP has arguably had its largest impact so far, for several reasons. Time evolution under short-ranged Hamiltonians is straightforward to perform within the BP approximation (see Sec.~\ref{sec:using}) and is adaptable to arbitrary lattices and graphs.
Moreover, the low cost of each time step allows very large bond dimensions, which is essential for capturing the entanglement generated during the evolution.

Beyond initial proof-of-principle calculations~\cite{Alkabetz2021, Sahu2022}, the first application of tensor network belief propagation to a frontier time-dependent problem was the simulation of IBM's kicked Ising experiment on a 127-qubit heavy-hexagon processor~\cite{Kim2023}. Tindall et al.\ \cite{Tindall2024Efficient} used a tensor network matching the geometry of the heavy-hexagon lattice, contracted approximately with BP, and obtained results significantly more accurate and precise than those of the quantum processor. The accuracy was attributed to the tree-like structure of correlations in the wavefunction, resulting from the low connectivity and long loops of the heavy-hexagon lattice.
BP can also be applied in the Heisenberg picture, evolving the observable rather than the state and so avoiding certain types of entanglement growth.
Begušić et al.~\cite{begusic2023fast} simulated the same kicked Ising experiment as Ref.~\onlinecite{Kim2023} in this way, using BP both to evolve each observable, represented as a PEPO, backwards in time and to evaluate the final PEPS--PEPO--PEPS expectation value as in Eq.~\eqref{Eq:BPGlobalExpectation}.

Another route was taken by Park, Gray and Chan \cite{Park2025IFBP}. Rather than evolving a state, they applied BP with MPS messages to the tensor network influence functional~\cite{Lerose2021Influence,Ye2021IF}, which describes the dynamics of a local region by integrating out the rest of the system in space and time. In the language of Sec.~\ref{sec:corrections}, each site's world-line is a block and the influence functionals are the messages between neighboring blocks, so that the result becomes exact with increasing MPS bond dimension when the spatial graph is a tree. The resulting influence functional BP is accurate on locally tree-like lattices, and with cluster corrections it improves on the state of the art for quench dynamics of the two-dimensional transverse field Ising model. Though not framed in the language of BP, similar sweeping algorithms have been formulated for studying dynamics in 1D using transverse contractions with temporal MPS \cite{carignano2025}.

More recently, D-Wave's simulations of quantum annealing in disordered spin systems on two- and three-dimensional lattices \cite{King2025} were claimed to be beyond the reach of classical computation. Tindall et al.\ \cite{tindall2026annealing} simulated these dynamics with tensor networks whose structure matched the underlying lattice, evolved with BP and measured using loop corrections and MPS message passing. They found that state-of-the-art accuracies could be achieved with modest computational resources. When applied at scale, this tensor network workflow was capable of revealing the universal Kibble--Zurek physics in large two- and three-dimensional quantum systems. A comparison with the quantum annealer is shown in Fig.~\ref{Fig:DWave}. This work is a good illustration of the division of labor suggested by the free energy perspective: the cheap Bethe approximation is used to guide the truncation of the state during time evolution, while more accurate corrections of this free energy are reserved for measuring the observables of interest.

BP-based workflows have also been adopted more widely, for instance to simulate quantum annealing on random 3-regular graphs of around a thousand qubits, with BP also used to sample candidate solutions \cite{Luchnikov2024}, to sample from the circuits used in sample-based quantum diagonalization~\cite{RobledoMoreno2025,Rudolph2026Sampling}, and as a classical baseline against which to test proposals for quantum advantage with peaked circuits \cite{Gharibyan2025}.

Tensor network BP is now routinely employed in benchmarking the latest quantum circuits on quantum processors \cite{Kshetrimayum2026, Barron2026}, from discrete time crystals \cite{Switzer2026} and QAOA \cite{Pelofske2026} to prethermal Floquet dynamics \cite{Leviatan2026}. Such circuits are now being designed to build up enough entanglement and loop correlations to frustrate classical methods~\cite{GoogleOTOC2025, Leviatan2026, MendesSantos2026}. While BP methods proved very effective for several large-scale quantum dynamics experiments~\cite{Kim2023,King2025}, other physical setups are more challenging to simulate~\cite{GoogleOTOC2025,Bermejo2026,Andersen2026Precision}, and BP-based time evolution has been found to struggle on frustrated Ising fullerenes \cite{LopezBezanilla2025}. An interesting future direction is therefore to develop a deeper understanding of the physical mechanisms that govern the build-up of loop correlations in Hamiltonian and quantum circuit dynamics~\cite{Rudolph2026Sampling}. This would help to map out the regimes where BP-based methods apply, and where complementary classical approaches such as Pauli propagation~\cite{begusic2023fast,Begusic2025SPD,Loizeau2025PauliStrings,Rudolph2026PauliPropagation,Orfi2026} or methods exploiting spatial Markovianity~\cite{Rudolph2026Markov} are better suited.

\subsection{Many-body systems in equilibrium}

Even before the connection to BP was made explicit, Jahromi and Or\'us used simple update environments, the Vidal-gauge counterpart of BP, to simulate infinite PEPS on arbitrary lattices including three-dimensional ones \cite{Jahromi2019}. The approach proved surprisingly accurate for thermal bosons in three-dimensional optical lattices \cite{Jahromi2020} and for the thermodynamics of three-dimensional Kitaev spin liquids \cite{Jahromi2021}; see also Ref.~\cite{Vlaar2021} for a comparison with more accurate contraction schemes in three dimensions.

In early methods papers bridging belief propagation and tensor networks (Alkabetz and Arad \cite{Alkabetz2021}; Sahu and Swingle \cite{Sahu2022}), ground state calculations of the Heisenberg and transverse field Ising model were performed on a wide range of lattices and graphs. More recently, belief propagation has been used to address open questions about the equilibrium behavior of challenging quantum models. Mello et al.\ employed BP and loop-correction methods to study the $S=1/2$ Heisenberg model on the ruby lattice~\cite{Ghosh2026Ruby,Jeschke2026Ruby} at finite temperature, using a ``purified'' representation of the thermal density matrix \cite{Mello2026}. Down to very low temperatures, the system forms a classical liquid of quantum dimer states, a conclusion supported by calculations of the residual thermal entropy. This work highlights a direct benefit of the free energy perspective: BP, together with loop corrections, yields an approximation to the free energy $\FF = -\log\left({\rm Tr}\,\rho(T)\right)$ of the unnormalized finite-temperature state $\rho(T) = e^{-H/T}$. Its temperature derivatives are then used to evaluate thermodynamic quantities such as the energy, specific heat and residual thermal entropy.

Lukin and Sotnikov used tensor network BP to study the ground state of the SU(4) Heisenberg model on the hyperhoneycomb lattice, whose tree-like topology is advantageous for BP \cite{Lukin2026}. Using loop-expansion and bond-dimension-extrapolation techniques, they found different ordering scenarios depending on the choice of unit cell, with magnetic orders becoming weaker at larger bond dimensions, leading them to conjecture a spin-liquid ground state.

Chen et al., meanwhile, studied the thermodynamics of the half-filled Hubbard model on the Bethe lattice, using BP to canonicalize a fermionic tree tensor network representation of the thermal state, on which it is exact \cite{Chen2025Hubbard}. Loop cluster expansions around the BP fixed point have also been used to compute ground state observables of spin and fermionic models in two and three dimensions \cite{Gray2025LoopCluster}.

Message passing ideas are also entering other workflows. Grimm and Lindsey trained a single neural network to output PEPS across a family of two-dimensional transverse field spin glasses, evaluating energies and gradients by passing MPS messages between the columns of the lattice and then along each column, a boundary MPS scheme inspired by tensor network BP \cite{Grimm2026}.

\subsection{Classical inference and error correction}

Having been imported from the statistical inference and error correction communities, tensor network BP and its extensions are now finding their way back. The task of optimal decoding of a quantum error correcting code can be cast as tensor network contraction on the same topology as the code~\cite{Chubb_Flammia,Kaufmann2025}, while state-of-the-art approximations to ``minimum-weight'' decoders of quantum codes use BP with additional postprocessing~\cite{Roffe2020,Panteleev2021,Hillmann_2025}. 
Loop-aware generalizations of BP have been applied to decoding and to frustrated lattices \cite{Old_2023,Hack2024}, and BP with matrix product messages describes the trajectories of Markov and epidemic processes on networks \cite{Crotti2025,Ye2026TNDMP}. Tensor network message passing has been used to count the solutions of satisfiability problems more accurately than BP \cite{Wu2024SAT}, and the cavity method underlying one-step replica symmetry breaking has been reformulated in tensor network language \cite{Pancotti2023RSB}. Generalized BP has also been applied to irregular tensor networks, counting independent sets of graphs to high accuracy at a fraction of the cost of other solvers \cite{Tindall2026GBP}. 

\section{Outlook \label{sec:outlook}}
Tensor network belief propagation has, in only a few years, gone from a proof of principle to a tool capable of addressing frontier problems in quantum dynamics and equilibrium physics. We close by highlighting the directions we believe are most important for its further development. Several of these follow naturally from the free energy viewpoint taken throughout this Perspective.

\emph{The fixed point problem.} The tensor network belief propagation technique, and expansions thereof, are only as good as the fixed point they start from. BP fixed points are stationary points of the Bethe free energy, and they can be non-unique. The fixed point reached by message passing depends on the initialization and on the stability of the update, and no low-order loop or cluster correction can rescue an expansion about the wrong one. This occurs, for example, in classical and quantum Ising models close to their transitions~\cite{Midha_Sommers_BP}. Characterizing the fixed points of tensor network BP, and designing efficient algorithms that reliably select the \emph{right} one, is therefore an important open problem. Since decay of loops (Sec.~\ref{sec:guarantees}) ties the convergence of an expansion to the loop weights around its fixed point, comparing these weights offers one natural criterion.

\emph{Criticality.} Critical systems are where BP is least reliable, and the free energy viewpoint makes clear why. The Bethe free energy is exact on the Bethe lattice, which has no loops, so BP inherits its critical behavior~\cite{Bethe1935,MezardMontanari2009}. This can misplace the transition relative to a loopy lattice and, because the fixed point equations are analytic in the messages, yield mean-field critical exponents. 
Here, corrections around a BP fixed point cannot reduce the error rapidly: decay of loops is incompatible with algebraically decaying correlations (Sec.~\ref{sec:guarantees}) and the expansions converge slowly near critical points \cite{Midha_Sommers_BP}. Stationary CTMRG, whose messages can be systematically enlarged, together with finite correlation length scaling \cite{Corboz2018FCLS,Rader2018FCLS}, offers a controlled route on planar networks. Finding comparably controlled tensor network-based approaches to critical systems on more general graphs remains an open problem. Formulating problems such as three-dimensional tensor network contraction as a Kikuchi free energy on the dual graph, to be made stationary, could yield significant progress in this area.

\emph{Variational optimization.} Applications of BP to equilibrium problems currently lag behind those to dynamics (Sec.~\ref{sec:applications}), and ground states are most reliably reached within the BP framework through gate-based imaginary time evolution. Yet, the BP environments are precisely the gradients of the Bethe free energy (Sec.~\ref{sec:environments}), which suggests that direct variational optimization should be within reach, and first steps in this direction have recently been taken \cite{Kuhne2026BPDMRG}. The main obstacle is that the networks involved, such as $\langle \psi \vert H \vert \psi \rangle$, are not positive semi-definite and their message passing is often poorly conditioned. Generating function techniques developed for infinite PEPS \cite{Vanderstraeten2016, Corboz2016, Tu2021GF, Tu2024GFPEPS}, or extensions of variational optimization to cluster-corrected and generalized BP environments, could offer more stable routes towards an efficient gauge-free optimizer for finite higher-dimensional tensor networks, applicable both in and out of equilibrium.

\emph{Fermions.} Fermionic tensor networks introduce additional sign structure, but the region free energy applies to them without modification. Using BP and its corrections on fermionic PEPS \cite{Barthel2009,Kraus2010FPEPS,Corboz2010}---which encode fermionic algebra locally in the tensors themselves, most naturally through $\mathbb{Z}_2$-graded tensors \cite{Bultinck2017FPEPS,Mortier2025Fermionic,Gao2025Fermionic}---to simulate electronic models both in and out of equilibrium is a major opportunity for the strongly correlated electron community.

\emph{Large-scale, distributed computation with general tensor networks.} The locality of BP makes it extremely well suited to large-scale computation. Because each message update involves only a single tensor and its incident messages, a tensor network can be partitioned across many GPUs or compute nodes, with each device holding the tensors of its own subgraph and only the messages on the edges between subgraphs needing to be communicated. The communication cost is therefore set by the boundaries of the partition, rather than the size of the network. The loop and cluster corrections of Sec.~\ref{sec:corrections} along with generalized BP approaches are similarly parallelizable. Exploiting parallelism to treat networks with thousands of tensors, or with bond dimensions beyond the memory of a single device is likely to be fruitful and may allow simulations of recent fermionic ultracold atom experiments which operate at low temperatures on many hundreds of lattice sites \cite{Xu2025Cryogenic,Kendrick2026Pseudogap,Chalopin2026Pseudogap}.

\emph{Cross-fertilization.} Finally, the connection between tensor network contraction and statistical inference runs in both directions. Several ideas from the inference literature remain largely unexplored for tensor networks: convexified free energies, such as that underlying tree-reweighted BP, provide rigorous bounds on $\log \ZZ$ \cite{Wainwright2005}, while double-loop algorithms, which provably converge to a stationary point of the Bethe or Kikuchi free energy \cite{Yuille2002, Heskes2003}, could help with the instabilities of generalized BP discussed in Sec.~\ref{sec:corrections}. Conversely, tensor networks offer a controlled way of representing messages between large regions. In generalized BP on factor graphs the cost of a message grows exponentially with the size of the regions it connects, which in practice limits them to a handful of variables. Representing these messages themselves as tensor network states of tunable bond dimension lifts the region size restriction, and contraction schemes of this kind are already among the most accurate decoders for topological codes \cite{Bravyi2014MPSDecoder, Chubb2021}. Together with the loop and cluster corrections of Sec.~\ref{sec:corrections} and the ability to handle complex weights such as those arising from coherent noise, we expect these tensor network methods to find use in decoding quantum LDPC codes~\cite{midha2026localautonomousinferencemachines}, where BP is already the standard first step \cite{Poulin2008, Roffe2020,Panteleev2021}.

\section{Conclusion}

In this Perspective we have presented belief propagation (BP) for tensor networks from the viewpoint of the free energy, treating tensor networks as generalized partition functions $\ZZ$. Approximating $\FF = -\log \ZZ$ by a weighted sum of local free energies over regions of the network and demanding stationarity with respect to messages which couple regions yields the BP algorithm directly. The Bethe approximation corresponds to the simplest choice of regions, with the factor graph formulation of statistical inference recovered as a special case. The environments, gauge transformations and gate updates at the heart of practical tensor network algorithms all follow from the same stationary point framework. Enlarging the regions, and either making the free energy stationary again or evaluating it at the BP messages, leads to generalized BP and to loop and cluster corrections which offer systematic improvements and whose convergence can sometimes be placed on a rigorous footing.

Such developments have turned BP from a heuristic method into a highly efficient and, in well-characterized regimes, controlled framework for contracting and optimizing tensor networks in two and three dimensions and on arbitrary graphs. Its application to quantum dynamics and to the equilibrium physics of challenging quantum models is already pushing the boundaries of what classical simulation can achieve. We expect that further progress in variational optimization, the treatment of critical and fermionic systems, and the use of modern hardware will solidify tensor network belief propagation as a standard tool for the study of large, higher-dimensional quantum systems.

\bibliography{main}

\begin{thebibliography}{179}%
\makeatletter
\providecommand \@ifxundefined [1]{%
 \@ifx{#1\undefined}
}%
\providecommand \@ifnum [1]{%
 \ifnum #1\expandafter \@firstoftwo
 \else \expandafter \@secondoftwo
 \fi
}%
\providecommand \@ifx [1]{%
 \ifx #1\expandafter \@firstoftwo
 \else \expandafter \@secondoftwo
 \fi
}%
\providecommand \natexlab [1]{#1}%
\providecommand \enquote  [1]{``#1''}%
\providecommand \bibnamefont  [1]{#1}%
\providecommand \bibfnamefont [1]{#1}%
\providecommand \citenamefont [1]{#1}%
\providecommand \href@noop [0]{\@secondoftwo}%
\providecommand \href [0]{\begingroup \@sanitize@url \@href}%
\providecommand \@href[1]{\@@startlink{#1}\@@href}%
\providecommand \@@href[1]{\endgroup#1\@@endlink}%
\providecommand \@sanitize@url [0]{\catcode `\\12\catcode `\$12\catcode
  `\&12\catcode `\#12\catcode `\^12\catcode `\_12\catcode `\%12\relax}%
\providecommand \@@startlink[1]{}%
\providecommand \@@endlink[0]{}%
\providecommand \url  [0]{\begingroup\@sanitize@url \@url }%
\providecommand \@url [1]{\endgroup\@href {#1}{\urlprefix }}%
\providecommand \urlprefix  [0]{URL }%
\providecommand \Eprint [0]{\href }%
\providecommand \doibase [0]{https://doi.org/}%
\providecommand \selectlanguage [0]{\@gobble}%
\providecommand \bibinfo  [0]{\@secondoftwo}%
\providecommand \bibfield  [0]{\@secondoftwo}%
\providecommand \translation [1]{[#1]}%
\providecommand \BibitemOpen [0]{}%
\providecommand \bibitemStop [0]{}%
\providecommand \bibitemNoStop [0]{.\EOS\space}%
\providecommand \EOS [0]{\spacefactor3000\relax}%
\providecommand \BibitemShut  [1]{\csname bibitem#1\endcsname}%
\let\auto@bib@innerbib\@empty
\bibitem [{\citenamefont {Feynman}(1982)}]{Feynman1982}%
  \BibitemOpen
  \bibfield  {author} {\bibinfo {author} {\bibfnamefont {R.~P.}\ \bibnamefont
  {Feynman}},\ }\bibfield  {title} {\bibinfo {title} {Simulating physics with
  computers},\ }\href {https://doi.org/10.1007/BF02650179} {\bibfield
  {journal} {\bibinfo  {journal} {International Journal of Theoretical
  Physics}\ }\textbf {\bibinfo {volume} {21}},\ \bibinfo {pages} {467}
  (\bibinfo {year} {1982})}\BibitemShut {NoStop}%
\bibitem [{\citenamefont {Poulin}\ \emph {et~al.}(2011)\citenamefont {Poulin},
  \citenamefont {Qarry}, \citenamefont {Somma},\ and\ \citenamefont
  {Verstraete}}]{Poulin2011}%
  \BibitemOpen
  \bibfield  {author} {\bibinfo {author} {\bibfnamefont {D.}~\bibnamefont
  {Poulin}}, \bibinfo {author} {\bibfnamefont {A.}~\bibnamefont {Qarry}},
  \bibinfo {author} {\bibfnamefont {R.}~\bibnamefont {Somma}},\ and\ \bibinfo
  {author} {\bibfnamefont {F.}~\bibnamefont {Verstraete}},\ }\bibfield  {title}
  {\bibinfo {title} {Quantum simulation of time-dependent {H}amiltonians and
  the convenient illusion of {H}ilbert space},\ }\href
  {https://doi.org/10.1103/PhysRevLett.106.170501} {\bibfield  {journal}
  {\bibinfo  {journal} {Physical Review Letters}\ }\textbf {\bibinfo {volume}
  {106}},\ \bibinfo {pages} {170501} (\bibinfo {year} {2011})}\BibitemShut
  {NoStop}%
\bibitem [{\citenamefont {Kempe}\ \emph {et~al.}(2006)\citenamefont {Kempe},
  \citenamefont {Kitaev},\ and\ \citenamefont {Regev}}]{kempe2006complexity}%
  \BibitemOpen
  \bibfield  {author} {\bibinfo {author} {\bibfnamefont {J.}~\bibnamefont
  {Kempe}}, \bibinfo {author} {\bibfnamefont {A.}~\bibnamefont {Kitaev}},\ and\
  \bibinfo {author} {\bibfnamefont {O.}~\bibnamefont {Regev}},\ }\bibfield
  {title} {\bibinfo {title} {The complexity of the local hamiltonian problem},\
  }\href@noop {} {\bibfield  {journal} {\bibinfo  {journal} {Siam journal on
  computing}\ }\textbf {\bibinfo {volume} {35}},\ \bibinfo {pages} {1070}
  (\bibinfo {year} {2006})}\BibitemShut {NoStop}%
\bibitem [{\citenamefont {Hastings}(2007)}]{Hastings2007}%
  \BibitemOpen
  \bibfield  {author} {\bibinfo {author} {\bibfnamefont {M.~B.}\ \bibnamefont
  {Hastings}},\ }\bibfield  {title} {\bibinfo {title} {An area law for
  one-dimensional quantum systems},\ }\href
  {https://doi.org/10.1088/1742-5468/2007/08/P08024} {\bibfield  {journal}
  {\bibinfo  {journal} {Journal of Statistical Mechanics: Theory and
  Experiment}\ }\textbf {\bibinfo {volume} {2007}},\ \bibinfo {pages} {P08024}
  (\bibinfo {year} {2007})}\BibitemShut {NoStop}%
\bibitem [{\citenamefont {Eisert}\ \emph {et~al.}(2010)\citenamefont {Eisert},
  \citenamefont {Cramer},\ and\ \citenamefont {Plenio}}]{Eisert2010}%
  \BibitemOpen
  \bibfield  {author} {\bibinfo {author} {\bibfnamefont {J.}~\bibnamefont
  {Eisert}}, \bibinfo {author} {\bibfnamefont {M.}~\bibnamefont {Cramer}},\
  and\ \bibinfo {author} {\bibfnamefont {M.~B.}\ \bibnamefont {Plenio}},\
  }\bibfield  {title} {\bibinfo {title} {Colloquium: Area laws for the
  entanglement entropy},\ }\href {https://doi.org/10.1103/RevModPhys.82.277}
  {\bibfield  {journal} {\bibinfo  {journal} {Reviews of Modern Physics}\
  }\textbf {\bibinfo {volume} {82}},\ \bibinfo {pages} {277} (\bibinfo {year}
  {2010})}\BibitemShut {NoStop}%
\bibitem [{\citenamefont {Fannes}\ \emph {et~al.}(1992)\citenamefont {Fannes},
  \citenamefont {Nachtergaele},\ and\ \citenamefont {Werner}}]{Fannes1992}%
  \BibitemOpen
  \bibfield  {author} {\bibinfo {author} {\bibfnamefont {M.}~\bibnamefont
  {Fannes}}, \bibinfo {author} {\bibfnamefont {B.}~\bibnamefont
  {Nachtergaele}},\ and\ \bibinfo {author} {\bibfnamefont {R.~F.}\ \bibnamefont
  {Werner}},\ }\bibfield  {title} {\bibinfo {title} {Finitely correlated states
  on quantum spin chains},\ }\href {https://doi.org/10.1007/BF02099178}
  {\bibfield  {journal} {\bibinfo  {journal} {Communications in Mathematical
  Physics}\ }\textbf {\bibinfo {volume} {144}},\ \bibinfo {pages} {443}
  (\bibinfo {year} {1992})}\BibitemShut {NoStop}%
\bibitem [{\citenamefont {Affleck}\ \emph {et~al.}(1987)\citenamefont
  {Affleck}, \citenamefont {Kennedy}, \citenamefont {Lieb},\ and\ \citenamefont
  {Tasaki}}]{AKLT1987}%
  \BibitemOpen
  \bibfield  {author} {\bibinfo {author} {\bibfnamefont {I.}~\bibnamefont
  {Affleck}}, \bibinfo {author} {\bibfnamefont {T.}~\bibnamefont {Kennedy}},
  \bibinfo {author} {\bibfnamefont {E.~H.}\ \bibnamefont {Lieb}},\ and\
  \bibinfo {author} {\bibfnamefont {H.}~\bibnamefont {Tasaki}},\ }\bibfield
  {title} {\bibinfo {title} {Rigorous results on valence-bond ground states in
  antiferromagnets},\ }\href {https://doi.org/10.1103/PhysRevLett.59.799}
  {\bibfield  {journal} {\bibinfo  {journal} {Physical Review Letters}\
  }\textbf {\bibinfo {volume} {59}},\ \bibinfo {pages} {799} (\bibinfo {year}
  {1987})}\BibitemShut {NoStop}%
\bibitem [{\citenamefont {Penrose}(1971)}]{Penrose1971}%
  \BibitemOpen
  \bibfield  {author} {\bibinfo {author} {\bibfnamefont {R.}~\bibnamefont
  {Penrose}},\ }\bibfield  {title} {\bibinfo {title} {Applications of negative
  dimensional tensors},\ }in\ \href
  {https://homepages.math.uic.edu/~kauffman/Penrose.pdf} {\emph {\bibinfo
  {booktitle} {Combinatorial Mathematics and its Applications}}},\ \bibinfo
  {editor} {edited by\ \bibinfo {editor} {\bibfnamefont {D.~J.~A.}\
  \bibnamefont {Welsh}}}\ (\bibinfo  {publisher} {Academic Press},\ \bibinfo
  {year} {1971})\ pp.\ \bibinfo {pages} {221--244}\BibitemShut {NoStop}%
\bibitem [{\citenamefont {Verstraete}\ \emph {et~al.}(2008)\citenamefont
  {Verstraete}, \citenamefont {Murg},\ and\ \citenamefont
  {Cirac}}]{Verstraete2008}%
  \BibitemOpen
  \bibfield  {author} {\bibinfo {author} {\bibfnamefont {F.}~\bibnamefont
  {Verstraete}}, \bibinfo {author} {\bibfnamefont {V.}~\bibnamefont {Murg}},\
  and\ \bibinfo {author} {\bibfnamefont {J.~I.}\ \bibnamefont {Cirac}},\
  }\bibfield  {title} {\bibinfo {title} {Matrix product states, projected
  entangled pair states, and variational renormalization group methods for
  quantum spin systems},\ }\href {https://doi.org/10.1080/14789940801912366}
  {\bibfield  {journal} {\bibinfo  {journal} {Advances in Physics}\ }\textbf
  {\bibinfo {volume} {57}},\ \bibinfo {pages} {143} (\bibinfo {year}
  {2008})}\BibitemShut {NoStop}%
\bibitem [{\citenamefont {Schollw{\"o}ck}(2011)}]{Schollwoeck2011}%
  \BibitemOpen
  \bibfield  {author} {\bibinfo {author} {\bibfnamefont {U.}~\bibnamefont
  {Schollw{\"o}ck}},\ }\bibfield  {title} {\bibinfo {title} {The density-matrix
  renormalization group in the age of matrix product states},\ }\href
  {https://doi.org/10.1016/j.aop.2010.09.012} {\bibfield  {journal} {\bibinfo
  {journal} {Annals of Physics}\ }\textbf {\bibinfo {volume} {326}},\ \bibinfo
  {pages} {96} (\bibinfo {year} {2011})}\BibitemShut {NoStop}%
\bibitem [{\citenamefont {Or{\'u}s}(2014)}]{Orus2014}%
  \BibitemOpen
  \bibfield  {author} {\bibinfo {author} {\bibfnamefont {R.}~\bibnamefont
  {Or{\'u}s}},\ }\bibfield  {title} {\bibinfo {title} {A practical introduction
  to tensor networks: Matrix product states and projected entangled pair
  states},\ }\href {https://doi.org/10.1016/j.aop.2014.06.013} {\bibfield
  {journal} {\bibinfo  {journal} {Annals of Physics}\ }\textbf {\bibinfo
  {volume} {349}},\ \bibinfo {pages} {117} (\bibinfo {year}
  {2014})}\BibitemShut {NoStop}%
\bibitem [{\citenamefont {Bridgeman}\ and\ \citenamefont
  {Chubb}(2017)}]{Bridgeman2017}%
  \BibitemOpen
  \bibfield  {author} {\bibinfo {author} {\bibfnamefont {J.~C.}\ \bibnamefont
  {Bridgeman}}\ and\ \bibinfo {author} {\bibfnamefont {C.~T.}\ \bibnamefont
  {Chubb}},\ }\bibfield  {title} {\bibinfo {title} {Hand-waving and
  interpretive dance: an introductory course on tensor networks},\ }\href
  {https://doi.org/10.1088/1751-8121/aa6dc3} {\bibfield  {journal} {\bibinfo
  {journal} {Journal of Physics A: Mathematical and Theoretical}\ }\textbf
  {\bibinfo {volume} {50}},\ \bibinfo {pages} {223001} (\bibinfo {year}
  {2017})}\BibitemShut {NoStop}%
\bibitem [{\citenamefont {Or{\'u}s}(2019)}]{Orus2019}%
  \BibitemOpen
  \bibfield  {author} {\bibinfo {author} {\bibfnamefont {R.}~\bibnamefont
  {Or{\'u}s}},\ }\bibfield  {title} {\bibinfo {title} {Tensor networks for
  complex quantum systems},\ }\href {https://doi.org/10.1038/s42254-019-0086-7}
  {\bibfield  {journal} {\bibinfo  {journal} {Nature Reviews Physics}\ }\textbf
  {\bibinfo {volume} {1}},\ \bibinfo {pages} {538} (\bibinfo {year}
  {2019})}\BibitemShut {NoStop}%
\bibitem [{\citenamefont {Cirac}\ \emph {et~al.}(2021)\citenamefont {Cirac},
  \citenamefont {Pérez-García}, \citenamefont {Schuch},\ and\ \citenamefont
  {Verstraete}}]{cirac2021matrix}%
  \BibitemOpen
  \bibfield  {author} {\bibinfo {author} {\bibfnamefont {J.~I.}\ \bibnamefont
  {Cirac}}, \bibinfo {author} {\bibfnamefont {D.}~\bibnamefont
  {Pérez-García}}, \bibinfo {author} {\bibfnamefont {N.}~\bibnamefont
  {Schuch}},\ and\ \bibinfo {author} {\bibfnamefont {F.}~\bibnamefont
  {Verstraete}},\ }\bibfield  {title} {\bibinfo {title} {Matrix product states
  and projected entangled pair states: Concepts, symmetries, theorems},\
  }\bibfield  {journal} {\bibinfo  {journal} {Reviews of Modern Physics}\
  }\textbf {\bibinfo {volume} {93}},\ \href
  {https://doi.org/10.1103/revmodphys.93.045003} {10.1103/revmodphys.93.045003}
  (\bibinfo {year} {2021})\BibitemShut {NoStop}%
\bibitem [{\citenamefont {White}(1992)}]{White1992}%
  \BibitemOpen
  \bibfield  {author} {\bibinfo {author} {\bibfnamefont {S.~R.}\ \bibnamefont
  {White}},\ }\bibfield  {title} {\bibinfo {title} {Density matrix formulation
  for quantum renormalization groups},\ }\href
  {https://doi.org/10.1103/PhysRevLett.69.2863} {\bibfield  {journal} {\bibinfo
   {journal} {Phys. Rev. Lett.}\ }\textbf {\bibinfo {volume} {69}},\ \bibinfo
  {pages} {2863} (\bibinfo {year} {1992})}\BibitemShut {NoStop}%
\bibitem [{\citenamefont {White}(1993)}]{White1993}%
  \BibitemOpen
  \bibfield  {author} {\bibinfo {author} {\bibfnamefont {S.~R.}\ \bibnamefont
  {White}},\ }\bibfield  {title} {\bibinfo {title} {Density-matrix algorithms
  for quantum renormalization groups},\ }\href
  {https://doi.org/10.1103/PhysRevB.48.10345} {\bibfield  {journal} {\bibinfo
  {journal} {Physical Review B}\ }\textbf {\bibinfo {volume} {48}},\ \bibinfo
  {pages} {10345} (\bibinfo {year} {1993})}\BibitemShut {NoStop}%
\bibitem [{\citenamefont {\"Ostlund}\ and\ \citenamefont
  {Rommer}(1995)}]{ostlund1995}%
  \BibitemOpen
  \bibfield  {author} {\bibinfo {author} {\bibfnamefont {S.}~\bibnamefont
  {\"Ostlund}}\ and\ \bibinfo {author} {\bibfnamefont {S.}~\bibnamefont
  {Rommer}},\ }\bibfield  {title} {\bibinfo {title} {Thermodynamic limit of
  density matrix renormalization for the spin-1 heisenberg chain},\ }\href
  {https://doi.org/10.1103/PhysRevLett.75.3537} {\bibfield  {journal} {\bibinfo
   {journal} {Physical Review Letters}\ }\textbf {\bibinfo {volume} {75}},\
  \bibinfo {pages} {3537} (\bibinfo {year} {1995})}\BibitemShut {NoStop}%
\bibitem [{\citenamefont {Vidal}(2003)}]{Vidal2003}%
  \BibitemOpen
  \bibfield  {author} {\bibinfo {author} {\bibfnamefont {G.}~\bibnamefont
  {Vidal}},\ }\bibfield  {title} {\bibinfo {title} {Efficient classical
  simulation of slightly entangled quantum computations},\ }\href
  {https://doi.org/10.1103/PhysRevLett.91.147902} {\bibfield  {journal}
  {\bibinfo  {journal} {Physical Review Letters}\ }\textbf {\bibinfo {volume}
  {91}},\ \bibinfo {pages} {147902} (\bibinfo {year} {2003})}\BibitemShut
  {NoStop}%
\bibitem [{\citenamefont {Vidal}(2004)}]{Vidal2004}%
  \BibitemOpen
  \bibfield  {author} {\bibinfo {author} {\bibfnamefont {G.}~\bibnamefont
  {Vidal}},\ }\bibfield  {title} {\bibinfo {title} {Efficient simulation of
  one-dimensional quantum many-body systems},\ }\href
  {https://doi.org/10.1103/PhysRevLett.93.040502} {\bibfield  {journal}
  {\bibinfo  {journal} {Physical Review Letters}\ }\textbf {\bibinfo {volume}
  {93}},\ \bibinfo {pages} {040502} (\bibinfo {year} {2004})}\BibitemShut
  {NoStop}%
\bibitem [{\citenamefont {Schollw\"ock}(2005)}]{schollwoeck2005}%
  \BibitemOpen
  \bibfield  {author} {\bibinfo {author} {\bibfnamefont {U.}~\bibnamefont
  {Schollw\"ock}},\ }\bibfield  {title} {\bibinfo {title} {The density-matrix
  renormalization group},\ }\href {https://doi.org/10.1103/RevModPhys.77.259}
  {\bibfield  {journal} {\bibinfo  {journal} {Reviews of Modern Physics}\
  }\textbf {\bibinfo {volume} {77}},\ \bibinfo {pages} {259} (\bibinfo {year}
  {2005})}\BibitemShut {NoStop}%
\bibitem [{\citenamefont {Verstraete}\ and\ \citenamefont
  {Cirac}(2004)}]{VerstraeteCirac2004}%
  \BibitemOpen
  \bibfield  {author} {\bibinfo {author} {\bibfnamefont {F.}~\bibnamefont
  {Verstraete}}\ and\ \bibinfo {author} {\bibfnamefont {J.~I.}\ \bibnamefont
  {Cirac}},\ }\href@noop {} {\bibinfo {title} {Renormalization algorithms for
  quantum-many body systems in two and higher dimensions}} (\bibinfo {year}
  {2004}),\ \Eprint {https://arxiv.org/abs/cond-mat/0407066}
  {arXiv:cond-mat/0407066} \BibitemShut {NoStop}%
\bibitem [{\citenamefont {Jordan}\ \emph {et~al.}(2008)\citenamefont {Jordan},
  \citenamefont {Or{\'u}s}, \citenamefont {Vidal}, \citenamefont {Verstraete},\
  and\ \citenamefont {Cirac}}]{Jordan2008}%
  \BibitemOpen
  \bibfield  {author} {\bibinfo {author} {\bibfnamefont {J.}~\bibnamefont
  {Jordan}}, \bibinfo {author} {\bibfnamefont {R.}~\bibnamefont {Or{\'u}s}},
  \bibinfo {author} {\bibfnamefont {G.}~\bibnamefont {Vidal}}, \bibinfo
  {author} {\bibfnamefont {F.}~\bibnamefont {Verstraete}},\ and\ \bibinfo
  {author} {\bibfnamefont {J.~I.}\ \bibnamefont {Cirac}},\ }\bibfield  {title}
  {\bibinfo {title} {Classical simulation of infinite-size quantum lattice
  systems in two spatial dimensions},\ }\href
  {https://doi.org/10.1103/PhysRevLett.101.250602} {\bibfield  {journal}
  {\bibinfo  {journal} {Physical Review Letters}\ }\textbf {\bibinfo {volume}
  {101}},\ \bibinfo {pages} {250602} (\bibinfo {year} {2008})}\BibitemShut
  {NoStop}%
\bibitem [{\citenamefont {Stoudenmire}\ and\ \citenamefont
  {White}(2012)}]{Stoudenmire2012}%
  \BibitemOpen
  \bibfield  {author} {\bibinfo {author} {\bibfnamefont {E.~M.}\ \bibnamefont
  {Stoudenmire}}\ and\ \bibinfo {author} {\bibfnamefont {S.~R.}\ \bibnamefont
  {White}},\ }\bibfield  {title} {\bibinfo {title} {Studying two-dimensional
  systems with the density matrix renormalization group},\ }\href
  {https://doi.org/10.1146/annurev-conmatphys-020911-125018} {\bibfield
  {journal} {\bibinfo  {journal} {Annual Review of Condensed Matter Physics}\
  }\textbf {\bibinfo {volume} {3}},\ \bibinfo {pages} {111} (\bibinfo {year}
  {2012})}\BibitemShut {NoStop}%
\bibitem [{\citenamefont {Corboz}\ \emph {et~al.}(2014)\citenamefont {Corboz},
  \citenamefont {Rice},\ and\ \citenamefont {Troyer}}]{Corboz2014}%
  \BibitemOpen
  \bibfield  {author} {\bibinfo {author} {\bibfnamefont {P.}~\bibnamefont
  {Corboz}}, \bibinfo {author} {\bibfnamefont {T.}~\bibnamefont {Rice}},\ and\
  \bibinfo {author} {\bibfnamefont {M.}~\bibnamefont {Troyer}},\ }\bibfield
  {title} {\bibinfo {title} {Competing {States} in the $t$-$j$ {Model}:
  {Uniform} $d$-{Wave} {State} versus {Stripe} {State}},\ }\href
  {https://doi.org/10.1103/PhysRevLett.113.046402} {\bibfield  {journal}
  {\bibinfo  {journal} {Physical Review Letters}\ }\textbf {\bibinfo {volume}
  {113}},\ \bibinfo {pages} {046402} (\bibinfo {year} {2014})}\BibitemShut
  {NoStop}%
\bibitem [{\citenamefont {Vlaar}\ and\ \citenamefont
  {Corboz}(2021)}]{Vlaar2021}%
  \BibitemOpen
  \bibfield  {author} {\bibinfo {author} {\bibfnamefont {P.~C.~G.}\
  \bibnamefont {Vlaar}}\ and\ \bibinfo {author} {\bibfnamefont
  {P.}~\bibnamefont {Corboz}},\ }\bibfield  {title} {\bibinfo {title}
  {Simulation of three-dimensional quantum systems with projected
  entangled-pair states},\ }\href {https://doi.org/10.1103/PhysRevB.103.205137}
  {\bibfield  {journal} {\bibinfo  {journal} {Physical Review B}\ }\textbf
  {\bibinfo {volume} {103}},\ \bibinfo {pages} {205137} (\bibinfo {year}
  {2021})}\BibitemShut {NoStop}%
\bibitem [{\citenamefont {Shi}\ \emph {et~al.}(2006)\citenamefont {Shi},
  \citenamefont {Duan},\ and\ \citenamefont {Vidal}}]{Shi2006}%
  \BibitemOpen
  \bibfield  {author} {\bibinfo {author} {\bibfnamefont {Y.-Y.}\ \bibnamefont
  {Shi}}, \bibinfo {author} {\bibfnamefont {L.-M.}\ \bibnamefont {Duan}},\ and\
  \bibinfo {author} {\bibfnamefont {G.}~\bibnamefont {Vidal}},\ }\bibfield
  {title} {\bibinfo {title} {Classical simulation of quantum many-body systems
  with a tree tensor network},\ }\href
  {https://doi.org/10.1103/PhysRevA.74.022320} {\bibfield  {journal} {\bibinfo
  {journal} {Physical Review A}\ }\textbf {\bibinfo {volume} {74}},\ \bibinfo
  {pages} {022320} (\bibinfo {year} {2006})}\BibitemShut {NoStop}%
\bibitem [{\citenamefont {Markov}\ and\ \citenamefont
  {Shi}(2008)}]{Markov2005}%
  \BibitemOpen
  \bibfield  {author} {\bibinfo {author} {\bibfnamefont {I.~L.}\ \bibnamefont
  {Markov}}\ and\ \bibinfo {author} {\bibfnamefont {Y.}~\bibnamefont {Shi}},\
  }\bibfield  {title} {\bibinfo {title} {Simulating quantum computation by
  contracting tensor networks},\ }\href {https://doi.org/10.1137/050644756}
  {\bibfield  {journal} {\bibinfo  {journal} {SIAM Journal on Computing}\
  }\textbf {\bibinfo {volume} {38}},\ \bibinfo {pages} {963} (\bibinfo {year}
  {2008})}\BibitemShut {NoStop}%
\bibitem [{\citenamefont {Schuch}\ \emph {et~al.}(2007)\citenamefont {Schuch},
  \citenamefont {Wolf}, \citenamefont {Verstraete},\ and\ \citenamefont
  {Cirac}}]{Schuch2007}%
  \BibitemOpen
  \bibfield  {author} {\bibinfo {author} {\bibfnamefont {N.}~\bibnamefont
  {Schuch}}, \bibinfo {author} {\bibfnamefont {M.~M.}\ \bibnamefont {Wolf}},
  \bibinfo {author} {\bibfnamefont {F.}~\bibnamefont {Verstraete}},\ and\
  \bibinfo {author} {\bibfnamefont {J.~I.}\ \bibnamefont {Cirac}},\ }\bibfield
  {title} {\bibinfo {title} {Computational complexity of projected entangled
  pair states},\ }\bibfield  {journal} {\bibinfo  {journal} {Physical Review
  Letters}\ }\textbf {\bibinfo {volume} {98}},\ \href
  {https://doi.org/10.1103/physrevlett.98.140506}
  {10.1103/physrevlett.98.140506} (\bibinfo {year} {2007})\BibitemShut
  {NoStop}%
\bibitem [{\citenamefont {Gray}\ and\ \citenamefont
  {Kourtis}(2021)}]{Gray2021}%
  \BibitemOpen
  \bibfield  {author} {\bibinfo {author} {\bibfnamefont {J.}~\bibnamefont
  {Gray}}\ and\ \bibinfo {author} {\bibfnamefont {S.}~\bibnamefont {Kourtis}},\
  }\bibfield  {title} {\bibinfo {title} {Hyper-optimized tensor network
  contraction},\ }\href {https://doi.org/10.22331/q-2021-03-15-410} {\bibfield
  {journal} {\bibinfo  {journal} {{Quantum}}\ }\textbf {\bibinfo {volume}
  {5}},\ \bibinfo {pages} {410} (\bibinfo {year} {2021})}\BibitemShut {NoStop}%
\bibitem [{\citenamefont {Haferkamp}\ \emph {et~al.}(2020)\citenamefont
  {Haferkamp}, \citenamefont {Hangleiter}, \citenamefont {Eisert},\ and\
  \citenamefont {Gluza}}]{HaferkampAverage}%
  \BibitemOpen
  \bibfield  {author} {\bibinfo {author} {\bibfnamefont {J.}~\bibnamefont
  {Haferkamp}}, \bibinfo {author} {\bibfnamefont {D.}~\bibnamefont
  {Hangleiter}}, \bibinfo {author} {\bibfnamefont {J.}~\bibnamefont {Eisert}},\
  and\ \bibinfo {author} {\bibfnamefont {M.}~\bibnamefont {Gluza}},\ }\bibfield
   {title} {\bibinfo {title} {Contracting projected entangled pair states is
  average-case hard},\ }\href
  {https://doi.org/10.1103/PhysRevResearch.2.013010} {\bibfield  {journal}
  {\bibinfo  {journal} {Phys. Rev. Res.}\ }\textbf {\bibinfo {volume} {2}},\
  \bibinfo {pages} {013010} (\bibinfo {year} {2020})}\BibitemShut {NoStop}%
\bibitem [{\citenamefont {Pan}\ and\ \citenamefont {Zhang}(2022)}]{Pan2022}%
  \BibitemOpen
  \bibfield  {author} {\bibinfo {author} {\bibfnamefont {F.}~\bibnamefont
  {Pan}}\ and\ \bibinfo {author} {\bibfnamefont {P.}~\bibnamefont {Zhang}},\
  }\bibfield  {title} {\bibinfo {title} {Simulation of {Quantum} {Circuits}
  {Using} the {Big}-{Batch} {Tensor} {Network} {Method}},\ }\href
  {https://doi.org/10.1103/PhysRevLett.128.030501} {\bibfield  {journal}
  {\bibinfo  {journal} {Physical Review Letters}\ }\textbf {\bibinfo {volume}
  {128}},\ \bibinfo {pages} {030501} (\bibinfo {year} {2022})}\BibitemShut
  {NoStop}%
\bibitem [{\citenamefont {Baxter}(1982)}]{Baxter1982}%
  \BibitemOpen
  \bibfield  {author} {\bibinfo {author} {\bibfnamefont {R.~J.}\ \bibnamefont
  {Baxter}},\ }\href@noop {} {\emph {\bibinfo {title} {Exactly Solved Models in
  Statistical Mechanics}}}\ (\bibinfo  {publisher} {Academic Press},\ \bibinfo
  {address} {London},\ \bibinfo {year} {1982})\BibitemShut {NoStop}%
\bibitem [{\citenamefont {Nishino}\ and\ \citenamefont
  {Okunishi}(1996)}]{Nishino1996}%
  \BibitemOpen
  \bibfield  {author} {\bibinfo {author} {\bibfnamefont {T.}~\bibnamefont
  {Nishino}}\ and\ \bibinfo {author} {\bibfnamefont {K.}~\bibnamefont
  {Okunishi}},\ }\bibfield  {title} {\bibinfo {title} {Corner {Transfer}
  {Matrix} {Renormalization} {Group} {Method}},\ }\href
  {https://doi.org/10.1143/JPSJ.65.891} {\bibfield  {journal} {\bibinfo
  {journal} {Journal of the Physical Society of Japan}\ }\textbf {\bibinfo
  {volume} {65}},\ \bibinfo {pages} {891} (\bibinfo {year} {1996})}\BibitemShut
  {NoStop}%
\bibitem [{\citenamefont {Orús}\ and\ \citenamefont {Vidal}(2009)}]{Orus2009}%
  \BibitemOpen
  \bibfield  {author} {\bibinfo {author} {\bibfnamefont {R.}~\bibnamefont
  {Orús}}\ and\ \bibinfo {author} {\bibfnamefont {G.}~\bibnamefont {Vidal}},\
  }\bibfield  {title} {\bibinfo {title} {Simulation of two-dimensional quantum
  systems on an infinite lattice revisited: {Corner} transfer matrix for tensor
  contraction},\ }\href {https://doi.org/10.1103/PhysRevB.80.094403} {\bibfield
   {journal} {\bibinfo  {journal} {Physical Review B}\ }\textbf {\bibinfo
  {volume} {80}},\ \bibinfo {pages} {094403} (\bibinfo {year}
  {2009})}\BibitemShut {NoStop}%
\bibitem [{\citenamefont {Fishman}\ \emph {et~al.}(2018)\citenamefont
  {Fishman}, \citenamefont {Vanderstraeten}, \citenamefont {Zauner-Stauber},
  \citenamefont {Haegeman},\ and\ \citenamefont {Verstraete}}]{Fishman2018}%
  \BibitemOpen
  \bibfield  {author} {\bibinfo {author} {\bibfnamefont {M.~T.}\ \bibnamefont
  {Fishman}}, \bibinfo {author} {\bibfnamefont {L.}~\bibnamefont
  {Vanderstraeten}}, \bibinfo {author} {\bibfnamefont {V.}~\bibnamefont
  {Zauner-Stauber}}, \bibinfo {author} {\bibfnamefont {J.}~\bibnamefont
  {Haegeman}},\ and\ \bibinfo {author} {\bibfnamefont {F.}~\bibnamefont
  {Verstraete}},\ }\bibfield  {title} {\bibinfo {title} {Faster methods for
  contracting infinite two-dimensional tensor networks},\ }\href
  {https://doi.org/10.1103/PhysRevB.98.235148} {\bibfield  {journal} {\bibinfo
  {journal} {Physical Review B}\ }\textbf {\bibinfo {volume} {98}},\ \bibinfo
  {pages} {235148} (\bibinfo {year} {2018})}\BibitemShut {NoStop}%
\bibitem [{\citenamefont {Murg}\ \emph {et~al.}(2007)\citenamefont {Murg},
  \citenamefont {Verstraete},\ and\ \citenamefont {Cirac}}]{Murg2007}%
  \BibitemOpen
  \bibfield  {author} {\bibinfo {author} {\bibfnamefont {V.}~\bibnamefont
  {Murg}}, \bibinfo {author} {\bibfnamefont {F.}~\bibnamefont {Verstraete}},\
  and\ \bibinfo {author} {\bibfnamefont {J.~I.}\ \bibnamefont {Cirac}},\
  }\bibfield  {title} {\bibinfo {title} {Variational study of hard-core bosons
  in a two-dimensional optical lattice using projected entangled pair states},\
  }\href {https://doi.org/10.1103/PhysRevA.75.033605} {\bibfield  {journal}
  {\bibinfo  {journal} {Physical Review A}\ }\textbf {\bibinfo {volume} {75}},\
  \bibinfo {pages} {033605} (\bibinfo {year} {2007})}\BibitemShut {NoStop}%
\bibitem [{\citenamefont {Lubasch}\ \emph
  {et~al.}(2014{\natexlab{a}})\citenamefont {Lubasch}, \citenamefont {Cirac},\
  and\ \citenamefont {Bañuls}}]{Lubasch2014}%
  \BibitemOpen
  \bibfield  {author} {\bibinfo {author} {\bibfnamefont {M.}~\bibnamefont
  {Lubasch}}, \bibinfo {author} {\bibfnamefont {J.~I.}\ \bibnamefont {Cirac}},\
  and\ \bibinfo {author} {\bibfnamefont {M.-C.}\ \bibnamefont {Bañuls}},\
  }\bibfield  {title} {\bibinfo {title} {Unifying projected entangled pair
  state contractions},\ }\href {https://doi.org/10.1088/1367-2630/16/3/033014}
  {\bibfield  {journal} {\bibinfo  {journal} {New Journal of Physics}\ }\textbf
  {\bibinfo {volume} {16}},\ \bibinfo {pages} {033014} (\bibinfo {year}
  {2014}{\natexlab{a}})}\BibitemShut {NoStop}%
\bibitem [{\citenamefont {Lubasch}\ \emph
  {et~al.}(2014{\natexlab{b}})\citenamefont {Lubasch}, \citenamefont {Cirac},\
  and\ \citenamefont {Bañuls}}]{Lubasch2014a}%
  \BibitemOpen
  \bibfield  {author} {\bibinfo {author} {\bibfnamefont {M.}~\bibnamefont
  {Lubasch}}, \bibinfo {author} {\bibfnamefont {J.~I.}\ \bibnamefont {Cirac}},\
  and\ \bibinfo {author} {\bibfnamefont {M.-C.}\ \bibnamefont {Bañuls}},\
  }\bibfield  {title} {\bibinfo {title} {Algorithms for finite projected
  entangled pair states},\ }\href {https://doi.org/10.1103/PhysRevB.90.064425}
  {\bibfield  {journal} {\bibinfo  {journal} {Physical Review B}\ }\textbf
  {\bibinfo {volume} {90}},\ \bibinfo {pages} {064425} (\bibinfo {year}
  {2014}{\natexlab{b}})}\BibitemShut {NoStop}%
\bibitem [{\citenamefont {Levin}\ and\ \citenamefont {Nave}(2007)}]{LevinTRG}%
  \BibitemOpen
  \bibfield  {author} {\bibinfo {author} {\bibfnamefont {M.}~\bibnamefont
  {Levin}}\ and\ \bibinfo {author} {\bibfnamefont {C.~P.}\ \bibnamefont
  {Nave}},\ }\bibfield  {title} {\bibinfo {title} {Tensor renormalization group
  approach to two-dimensional classical lattice models},\ }\href
  {https://doi.org/10.1103/PhysRevLett.99.120601} {\bibfield  {journal}
  {\bibinfo  {journal} {Phys. Rev. Lett.}\ }\textbf {\bibinfo {volume} {99}},\
  \bibinfo {pages} {120601} (\bibinfo {year} {2007})}\BibitemShut {NoStop}%
\bibitem [{\citenamefont {Xie}\ \emph {et~al.}(2012)\citenamefont {Xie},
  \citenamefont {Chen}, \citenamefont {Qin}, \citenamefont {Zhu}, \citenamefont
  {Yang},\ and\ \citenamefont {Xiang}}]{XieTRG}%
  \BibitemOpen
  \bibfield  {author} {\bibinfo {author} {\bibfnamefont {Z.~Y.}\ \bibnamefont
  {Xie}}, \bibinfo {author} {\bibfnamefont {J.}~\bibnamefont {Chen}}, \bibinfo
  {author} {\bibfnamefont {M.~P.}\ \bibnamefont {Qin}}, \bibinfo {author}
  {\bibfnamefont {J.~W.}\ \bibnamefont {Zhu}}, \bibinfo {author} {\bibfnamefont
  {L.~P.}\ \bibnamefont {Yang}},\ and\ \bibinfo {author} {\bibfnamefont
  {T.}~\bibnamefont {Xiang}},\ }\bibfield  {title} {\bibinfo {title}
  {Coarse-graining renormalization by higher-order singular value
  decomposition},\ }\href {https://doi.org/10.1103/PhysRevB.86.045139}
  {\bibfield  {journal} {\bibinfo  {journal} {Phys. Rev. B}\ }\textbf {\bibinfo
  {volume} {86}},\ \bibinfo {pages} {045139} (\bibinfo {year}
  {2012})}\BibitemShut {NoStop}%
\bibitem [{\citenamefont {Evenbly}\ and\ \citenamefont
  {Vidal}(2015)}]{EvenblyTRG}%
  \BibitemOpen
  \bibfield  {author} {\bibinfo {author} {\bibfnamefont {G.}~\bibnamefont
  {Evenbly}}\ and\ \bibinfo {author} {\bibfnamefont {G.}~\bibnamefont
  {Vidal}},\ }\bibfield  {title} {\bibinfo {title} {Tensor network
  renormalization},\ }\href {https://doi.org/10.1103/PhysRevLett.115.180405}
  {\bibfield  {journal} {\bibinfo  {journal} {Phys. Rev. Lett.}\ }\textbf
  {\bibinfo {volume} {115}},\ \bibinfo {pages} {180405} (\bibinfo {year}
  {2015})}\BibitemShut {NoStop}%
\bibitem [{\citenamefont {Alkabetz}\ and\ \citenamefont
  {Arad}(2021)}]{Alkabetz2021}%
  \BibitemOpen
  \bibfield  {author} {\bibinfo {author} {\bibfnamefont {R.}~\bibnamefont
  {Alkabetz}}\ and\ \bibinfo {author} {\bibfnamefont {I.}~\bibnamefont
  {Arad}},\ }\bibfield  {title} {\bibinfo {title} {Tensor networks contraction
  and the belief propagation algorithm},\ }\href
  {https://doi.org/10.1103/physrevresearch.3.023073} {\bibfield  {journal}
  {\bibinfo  {journal} {Physical Review Research}\ }\textbf {\bibinfo {volume}
  {3}},\ \bibinfo {pages} {023073} (\bibinfo {year} {2021})}\BibitemShut
  {NoStop}%
\bibitem [{\citenamefont {Sahu}\ and\ \citenamefont
  {Swingle}(2022)}]{Sahu2022}%
  \BibitemOpen
  \bibfield  {author} {\bibinfo {author} {\bibfnamefont {S.}~\bibnamefont
  {Sahu}}\ and\ \bibinfo {author} {\bibfnamefont {B.}~\bibnamefont {Swingle}},\
  }\href {https://arxiv.org/abs/2206.04701} {\bibinfo {title} {Efficient tensor
  network simulation of quantum many-body physics on sparse graphs}} (\bibinfo
  {year} {2022}),\ \Eprint {https://arxiv.org/abs/2206.04701} {arXiv:2206.04701
  [quant-ph]} \BibitemShut {NoStop}%
\bibitem [{\citenamefont {Tindall}\ and\ \citenamefont
  {Fishman}(2023)}]{Tindall2023Gauging}%
  \BibitemOpen
  \bibfield  {author} {\bibinfo {author} {\bibfnamefont {J.}~\bibnamefont
  {Tindall}}\ and\ \bibinfo {author} {\bibfnamefont {M.}~\bibnamefont
  {Fishman}},\ }\bibfield  {title} {\bibinfo {title} {Gauging tensor networks
  with belief propagation},\ }\href
  {https://doi.org/10.21468/SciPostPhys.15.6.222} {\bibfield  {journal}
  {\bibinfo  {journal} {SciPost Phys.}\ }\textbf {\bibinfo {volume} {15}},\
  \bibinfo {pages} {222} (\bibinfo {year} {2023})}\BibitemShut {NoStop}%
\bibitem [{\citenamefont {Tindall}\ \emph {et~al.}(2024)\citenamefont
  {Tindall}, \citenamefont {Fishman}, \citenamefont {Stoudenmire},\ and\
  \citenamefont {Sels}}]{Tindall2024Efficient}%
  \BibitemOpen
  \bibfield  {author} {\bibinfo {author} {\bibfnamefont {J.}~\bibnamefont
  {Tindall}}, \bibinfo {author} {\bibfnamefont {M.}~\bibnamefont {Fishman}},
  \bibinfo {author} {\bibfnamefont {E.~M.}\ \bibnamefont {Stoudenmire}},\ and\
  \bibinfo {author} {\bibfnamefont {D.}~\bibnamefont {Sels}},\ }\bibfield
  {title} {\bibinfo {title} {Efficient tensor network simulation of ibm's eagle
  kicked ising experiment},\ }\href
  {https://doi.org/10.1103/PRXQuantum.5.010308} {\bibfield  {journal} {\bibinfo
   {journal} {PRX Quantum}\ }\textbf {\bibinfo {volume} {5}},\ \bibinfo {pages}
  {010308} (\bibinfo {year} {2024})}\BibitemShut {NoStop}%
\bibitem [{\citenamefont {Begušić}\ \emph {et~al.}(2024)\citenamefont
  {Begušić}, \citenamefont {Gray},\ and\ \citenamefont
  {Chan}}]{begusic2023fast}%
  \BibitemOpen
  \bibfield  {author} {\bibinfo {author} {\bibfnamefont {T.}~\bibnamefont
  {Begušić}}, \bibinfo {author} {\bibfnamefont {J.}~\bibnamefont {Gray}},\
  and\ \bibinfo {author} {\bibfnamefont {G.~K.-L.}\ \bibnamefont {Chan}},\
  }\bibfield  {title} {\bibinfo {title} {Fast and converged classical
  simulations of evidence for the utility of quantum computing before fault
  tolerance},\ }\href {https://doi.org/10.1126/sciadv.adk4321} {\bibfield
  {journal} {\bibinfo  {journal} {Science Advances}\ }\textbf {\bibinfo
  {volume} {10}},\ \bibinfo {pages} {eadk4321} (\bibinfo {year}
  {2024})}\BibitemShut {NoStop}%
\bibitem [{\citenamefont {Tindall}\ \emph
  {et~al.}(2026{\natexlab{a}})\citenamefont {Tindall}, \citenamefont {Mello},
  \citenamefont {Fishman}, \citenamefont {Stoudenmire},\ and\ \citenamefont
  {Sels}}]{tindall2026annealing}%
  \BibitemOpen
  \bibfield  {author} {\bibinfo {author} {\bibfnamefont {J.}~\bibnamefont
  {Tindall}}, \bibinfo {author} {\bibfnamefont {A.~F.}\ \bibnamefont {Mello}},
  \bibinfo {author} {\bibfnamefont {M.}~\bibnamefont {Fishman}}, \bibinfo
  {author} {\bibfnamefont {E.~M.}\ \bibnamefont {Stoudenmire}},\ and\ \bibinfo
  {author} {\bibfnamefont {D.}~\bibnamefont {Sels}},\ }\bibfield  {title}
  {\bibinfo {title} {Dynamics of disordered quantum systems with two- and
  three-dimensional tensor networks},\ }\href
  {https://doi.org/10.1126/science.adx2728} {\bibfield  {journal} {\bibinfo
  {journal} {Science}\ }\textbf {\bibinfo {volume} {392}},\ \bibinfo {pages}
  {868} (\bibinfo {year} {2026}{\natexlab{a}})}\BibitemShut {NoStop}%
\bibitem [{\citenamefont {Park}\ \emph {et~al.}(2025)\citenamefont {Park},
  \citenamefont {Gray},\ and\ \citenamefont {Chan}}]{Park2025IFBP}%
  \BibitemOpen
  \bibfield  {author} {\bibinfo {author} {\bibfnamefont {G.}~\bibnamefont
  {Park}}, \bibinfo {author} {\bibfnamefont {J.}~\bibnamefont {Gray}},\ and\
  \bibinfo {author} {\bibfnamefont {G.~K.-L.}\ \bibnamefont {Chan}},\
  }\bibfield  {title} {\bibinfo {title} {Simulating quantum dynamics in
  two-dimensional lattices with tensor network influence functional belief
  propagation},\ }\href@noop {} {\bibfield  {journal} {\bibinfo  {journal}
  {Physical Review B}\ }\textbf {\bibinfo {volume} {112}},\ \bibinfo {pages}
  {174310} (\bibinfo {year} {2025})}\BibitemShut {NoStop}%
\bibitem [{\citenamefont {Mello}\ \emph {et~al.}(2026)\citenamefont {Mello},
  \citenamefont {Stoudenmire},\ and\ \citenamefont {Tindall}}]{Mello2026}%
  \BibitemOpen
  \bibfield  {author} {\bibinfo {author} {\bibfnamefont {A.~F.}\ \bibnamefont
  {Mello}}, \bibinfo {author} {\bibfnamefont {E.~M.}\ \bibnamefont
  {Stoudenmire}},\ and\ \bibinfo {author} {\bibfnamefont {J.}~\bibnamefont
  {Tindall}},\ }\href {https://arxiv.org/abs/2606.07609} {\bibinfo {title}
  {Finite-temperature formation of magnetic plateaus and simplex liquid states
  on the frustrated ruby lattice}} (\bibinfo {year} {2026}),\ \Eprint
  {https://arxiv.org/abs/2606.07609} {arXiv:2606.07609 [quant-ph]} \BibitemShut
  {NoStop}%
\bibitem [{\citenamefont {Lukin}\ and\ \citenamefont
  {Sotnikov}(2026{\natexlab{a}})}]{Lukin2026}%
  \BibitemOpen
  \bibfield  {author} {\bibinfo {author} {\bibfnamefont {I.~V.}\ \bibnamefont
  {Lukin}}\ and\ \bibinfo {author} {\bibfnamefont {A.~G.}\ \bibnamefont
  {Sotnikov}},\ }\href {https://arxiv.org/abs/2606.27493} {\bibinfo {title}
  {Su(4) heisenberg model on the hyperhoneycomb lattice}} (\bibinfo {year}
  {2026}{\natexlab{a}}),\ \Eprint {https://arxiv.org/abs/2606.27493}
  {arXiv:2606.27493 [quant-ph]} \BibitemShut {NoStop}%
\bibitem [{\citenamefont {Bethe}(1935)}]{Bethe1935}%
  \BibitemOpen
  \bibfield  {author} {\bibinfo {author} {\bibfnamefont {H.~A.}\ \bibnamefont
  {Bethe}},\ }\bibfield  {title} {\bibinfo {title} {Statistical theory of
  superlattices},\ }\href {https://doi.org/10.1098/rspa.1935.0122} {\bibfield
  {journal} {\bibinfo  {journal} {Proceedings of the Royal Society of London.
  Series A - Mathematical and Physical Sciences}\ }\textbf {\bibinfo {volume}
  {150}},\ \bibinfo {pages} {552} (\bibinfo {year} {1935})}\BibitemShut
  {NoStop}%
\bibitem [{\citenamefont {Kikuchi}(1951)}]{Kikuchi51}%
  \BibitemOpen
  \bibfield  {author} {\bibinfo {author} {\bibfnamefont {R.}~\bibnamefont
  {Kikuchi}},\ }\bibfield  {title} {\bibinfo {title} {A theory of cooperative
  phenomena},\ }\href {https://doi.org/10.1103/PhysRev.81.988} {\bibfield
  {journal} {\bibinfo  {journal} {Phys. Rev.}\ }\textbf {\bibinfo {volume}
  {81}},\ \bibinfo {pages} {988} (\bibinfo {year} {1951})}\BibitemShut
  {NoStop}%
\bibitem [{\citenamefont {Yedidia}\ \emph {et~al.}(2005)\citenamefont
  {Yedidia}, \citenamefont {Freeman},\ and\ \citenamefont
  {Weiss}}]{Yedidia2005}%
  \BibitemOpen
  \bibfield  {author} {\bibinfo {author} {\bibfnamefont {J.~S.}\ \bibnamefont
  {Yedidia}}, \bibinfo {author} {\bibfnamefont {W.~T.}\ \bibnamefont
  {Freeman}},\ and\ \bibinfo {author} {\bibfnamefont {Y.}~\bibnamefont
  {Weiss}},\ }\bibfield  {title} {\bibinfo {title} {Constructing free-energy
  approximations and generalized belief propagation algorithms},\ }\href
  {https://doi.org/10.1109/TIT.2005.850085} {\bibfield  {journal} {\bibinfo
  {journal} {IEEE Transactions on Information Theory}\ }\textbf {\bibinfo
  {volume} {51}},\ \bibinfo {pages} {2282} (\bibinfo {year}
  {2005})}\BibitemShut {NoStop}%
\bibitem [{\citenamefont {Jiang}\ \emph {et~al.}(2008)\citenamefont {Jiang},
  \citenamefont {Weng},\ and\ \citenamefont {Xiang}}]{Jiang2008}%
  \BibitemOpen
  \bibfield  {author} {\bibinfo {author} {\bibfnamefont {H.~C.}\ \bibnamefont
  {Jiang}}, \bibinfo {author} {\bibfnamefont {Z.~Y.}\ \bibnamefont {Weng}},\
  and\ \bibinfo {author} {\bibfnamefont {T.}~\bibnamefont {Xiang}},\ }\bibfield
   {title} {\bibinfo {title} {Accurate determination of tensor network state of
  quantum lattice models in two dimensions},\ }\href
  {https://doi.org/10.1103/PhysRevLett.101.090603} {\bibfield  {journal}
  {\bibinfo  {journal} {Physical Review Letters}\ }\textbf {\bibinfo {volume}
  {101}},\ \bibinfo {pages} {090603} (\bibinfo {year} {2008})}\BibitemShut
  {NoStop}%
\bibitem [{\citenamefont {Jahromi}\ and\ \citenamefont
  {Or{\'u}s}(2019)}]{Jahromi2019}%
  \BibitemOpen
  \bibfield  {author} {\bibinfo {author} {\bibfnamefont {S.~S.}\ \bibnamefont
  {Jahromi}}\ and\ \bibinfo {author} {\bibfnamefont {R.}~\bibnamefont
  {Or{\'u}s}},\ }\bibfield  {title} {\bibinfo {title} {Universal tensor-network
  algorithm for any infinite lattice},\ }\href
  {https://doi.org/10.1103/PhysRevB.99.195105} {\bibfield  {journal} {\bibinfo
  {journal} {Phys. Rev. B}\ }\textbf {\bibinfo {volume} {99}},\ \bibinfo
  {pages} {195105} (\bibinfo {year} {2019})}\BibitemShut {NoStop}%
\bibitem [{\citenamefont {Jahromi}\ and\ \citenamefont
  {Or{\'u}s}(2020)}]{Jahromi2020}%
  \BibitemOpen
  \bibfield  {author} {\bibinfo {author} {\bibfnamefont {S.~S.}\ \bibnamefont
  {Jahromi}}\ and\ \bibinfo {author} {\bibfnamefont {R.}~\bibnamefont
  {Or{\'u}s}},\ }\bibfield  {title} {\bibinfo {title} {Thermal bosons in 3d
  optical lattices via tensor networks},\ }\href
  {https://doi.org/10.1038/s41598-020-75548-x} {\bibfield  {journal} {\bibinfo
  {journal} {Scientific Reports}\ }\textbf {\bibinfo {volume} {10}},\ \bibinfo
  {pages} {19051} (\bibinfo {year} {2020})}\BibitemShut {NoStop}%
\bibitem [{\citenamefont {Jahromi}\ \emph {et~al.}(2021)\citenamefont
  {Jahromi}, \citenamefont {Yarloo},\ and\ \citenamefont
  {Or{\'u}s}}]{Jahromi2021}%
  \BibitemOpen
  \bibfield  {author} {\bibinfo {author} {\bibfnamefont {S.~S.}\ \bibnamefont
  {Jahromi}}, \bibinfo {author} {\bibfnamefont {H.}~\bibnamefont {Yarloo}},\
  and\ \bibinfo {author} {\bibfnamefont {R.}~\bibnamefont {Or{\'u}s}},\
  }\bibfield  {title} {\bibinfo {title} {Thermodynamics of three-dimensional
  kitaev quantum spin liquids via tensor networks},\ }\href
  {https://doi.org/10.1103/PhysRevResearch.3.033205} {\bibfield  {journal}
  {\bibinfo  {journal} {Phys. Rev. Res.}\ }\textbf {\bibinfo {volume} {3}},\
  \bibinfo {pages} {033205} (\bibinfo {year} {2021})}\BibitemShut {NoStop}%
\bibitem [{\citenamefont {Gallager}(1962)}]{Gallager1962}%
  \BibitemOpen
  \bibfield  {author} {\bibinfo {author} {\bibfnamefont {R.~G.}\ \bibnamefont
  {Gallager}},\ }\bibfield  {title} {\bibinfo {title} {Low-density parity-check
  codes},\ }\href {https://doi.org/10.1109/TIT.1962.1057683} {\bibfield
  {journal} {\bibinfo  {journal} {IRE Transactions on Information Theory}\
  }\textbf {\bibinfo {volume} {8}},\ \bibinfo {pages} {21} (\bibinfo {year}
  {1962})}\BibitemShut {NoStop}%
\bibitem [{\citenamefont {Pearl}(1988)}]{Pearl1988}%
  \BibitemOpen
  \bibfield  {author} {\bibinfo {author} {\bibfnamefont {J.}~\bibnamefont
  {Pearl}},\ }\href@noop {} {\emph {\bibinfo {title} {Probabilistic Reasoning
  in Intelligent Systems: Networks of Plausible Inference}}},\ \bibinfo
  {edition} {2nd}\ ed.\ (\bibinfo  {publisher} {Morgan Kaufmann Publishers},\
  \bibinfo {address} {San Mateo, CA},\ \bibinfo {year} {1988})\BibitemShut
  {NoStop}%
\bibitem [{\citenamefont {Murphy}\ \emph {et~al.}(1999)\citenamefont {Murphy},
  \citenamefont {Weiss},\ and\ \citenamefont {Jordan}}]{Murphy1999}%
  \BibitemOpen
  \bibfield  {author} {\bibinfo {author} {\bibfnamefont {K.~P.}\ \bibnamefont
  {Murphy}}, \bibinfo {author} {\bibfnamefont {Y.}~\bibnamefont {Weiss}},\ and\
  \bibinfo {author} {\bibfnamefont {M.~I.}\ \bibnamefont {Jordan}},\ }\bibfield
   {title} {\bibinfo {title} {Loopy belief propagation for approximate
  inference: An empirical study},\ }in\ \href@noop {} {\emph {\bibinfo
  {booktitle} {Proceedings of the Fifteenth Conference on Uncertainty in
  Artificial Intelligence (UAI)}}}\ (\bibinfo {year} {1999})\ pp.\ \bibinfo
  {pages} {467--475},\ \Eprint {https://arxiv.org/abs/1301.6725}
  {arXiv:1301.6725} \BibitemShut {NoStop}%
\bibitem [{\citenamefont {Weiss}(2000)}]{Weiss2000}%
  \BibitemOpen
  \bibfield  {author} {\bibinfo {author} {\bibfnamefont {Y.}~\bibnamefont
  {Weiss}},\ }\bibfield  {title} {\bibinfo {title} {{Correctness of Local
  Probability Propagation in Graphical Models with Loops}},\ }\href
  {https://doi.org/10.1162/089976600300015880} {\bibfield  {journal} {\bibinfo
  {journal} {Neural Computation}\ }\textbf {\bibinfo {volume} {12}},\ \bibinfo
  {pages} {1} (\bibinfo {year} {2000})}\BibitemShut {NoStop}%
\bibitem [{\citenamefont {Yedidia}\ \emph {et~al.}(2001)\citenamefont
  {Yedidia}, \citenamefont {Freeman},\ and\ \citenamefont
  {Weiss}}]{Yedidia2001}%
  \BibitemOpen
  \bibfield  {author} {\bibinfo {author} {\bibfnamefont {J.~S.}\ \bibnamefont
  {Yedidia}}, \bibinfo {author} {\bibfnamefont {W.~T.}\ \bibnamefont
  {Freeman}},\ and\ \bibinfo {author} {\bibfnamefont {Y.}~\bibnamefont
  {Weiss}},\ }\href {https://www.merl.com/publications/docs/TR2001-16.pdf}
  {\emph {\bibinfo {title} {Bethe free energy, Kikuchi approximations, and
  belief propagation algorithms}}},\ \bibinfo {type} {Tech. Rep.}\ \bibinfo
  {number} {TR2001-16}\ (\bibinfo  {institution} {Mitsubishi Electric Research
  Laboratories},\ \bibinfo {year} {2001})\BibitemShut {NoStop}%
\bibitem [{\citenamefont {Kschischang}\ \emph {et~al.}(2001)\citenamefont
  {Kschischang}, \citenamefont {Frey},\ and\ \citenamefont
  {Loeliger}}]{Kschischang2001}%
  \BibitemOpen
  \bibfield  {author} {\bibinfo {author} {\bibfnamefont {F.~R.}\ \bibnamefont
  {Kschischang}}, \bibinfo {author} {\bibfnamefont {B.~J.}\ \bibnamefont
  {Frey}},\ and\ \bibinfo {author} {\bibfnamefont {H.-A.}\ \bibnamefont
  {Loeliger}},\ }\bibfield  {title} {\bibinfo {title} {Factor graphs and the
  sum-product algorithm},\ }\href {https://doi.org/10.1109/18.910572}
  {\bibfield  {journal} {\bibinfo  {journal} {IEEE Transactions on Information
  Theory}\ }\textbf {\bibinfo {volume} {47}},\ \bibinfo {pages} {498} (\bibinfo
  {year} {2001})}\BibitemShut {NoStop}%
\bibitem [{\citenamefont {Poulin}\ and\ \citenamefont
  {Chung}(2008)}]{Poulin2008}%
  \BibitemOpen
  \bibfield  {author} {\bibinfo {author} {\bibfnamefont {D.}~\bibnamefont
  {Poulin}}\ and\ \bibinfo {author} {\bibfnamefont {Y.}~\bibnamefont {Chung}},\
  }\bibfield  {title} {\bibinfo {title} {On the iterative decoding of sparse
  quantum codes},\ }\href {https://doi.org/10.26421/QIC8.10-8} {\bibfield
  {journal} {\bibinfo  {journal} {Quantum Information and Computation}\
  }\textbf {\bibinfo {volume} {8}},\ \bibinfo {pages} {987} (\bibinfo {year}
  {2008})}\BibitemShut {NoStop}%
\bibitem [{\citenamefont {M{\'e}zard}\ and\ \citenamefont
  {Montanari}(2009)}]{MezardMontanari2009}%
  \BibitemOpen
  \bibfield  {author} {\bibinfo {author} {\bibfnamefont {M.}~\bibnamefont
  {M{\'e}zard}}\ and\ \bibinfo {author} {\bibfnamefont {A.}~\bibnamefont
  {Montanari}},\ }\href@noop {} {\emph {\bibinfo {title} {Information, Physics,
  and Computation}}}\ (\bibinfo  {publisher} {Oxford University Press},\
  \bibinfo {address} {Oxford},\ \bibinfo {year} {2009})\BibitemShut {NoStop}%
\bibitem [{\citenamefont {Koller}\ and\ \citenamefont
  {Friedman}(2009)}]{KollerFriedman2009}%
  \BibitemOpen
  \bibfield  {author} {\bibinfo {author} {\bibfnamefont {D.}~\bibnamefont
  {Koller}}\ and\ \bibinfo {author} {\bibfnamefont {N.}~\bibnamefont
  {Friedman}},\ }\href@noop {} {\emph {\bibinfo {title} {Probabilistic
  Graphical Models: Principles and Techniques}}}\ (\bibinfo  {publisher} {MIT
  Press},\ \bibinfo {address} {Cambridge, MA},\ \bibinfo {year}
  {2009})\BibitemShut {NoStop}%
\bibitem [{\citenamefont {Roffe}\ \emph {et~al.}(2020)\citenamefont {Roffe},
  \citenamefont {White}, \citenamefont {Burton},\ and\ \citenamefont
  {Campbell}}]{Roffe2020}%
  \BibitemOpen
  \bibfield  {author} {\bibinfo {author} {\bibfnamefont {J.}~\bibnamefont
  {Roffe}}, \bibinfo {author} {\bibfnamefont {D.~R.}\ \bibnamefont {White}},
  \bibinfo {author} {\bibfnamefont {S.}~\bibnamefont {Burton}},\ and\ \bibinfo
  {author} {\bibfnamefont {E.}~\bibnamefont {Campbell}},\ }\bibfield  {title}
  {\bibinfo {title} {Decoding across the quantum low-density parity-check code
  landscape},\ }\href {https://doi.org/10.1103/PhysRevResearch.2.043423}
  {\bibfield  {journal} {\bibinfo  {journal} {Physical Review Research}\
  }\textbf {\bibinfo {volume} {2}},\ \bibinfo {pages} {043423} (\bibinfo {year}
  {2020})}\BibitemShut {NoStop}%
\bibitem [{\citenamefont {Panteleev}\ and\ \citenamefont
  {Kalachev}(2021)}]{Panteleev2021}%
  \BibitemOpen
  \bibfield  {author} {\bibinfo {author} {\bibfnamefont {P.}~\bibnamefont
  {Panteleev}}\ and\ \bibinfo {author} {\bibfnamefont {G.}~\bibnamefont
  {Kalachev}},\ }\bibfield  {title} {\bibinfo {title} {Degenerate quantum
  {LDPC} codes with good finite length performance},\ }\href
  {https://doi.org/10.22331/q-2021-11-22-585} {\bibfield  {journal} {\bibinfo
  {journal} {Quantum}\ }\textbf {\bibinfo {volume} {5}},\ \bibinfo {pages}
  {585} (\bibinfo {year} {2021})}\BibitemShut {NoStop}%
\bibitem [{\citenamefont {Evenbly}\ \emph {et~al.}(2026)\citenamefont
  {Evenbly}, \citenamefont {Pancotti}, \citenamefont {Milsted}, \citenamefont
  {Gray},\ and\ \citenamefont {Chan}}]{EvenblyLoopSeries}%
  \BibitemOpen
  \bibfield  {author} {\bibinfo {author} {\bibfnamefont {G.}~\bibnamefont
  {Evenbly}}, \bibinfo {author} {\bibfnamefont {N.}~\bibnamefont {Pancotti}},
  \bibinfo {author} {\bibfnamefont {A.}~\bibnamefont {Milsted}}, \bibinfo
  {author} {\bibfnamefont {J.}~\bibnamefont {Gray}},\ and\ \bibinfo {author}
  {\bibfnamefont {G.~K.-L.}\ \bibnamefont {Chan}},\ }\bibfield  {title}
  {\bibinfo {title} {Loop series expansions for tensor networks},\ }\href
  {https://doi.org/10.1103/vqks-cr6x} {\bibfield  {journal} {\bibinfo
  {journal} {Phys. Rev. Res.}\ }\textbf {\bibinfo {volume} {8}},\ \bibinfo
  {pages} {013245} (\bibinfo {year} {2026})}\BibitemShut {NoStop}%
\bibitem [{\citenamefont {Midha}\ and\ \citenamefont
  {Zhang}(2026)}]{Midha_Zhang_BP}%
  \BibitemOpen
  \bibfield  {author} {\bibinfo {author} {\bibfnamefont {S.}~\bibnamefont
  {Midha}}\ and\ \bibinfo {author} {\bibfnamefont {Y.~F.}\ \bibnamefont
  {Zhang}},\ }\bibfield  {title} {\bibinfo {title} {Beyond belief propagation:
  Cluster-corrected tensor network contraction with exponential convergence},\
  }\href {https://doi.org/10.1103/sdlx-d3tn} {\bibfield  {journal} {\bibinfo
  {journal} {PRX Quantum}\ }\textbf {\bibinfo {volume} {7}},\ \bibinfo {pages}
  {033010} (\bibinfo {year} {2026})}\BibitemShut {NoStop}%
\bibitem [{\citenamefont {Midha}\ \emph
  {et~al.}(2026{\natexlab{a}})\citenamefont {Midha}, \citenamefont {Sommers},
  \citenamefont {Tindall},\ and\ \citenamefont {Abanin}}]{Midha_Sommers_BP}%
  \BibitemOpen
  \bibfield  {author} {\bibinfo {author} {\bibfnamefont {S.}~\bibnamefont
  {Midha}}, \bibinfo {author} {\bibfnamefont {G.~M.}\ \bibnamefont {Sommers}},
  \bibinfo {author} {\bibfnamefont {J.}~\bibnamefont {Tindall}},\ and\ \bibinfo
  {author} {\bibfnamefont {D.~A.}\ \bibnamefont {Abanin}},\ }\href@noop {}
  {\bibinfo {title} {Belief propagation and tensor network expansions for
  many-body quantum systems: Rigorous results and fundamental limits}}
  (\bibinfo {year} {2026}{\natexlab{a}}),\ \Eprint
  {https://arxiv.org/abs/2604.03228} {arXiv:2604.03228 [quant-ph]} \BibitemShut
  {NoStop}%
\bibitem [{\citenamefont {Midha}\ \emph
  {et~al.}(2026{\natexlab{b}})\citenamefont {Midha}, \citenamefont {Zhang},
  \citenamefont {Malz}, \citenamefont {Abanin},\ and\ \citenamefont
  {Gopalakrishnan}}]{Midha_Locality}%
  \BibitemOpen
  \bibfield  {author} {\bibinfo {author} {\bibfnamefont {S.}~\bibnamefont
  {Midha}}, \bibinfo {author} {\bibfnamefont {Y.~F.}\ \bibnamefont {Zhang}},
  \bibinfo {author} {\bibfnamefont {D.}~\bibnamefont {Malz}}, \bibinfo {author}
  {\bibfnamefont {D.~A.}\ \bibnamefont {Abanin}},\ and\ \bibinfo {author}
  {\bibfnamefont {S.}~\bibnamefont {Gopalakrishnan}},\ }\bibfield  {title}
  {\bibinfo {title} {Algorithmic locality of quantum tensor network belief
  propagation},\ }\href {https://doi.org/10.1103/cphk-zj7n} {\bibfield
  {journal} {\bibinfo  {journal} {Phys. Rev. B}\ }\textbf {\bibinfo {volume}
  {114}},\ \bibinfo {pages} {365104} (\bibinfo {year}
  {2026}{\natexlab{b}})}\BibitemShut {NoStop}%
\bibitem [{\citenamefont {Chertkov}\ and\ \citenamefont
  {Chernyak}(2006{\natexlab{a}})}]{ChertkovChernyakLoop1}%
  \BibitemOpen
  \bibfield  {author} {\bibinfo {author} {\bibfnamefont {M.}~\bibnamefont
  {Chertkov}}\ and\ \bibinfo {author} {\bibfnamefont {V.~Y.}\ \bibnamefont
  {Chernyak}},\ }\bibfield  {title} {\bibinfo {title} {Loop series for discrete
  statistical models on graphs},\ }\href
  {https://iopscience.iop.org/article/10.1088/1742-5468/2006/06/P06009}
  {\bibfield  {journal} {\bibinfo  {journal} {Journal of Statistical Mechanics:
  Theory and Experiment}\ }\textbf {\bibinfo {volume} {2006}},\ \bibinfo
  {pages} {P06009} (\bibinfo {year} {2006}{\natexlab{a}})}\BibitemShut
  {NoStop}%
\bibitem [{\citenamefont {Gray}\ \emph {et~al.}(2026)\citenamefont {Gray},
  \citenamefont {Park}, \citenamefont {Evenbly}, \citenamefont {Pancotti},
  \citenamefont {Kj{\o}nstad},\ and\ \citenamefont
  {Chan}}]{Gray2025LoopCluster}%
  \BibitemOpen
  \bibfield  {author} {\bibinfo {author} {\bibfnamefont {J.}~\bibnamefont
  {Gray}}, \bibinfo {author} {\bibfnamefont {G.}~\bibnamefont {Park}}, \bibinfo
  {author} {\bibfnamefont {G.}~\bibnamefont {Evenbly}}, \bibinfo {author}
  {\bibfnamefont {N.}~\bibnamefont {Pancotti}}, \bibinfo {author}
  {\bibfnamefont {E.~F.}\ \bibnamefont {Kj{\o}nstad}},\ and\ \bibinfo {author}
  {\bibfnamefont {G.~K.-L.}\ \bibnamefont {Chan}},\ }\bibfield  {title}
  {\bibinfo {title} {Tensor network loop cluster expansions for quantum
  many-body problems},\ }\href {https://doi.org/10.1103/r6mz-6q3g} {\bibfield
  {journal} {\bibinfo  {journal} {Phys. Rev. B}\ }\textbf {\bibinfo {volume}
  {113}},\ \bibinfo {pages} {235135} (\bibinfo {year} {2026})}\BibitemShut
  {NoStop}%
\bibitem [{\citenamefont {Tindall}\ \emph
  {et~al.}(2026{\natexlab{b}})\citenamefont {Tindall}, \citenamefont
  {Sommers},\ and\ \citenamefont {Kappen}}]{Tindall2026GBP}%
  \BibitemOpen
  \bibfield  {author} {\bibinfo {author} {\bibfnamefont {J.}~\bibnamefont
  {Tindall}}, \bibinfo {author} {\bibfnamefont {G.~M.}\ \bibnamefont
  {Sommers}},\ and\ \bibinfo {author} {\bibfnamefont {H.}~\bibnamefont
  {Kappen}},\ }\href@noop {} {\bibinfo {title} {Contracting tensor networks
  with generalized belief propagation}} (\bibinfo {year}
  {2026}{\natexlab{b}}),\ \Eprint {https://arxiv.org/abs/2604.24760}
  {arXiv:2604.24760 [quant-ph]} \BibitemShut {NoStop}%
\bibitem [{\citenamefont {Woolls}\ \emph {et~al.}(2026)\citenamefont {Woolls},
  \citenamefont {Jahanbani}, \citenamefont {Pashikanti}, \citenamefont
  {Fishman}, \citenamefont {Tindall},\ and\ \citenamefont
  {Zaletel}}]{Woolls2026MPBP}%
  \BibitemOpen
  \bibfield  {author} {\bibinfo {author} {\bibfnamefont {G.}~\bibnamefont
  {Woolls}}, \bibinfo {author} {\bibfnamefont {S.}~\bibnamefont {Jahanbani}},
  \bibinfo {author} {\bibfnamefont {A.}~\bibnamefont {Pashikanti}}, \bibinfo
  {author} {\bibfnamefont {M.~T.}\ \bibnamefont {Fishman}}, \bibinfo {author}
  {\bibfnamefont {J.}~\bibnamefont {Tindall}},\ and\ \bibinfo {author}
  {\bibfnamefont {M.~P.}\ \bibnamefont {Zaletel}},\ }\href@noop {} {\bibinfo
  {title} {Matrix product belief propagation}} (\bibinfo {year} {2026}),\
  \Eprint {https://arxiv.org/abs/2609.05598} {arXiv:2609.05598 [quant-ph]}
  \BibitemShut {NoStop}%
\bibitem [{\citenamefont {Lukin}\ and\ \citenamefont
  {Sotnikov}(2026{\natexlab{b}})}]{Lukin2026CTMRG}%
  \BibitemOpen
  \bibfield  {author} {\bibinfo {author} {\bibfnamefont {I.}~\bibnamefont
  {Lukin}}\ and\ \bibinfo {author} {\bibfnamefont {A.}~\bibnamefont
  {Sotnikov}},\ }\href@noop {} {\bibinfo {title} {{CTMRG} as a tensor-network
  message-passing algorithm}} (\bibinfo {year} {2026}{\natexlab{b}}),\ \Eprint
  {https://arxiv.org/abs/2610.00631} {arXiv:2610.00631 [cond-mat.stat-mech]}
  \BibitemShut {NoStop}%
\bibitem [{\citenamefont {Nishino}\ \emph {et~al.}(2000)\citenamefont
  {Nishino}, \citenamefont {Okunishi}, \citenamefont {Hieida}, \citenamefont
  {Maeshima},\ and\ \citenamefont {Akutsu}}]{Nishino2000}%
  \BibitemOpen
  \bibfield  {author} {\bibinfo {author} {\bibfnamefont {T.}~\bibnamefont
  {Nishino}}, \bibinfo {author} {\bibfnamefont {K.}~\bibnamefont {Okunishi}},
  \bibinfo {author} {\bibfnamefont {Y.}~\bibnamefont {Hieida}}, \bibinfo
  {author} {\bibfnamefont {N.}~\bibnamefont {Maeshima}},\ and\ \bibinfo
  {author} {\bibfnamefont {Y.}~\bibnamefont {Akutsu}},\ }\bibfield  {title}
  {\bibinfo {title} {Self-consistent tensor product variational approximation
  for {3D} classical models},\ }\href
  {https://doi.org/10.1016/S0550-3213(00)00133-4} {\bibfield  {journal}
  {\bibinfo  {journal} {Nuclear Physics B}\ }\textbf {\bibinfo {volume}
  {575}},\ \bibinfo {pages} {504} (\bibinfo {year} {2000})}\BibitemShut
  {NoStop}%
\bibitem [{\citenamefont {Nishino}\ \emph {et~al.}(2001)\citenamefont
  {Nishino}, \citenamefont {Hieida}, \citenamefont {Okunishi}, \citenamefont
  {Maeshima}, \citenamefont {Akutsu},\ and\ \citenamefont
  {Gendiar}}]{Nishino2001}%
  \BibitemOpen
  \bibfield  {author} {\bibinfo {author} {\bibfnamefont {T.}~\bibnamefont
  {Nishino}}, \bibinfo {author} {\bibfnamefont {Y.}~\bibnamefont {Hieida}},
  \bibinfo {author} {\bibfnamefont {K.}~\bibnamefont {Okunishi}}, \bibinfo
  {author} {\bibfnamefont {N.}~\bibnamefont {Maeshima}}, \bibinfo {author}
  {\bibfnamefont {Y.}~\bibnamefont {Akutsu}},\ and\ \bibinfo {author}
  {\bibfnamefont {A.}~\bibnamefont {Gendiar}},\ }\bibfield  {title} {\bibinfo
  {title} {{Two-Dimensional Tensor Product Variational Formulation}},\ }\href
  {https://doi.org/10.1143/PTP.105.409} {\bibfield  {journal} {\bibinfo
  {journal} {Progress of Theoretical Physics}\ }\textbf {\bibinfo {volume}
  {105}},\ \bibinfo {pages} {409} (\bibinfo {year} {2001})}\BibitemShut
  {NoStop}%
\bibitem [{\citenamefont {Corboz}\ \emph {et~al.}(2010)\citenamefont {Corboz},
  \citenamefont {Orús}, \citenamefont {Bauer},\ and\ \citenamefont
  {Vidal}}]{Corboz2010}%
  \BibitemOpen
  \bibfield  {author} {\bibinfo {author} {\bibfnamefont {P.}~\bibnamefont
  {Corboz}}, \bibinfo {author} {\bibfnamefont {R.}~\bibnamefont {Orús}},
  \bibinfo {author} {\bibfnamefont {B.}~\bibnamefont {Bauer}},\ and\ \bibinfo
  {author} {\bibfnamefont {G.}~\bibnamefont {Vidal}},\ }\bibfield  {title}
  {\bibinfo {title} {Simulation of strongly correlated fermions in two spatial
  dimensions with fermionic projected entangled-pair states},\ }\href
  {https://doi.org/10.1103/PhysRevB.81.165104} {\bibfield  {journal} {\bibinfo
  {journal} {Physical Review B}\ }\textbf {\bibinfo {volume} {81}},\ \bibinfo
  {pages} {165104} (\bibinfo {year} {2010})}\BibitemShut {NoStop}%
\bibitem [{\citenamefont {Corboz}(2016)}]{Corboz2016}%
  \BibitemOpen
  \bibfield  {author} {\bibinfo {author} {\bibfnamefont {P.}~\bibnamefont
  {Corboz}},\ }\bibfield  {title} {\bibinfo {title} {Variational optimization
  with infinite projected entangled-pair states},\ }\href
  {https://doi.org/10.1103/PhysRevB.94.035133} {\bibfield  {journal} {\bibinfo
  {journal} {Physical Review B}\ }\textbf {\bibinfo {volume} {94}},\ \bibinfo
  {pages} {035133} (\bibinfo {year} {2016})}\BibitemShut {NoStop}%
\bibitem [{\citenamefont {Liao}\ \emph {et~al.}(2019)\citenamefont {Liao},
  \citenamefont {Liu}, \citenamefont {Wang},\ and\ \citenamefont
  {Xiang}}]{Liao2019}%
  \BibitemOpen
  \bibfield  {author} {\bibinfo {author} {\bibfnamefont {H.-J.}\ \bibnamefont
  {Liao}}, \bibinfo {author} {\bibfnamefont {J.-G.}\ \bibnamefont {Liu}},
  \bibinfo {author} {\bibfnamefont {L.}~\bibnamefont {Wang}},\ and\ \bibinfo
  {author} {\bibfnamefont {T.}~\bibnamefont {Xiang}},\ }\bibfield  {title}
  {\bibinfo {title} {Differentiable {Programming} {Tensor} {Networks}},\ }\href
  {https://doi.org/10.1103/PhysRevX.9.031041} {\bibfield  {journal} {\bibinfo
  {journal} {Physical Review X}\ }\textbf {\bibinfo {volume} {9}},\ \bibinfo
  {pages} {031041} (\bibinfo {year} {2019})}\BibitemShut {NoStop}%
\bibitem [{\citenamefont {Cao}\ and\ \citenamefont {Vontobel}(2017)}]{Cao2017}%
  \BibitemOpen
  \bibfield  {author} {\bibinfo {author} {\bibfnamefont {M.~X.}\ \bibnamefont
  {Cao}}\ and\ \bibinfo {author} {\bibfnamefont {P.~O.}\ \bibnamefont
  {Vontobel}},\ }\bibfield  {title} {\bibinfo {title} {Double-edge factor
  graphs: Definition, properties, and examples},\ }in\ \href
  {https://doi.org/10.1109/itw.2017.8277985} {\emph {\bibinfo {booktitle} {2017
  IEEE Information Theory Workshop (ITW)}}}\ (\bibinfo  {publisher} {IEEE},\
  \bibinfo {year} {2017})\ pp.\ \bibinfo {pages} {136--140}\BibitemShut
  {NoStop}%
\bibitem [{\citenamefont {Elidan}\ \emph {et~al.}(2006)\citenamefont {Elidan},
  \citenamefont {McGraw},\ and\ \citenamefont {Koller}}]{Elidan2006}%
  \BibitemOpen
  \bibfield  {author} {\bibinfo {author} {\bibfnamefont {G.}~\bibnamefont
  {Elidan}}, \bibinfo {author} {\bibfnamefont {I.}~\bibnamefont {McGraw}},\
  and\ \bibinfo {author} {\bibfnamefont {D.}~\bibnamefont {Koller}},\
  }\bibfield  {title} {\bibinfo {title} {Residual belief propagation: Informed
  scheduling for asynchronous message passing},\ }in\ \href@noop {} {\emph
  {\bibinfo {booktitle} {Proceedings of the Twenty-Second Conference on
  Uncertainty in Artificial Intelligence (UAI)}}}\ (\bibinfo {year} {2006})\
  pp.\ \bibinfo {pages} {165--173},\ \Eprint {https://arxiv.org/abs/1206.6837}
  {arXiv:1206.6837} \BibitemShut {NoStop}%
\bibitem [{\citenamefont {Kikuchi}(1974)}]{Kikuchi1974}%
  \BibitemOpen
  \bibfield  {author} {\bibinfo {author} {\bibfnamefont {R.}~\bibnamefont
  {Kikuchi}},\ }\bibfield  {title} {\bibinfo {title} {Superposition
  approximation and natural iteration calculation in cluster-variation
  method},\ }\href@noop {} {\bibfield  {journal} {\bibinfo  {journal} {J. Chem.
  Phys.}\ }\textbf {\bibinfo {volume} {60}},\ \bibinfo {pages} {1071} (\bibinfo
  {year} {1974})}\BibitemShut {NoStop}%
\bibitem [{\citenamefont {Pelizzola}(2005)}]{Pelizzola2005}%
  \BibitemOpen
  \bibfield  {author} {\bibinfo {author} {\bibfnamefont {A.}~\bibnamefont
  {Pelizzola}},\ }\bibfield  {title} {\bibinfo {title} {Cluster variation
  method in statistical physics and probabilistic graphical models},\ }\href
  {https://doi.org/10.1088/0305-4470/38/33/R01} {\bibfield  {journal} {\bibinfo
   {journal} {J. Phys. A: Math. Gen.}\ }\textbf {\bibinfo {volume} {38}},\
  \bibinfo {pages} {R309} (\bibinfo {year} {2005})},\ \Eprint
  {https://arxiv.org/abs/cond-mat/0508216} {arXiv:cond-mat/0508216}
  \BibitemShut {NoStop}%
\bibitem [{\citenamefont {Yuille}(2002)}]{Yuille2002}%
  \BibitemOpen
  \bibfield  {author} {\bibinfo {author} {\bibfnamefont {A.~L.}\ \bibnamefont
  {Yuille}},\ }\bibfield  {title} {\bibinfo {title} {{CCCP} algorithms to
  minimize the {Bethe} and {Kikuchi} free energies: Convergent alternatives to
  belief propagation},\ }\href {https://doi.org/10.1162/08997660260028674}
  {\bibfield  {journal} {\bibinfo  {journal} {Neural Comput.}\ }\textbf
  {\bibinfo {volume} {14}},\ \bibinfo {pages} {1691} (\bibinfo {year}
  {2002})}\BibitemShut {NoStop}%
\bibitem [{\citenamefont {Heskes}\ \emph {et~al.}(2003)\citenamefont {Heskes},
  \citenamefont {Albers},\ and\ \citenamefont {Kappen}}]{Heskes2003}%
  \BibitemOpen
  \bibfield  {author} {\bibinfo {author} {\bibfnamefont {T.}~\bibnamefont
  {Heskes}}, \bibinfo {author} {\bibfnamefont {K.}~\bibnamefont {Albers}},\
  and\ \bibinfo {author} {\bibfnamefont {B.}~\bibnamefont {Kappen}},\
  }\bibfield  {title} {\bibinfo {title} {Approximate inference and constrained
  optimization},\ }in\ \href@noop {} {\emph {\bibinfo {booktitle} {Proceedings
  of the Nineteenth Conference on Uncertainty in Artificial Intelligence
  (UAI)}}}\ (\bibinfo {year} {2003})\ pp.\ \bibinfo {pages} {313--320},\
  \Eprint {https://arxiv.org/abs/1212.2480} {arXiv:1212.2480} \BibitemShut
  {NoStop}%
\bibitem [{\citenamefont {Frey}(1998)}]{Frey1998}%
  \BibitemOpen
  \bibfield  {author} {\bibinfo {author} {\bibfnamefont {B.~J.}\ \bibnamefont
  {Frey}},\ }\href
  {https://mitpress.mit.edu/9780262062022/graphical-models-for-machine-learning-and-digital-communication/}
  {\emph {\bibinfo {title} {Graphical Models for Machine Learning and Digital
  Communication}}},\ Adaptive Computation and Machine Learning\ (\bibinfo
  {publisher} {MIT Press},\ \bibinfo {address} {Cambridge, MA},\ \bibinfo
  {year} {1998})\BibitemShut {NoStop}%
\bibitem [{\citenamefont {Robeva}\ and\ \citenamefont
  {Seigal}(2019)}]{Robeva2019}%
  \BibitemOpen
  \bibfield  {author} {\bibinfo {author} {\bibfnamefont {E.}~\bibnamefont
  {Robeva}}\ and\ \bibinfo {author} {\bibfnamefont {A.}~\bibnamefont
  {Seigal}},\ }\bibfield  {title} {\bibinfo {title} {Duality of graphical
  models and tensor networks},\ }\href {https://doi.org/10.1093/imaiai/iay009}
  {\bibfield  {journal} {\bibinfo  {journal} {Information and Inference: A
  Journal of the IMA}\ }\textbf {\bibinfo {volume} {8}},\ \bibinfo {pages}
  {273} (\bibinfo {year} {2019})}\BibitemShut {NoStop}%
\bibitem [{\citenamefont {Ran}\ \emph {et~al.}(2012)\citenamefont {Ran},
  \citenamefont {Li}, \citenamefont {Xi}, \citenamefont {Zhang},\ and\
  \citenamefont {Su}}]{Ran2012}%
  \BibitemOpen
  \bibfield  {author} {\bibinfo {author} {\bibfnamefont {S.-J.}\ \bibnamefont
  {Ran}}, \bibinfo {author} {\bibfnamefont {W.}~\bibnamefont {Li}}, \bibinfo
  {author} {\bibfnamefont {B.}~\bibnamefont {Xi}}, \bibinfo {author}
  {\bibfnamefont {Z.}~\bibnamefont {Zhang}},\ and\ \bibinfo {author}
  {\bibfnamefont {G.}~\bibnamefont {Su}},\ }\bibfield  {title} {\bibinfo
  {title} {Optimized decimation of tensor networks with super-orthogonalization
  for two-dimensional quantum lattice models},\ }\href
  {https://doi.org/10.1103/PhysRevB.86.134429} {\bibfield  {journal} {\bibinfo
  {journal} {Phys. Rev. B}\ }\textbf {\bibinfo {volume} {86}},\ \bibinfo
  {pages} {134429} (\bibinfo {year} {2012})}\BibitemShut {NoStop}%
\bibitem [{\citenamefont {Wang}\ \emph {et~al.}(2024)\citenamefont {Wang},
  \citenamefont {Zhang}, \citenamefont {Pan},\ and\ \citenamefont
  {Zhang}}]{Wang2024TNMP}%
  \BibitemOpen
  \bibfield  {author} {\bibinfo {author} {\bibfnamefont {Y.}~\bibnamefont
  {Wang}}, \bibinfo {author} {\bibfnamefont {Y.~E.}\ \bibnamefont {Zhang}},
  \bibinfo {author} {\bibfnamefont {F.}~\bibnamefont {Pan}},\ and\ \bibinfo
  {author} {\bibfnamefont {P.}~\bibnamefont {Zhang}},\ }\bibfield  {title}
  {\bibinfo {title} {Tensor network message passing},\ }\href
  {https://doi.org/10.1103/PhysRevLett.132.117401} {\bibfield  {journal}
  {\bibinfo  {journal} {Physical Review Letters}\ }\textbf {\bibinfo {volume}
  {132}},\ \bibinfo {pages} {117401} (\bibinfo {year} {2024})}\BibitemShut
  {NoStop}%
\bibitem [{\citenamefont {Gray}\ and\ \citenamefont
  {Chan}(2024)}]{Gray2024HAC}%
  \BibitemOpen
  \bibfield  {author} {\bibinfo {author} {\bibfnamefont {J.}~\bibnamefont
  {Gray}}\ and\ \bibinfo {author} {\bibfnamefont {G.~K.-L.}\ \bibnamefont
  {Chan}},\ }\bibfield  {title} {\bibinfo {title} {Hyperoptimized approximate
  contraction of tensor networks with arbitrary geometry},\ }\href
  {https://doi.org/10.1103/PhysRevX.14.011009} {\bibfield  {journal} {\bibinfo
  {journal} {Phys. Rev. X}\ }\textbf {\bibinfo {volume} {14}},\ \bibinfo
  {pages} {011009} (\bibinfo {year} {2024})}\BibitemShut {NoStop}%
\bibitem [{\citenamefont {Guo}\ \emph {et~al.}(2023)\citenamefont {Guo},
  \citenamefont {Poletti},\ and\ \citenamefont {Arad}}]{Guo2023BlockBP}%
  \BibitemOpen
  \bibfield  {author} {\bibinfo {author} {\bibfnamefont {C.}~\bibnamefont
  {Guo}}, \bibinfo {author} {\bibfnamefont {D.}~\bibnamefont {Poletti}},\ and\
  \bibinfo {author} {\bibfnamefont {I.}~\bibnamefont {Arad}},\ }\bibfield
  {title} {\bibinfo {title} {Block belief propagation algorithm for
  two-dimensional tensor networks},\ }\href
  {https://doi.org/10.1103/PhysRevB.108.125111} {\bibfield  {journal} {\bibinfo
   {journal} {Physical Review B}\ }\textbf {\bibinfo {volume} {108}},\ \bibinfo
  {pages} {125111} (\bibinfo {year} {2023})}\BibitemShut {NoStop}%
\bibitem [{\citenamefont {Kappen}\ and\ \citenamefont
  {Wiegerinck}(2001)}]{Kappen2001}%
  \BibitemOpen
  \bibfield  {author} {\bibinfo {author} {\bibfnamefont {H.~J.}\ \bibnamefont
  {Kappen}}\ and\ \bibinfo {author} {\bibfnamefont {W.}~\bibnamefont
  {Wiegerinck}},\ }\bibfield  {title} {\bibinfo {title} {Novel iteration
  schemes for the cluster variation method},\ }in\ \href@noop {} {\emph
  {\bibinfo {booktitle} {Advances in Neural Information Processing Systems
  14}}}\ (\bibinfo {year} {2001})\ pp.\ \bibinfo {pages} {415--422}\BibitemShut
  {NoStop}%
\bibitem [{\citenamefont {Ran}\ \emph {et~al.}(2013)\citenamefont {Ran},
  \citenamefont {Xi}, \citenamefont {Liu},\ and\ \citenamefont {Su}}]{Ran2013}%
  \BibitemOpen
  \bibfield  {author} {\bibinfo {author} {\bibfnamefont {S.-J.}\ \bibnamefont
  {Ran}}, \bibinfo {author} {\bibfnamefont {B.}~\bibnamefont {Xi}}, \bibinfo
  {author} {\bibfnamefont {T.}~\bibnamefont {Liu}},\ and\ \bibinfo {author}
  {\bibfnamefont {G.}~\bibnamefont {Su}},\ }\bibfield  {title} {\bibinfo
  {title} {Theory of network contractor dynamics for exploring thermodynamic
  properties of two-dimensional quantum lattice models},\ }\href
  {https://doi.org/10.1103/PhysRevB.88.064407} {\bibfield  {journal} {\bibinfo
  {journal} {Phys. Rev. B}\ }\textbf {\bibinfo {volume} {88}},\ \bibinfo
  {pages} {064407} (\bibinfo {year} {2013})}\BibitemShut {NoStop}%
\bibitem [{\citenamefont {Carignano}\ \emph {et~al.}(2025)\citenamefont
  {Carignano}, \citenamefont {Lami}, \citenamefont {Nardis},\ and\
  \citenamefont {Tagliacozzo}}]{carignano2025}%
  \BibitemOpen
  \bibfield  {author} {\bibinfo {author} {\bibfnamefont {S.}~\bibnamefont
  {Carignano}}, \bibinfo {author} {\bibfnamefont {G.}~\bibnamefont {Lami}},
  \bibinfo {author} {\bibfnamefont {J.~D.}\ \bibnamefont {Nardis}},\ and\
  \bibinfo {author} {\bibfnamefont {L.}~\bibnamefont {Tagliacozzo}},\ }\href
  {https://arxiv.org/abs/2505.09714} {\bibinfo {title} {Overcoming the
  entanglement barrier with sampled tensor networks}} (\bibinfo {year}
  {2025}),\ \Eprint {https://arxiv.org/abs/2505.09714} {arXiv:2505.09714
  [quant-ph]} \BibitemShut {NoStop}%
\bibitem [{\citenamefont {Chertkov}\ and\ \citenamefont
  {Chernyak}(2006{\natexlab{b}})}]{ChertkovChernyakLoop2}%
  \BibitemOpen
  \bibfield  {author} {\bibinfo {author} {\bibfnamefont {M.}~\bibnamefont
  {Chertkov}}\ and\ \bibinfo {author} {\bibfnamefont {V.~Y.}\ \bibnamefont
  {Chernyak}},\ }\bibfield  {title} {\bibinfo {title} {Loop calculus in
  statistical physics and information science},\ }\href
  {https://journals.aps.org/pre/abstract/10.1103/PhysRevE.73.065102} {\bibfield
   {journal} {\bibinfo  {journal} {Physical Review E—Statistical, Nonlinear,
  and Soft Matter Physics}\ }\textbf {\bibinfo {volume} {73}},\ \bibinfo
  {pages} {065102} (\bibinfo {year} {2006}{\natexlab{b}})}\BibitemShut
  {NoStop}%
\bibitem [{\citenamefont {Koteck{\'{y}}}\ and\ \citenamefont
  {Preiss}(1986)}]{Kotecky1986}%
  \BibitemOpen
  \bibfield  {author} {\bibinfo {author} {\bibfnamefont {R.}~\bibnamefont
  {Koteck{\'{y}}}}\ and\ \bibinfo {author} {\bibfnamefont {D.}~\bibnamefont
  {Preiss}},\ }\bibfield  {title} {\bibinfo {title} {{Cluster expansion for
  abstract polymer models}},\ }\href {https://doi.org/10.1007/BF01211762}
  {\bibfield  {journal} {\bibinfo  {journal} {Communications in Mathematical
  Physics}\ }\textbf {\bibinfo {volume} {103}},\ \bibinfo {pages} {491}
  (\bibinfo {year} {1986})}\BibitemShut {NoStop}%
\bibitem [{\citenamefont {Welling}\ \emph {et~al.}(2012)\citenamefont
  {Welling}, \citenamefont {Gelfand},\ and\ \citenamefont
  {Ihler}}]{Welling2012CCE}%
  \BibitemOpen
  \bibfield  {author} {\bibinfo {author} {\bibfnamefont {M.}~\bibnamefont
  {Welling}}, \bibinfo {author} {\bibfnamefont {A.~E.}\ \bibnamefont
  {Gelfand}},\ and\ \bibinfo {author} {\bibfnamefont {A.}~\bibnamefont
  {Ihler}},\ }\bibfield  {title} {\bibinfo {title} {A cluster-cumulant
  expansion at the fixed points of belief propagation},\ }in\ \href@noop {}
  {\emph {\bibinfo {booktitle} {Proceedings of the Twenty-Eighth Conference on
  Uncertainty in Artificial Intelligence (UAI)}}}\ (\bibinfo {year} {2012})\
  pp.\ \bibinfo {pages} {883--892},\ \Eprint {https://arxiv.org/abs/1210.4916}
  {arXiv:1210.4916} \BibitemShut {NoStop}%
\bibitem [{\citenamefont {Evenbly}\ \emph {et~al.}(2025)\citenamefont
  {Evenbly}, \citenamefont {Gray},\ and\ \citenamefont
  {Chan}}]{Evenbly2025Partitioned}%
  \BibitemOpen
  \bibfield  {author} {\bibinfo {author} {\bibfnamefont {G.}~\bibnamefont
  {Evenbly}}, \bibinfo {author} {\bibfnamefont {J.}~\bibnamefont {Gray}},\ and\
  \bibinfo {author} {\bibfnamefont {G.~K.-L.}\ \bibnamefont {Chan}},\
  }\href@noop {} {\bibinfo {title} {Partitioned expansions for approximate
  tensor network contractions}} (\bibinfo {year} {2025}),\ \Eprint
  {https://arxiv.org/abs/2512.10910} {arXiv:2512.10910} \BibitemShut {NoStop}%
\bibitem [{\citenamefont {Gray}(2018)}]{gray2018quimb}%
  \BibitemOpen
  \bibfield  {author} {\bibinfo {author} {\bibfnamefont {J.}~\bibnamefont
  {Gray}},\ }\bibfield  {title} {\bibinfo {title} {quimb: a python library for
  quantum information and many-body calculations},\ }\href
  {https://doi.org/10.21105/joss.00819} {\bibfield  {journal} {\bibinfo
  {journal} {Journal of Open Source Software}\ }\textbf {\bibinfo {volume}
  {3}},\ \bibinfo {pages} {819} (\bibinfo {year} {2018})}\BibitemShut {NoStop}%
\bibitem [{\citenamefont {Gomez}\ \emph {et~al.}(2007)\citenamefont {Gomez},
  \citenamefont {Mooij},\ and\ \citenamefont
  {Kappen}}]{gomez2007truncatingloopseriesexpansion}%
  \BibitemOpen
  \bibfield  {author} {\bibinfo {author} {\bibfnamefont {V.}~\bibnamefont
  {Gomez}}, \bibinfo {author} {\bibfnamefont {J.~M.}\ \bibnamefont {Mooij}},\
  and\ \bibinfo {author} {\bibfnamefont {H.~J.}\ \bibnamefont {Kappen}},\
  }\href {https://arxiv.org/abs/cs/0612109} {\bibinfo {title} {Truncating the
  loop series expansion for belief propagation}} (\bibinfo {year} {2007}),\
  \Eprint {https://arxiv.org/abs/cs/0612109} {arXiv:cs/0612109 [cs.AI]}
  \BibitemShut {NoStop}%
\bibitem [{\citenamefont {Sudderth}\ \emph {et~al.}(2008)\citenamefont
  {Sudderth}, \citenamefont {Wainwright},\ and\ \citenamefont
  {Willsky}}]{Sudderth2008}%
  \BibitemOpen
  \bibfield  {author} {\bibinfo {author} {\bibfnamefont {E.~B.}\ \bibnamefont
  {Sudderth}}, \bibinfo {author} {\bibfnamefont {M.~J.}\ \bibnamefont
  {Wainwright}},\ and\ \bibinfo {author} {\bibfnamefont {A.~S.}\ \bibnamefont
  {Willsky}},\ }\bibfield  {title} {\bibinfo {title} {{Loop series and Bethe
  variational bounds in attractive graphical models}},\ }\href
  {https://proceedings.neurips.cc/paper_files/paper/2007/file/062ddb6c727310e76b6200b7c71f63b5-Paper.pdf}
  {\bibfield  {journal} {\bibinfo  {journal} {Advances in Neural Information
  Processing Systems 20 - Proceedings of the 2007 Conference}\ ,\ \bibinfo
  {pages} {1}} (\bibinfo {year} {2008})}\BibitemShut {NoStop}%
\bibitem [{\citenamefont {Friedli}\ and\ \citenamefont
  {Velenik}(2017)}]{FriedliVelenik2017}%
  \BibitemOpen
  \bibfield  {author} {\bibinfo {author} {\bibfnamefont {S.}~\bibnamefont
  {Friedli}}\ and\ \bibinfo {author} {\bibfnamefont {Y.}~\bibnamefont
  {Velenik}},\ }\href {https://doi.org/10.1017/9781316882603} {\emph {\bibinfo
  {title} {Statistical Mechanics of Lattice Systems: A Concrete Mathematical
  Introduction}}}\ (\bibinfo  {publisher} {Cambridge University Press},\
  \bibinfo {address} {Cambridge},\ \bibinfo {year} {2017})\BibitemShut
  {NoStop}%
\bibitem [{\citenamefont {Helmuth}\ \emph {et~al.}(2019)\citenamefont
  {Helmuth}, \citenamefont {Perkins},\ and\ \citenamefont
  {Regts}}]{Helmuth_2019}%
  \BibitemOpen
  \bibfield  {author} {\bibinfo {author} {\bibfnamefont {T.}~\bibnamefont
  {Helmuth}}, \bibinfo {author} {\bibfnamefont {W.}~\bibnamefont {Perkins}},\
  and\ \bibinfo {author} {\bibfnamefont {G.}~\bibnamefont {Regts}},\ }\bibfield
   {title} {\bibinfo {title} {Algorithmic pirogov–sinai theory},\ }\href
  {https://doi.org/10.1007/s00440-019-00928-y} {\bibfield  {journal} {\bibinfo
  {journal} {Probability Theory and Related Fields}\ }\textbf {\bibinfo
  {volume} {176}},\ \bibinfo {pages} {851–895} (\bibinfo {year}
  {2019})}\BibitemShut {NoStop}%
\bibitem [{\citenamefont {Borgs}\ \emph {et~al.}(2020)\citenamefont {Borgs},
  \citenamefont {Chayes}, \citenamefont {Helmuth}, \citenamefont {Perkins},\
  and\ \citenamefont {Tetali}}]{Borgs2020}%
  \BibitemOpen
  \bibfield  {author} {\bibinfo {author} {\bibfnamefont {C.}~\bibnamefont
  {Borgs}}, \bibinfo {author} {\bibfnamefont {J.}~\bibnamefont {Chayes}},
  \bibinfo {author} {\bibfnamefont {T.}~\bibnamefont {Helmuth}}, \bibinfo
  {author} {\bibfnamefont {W.}~\bibnamefont {Perkins}},\ and\ \bibinfo {author}
  {\bibfnamefont {P.}~\bibnamefont {Tetali}},\ }\bibfield  {title} {\bibinfo
  {title} {Efficient sampling and counting algorithms for the potts model on
  $\mathbb{Z}^d$ at all temperatures},\ }in\ \href
  {https://doi.org/10.1145/3357713.3384271} {\emph {\bibinfo {booktitle}
  {Proceedings of the 52nd Annual ACM SIGACT Symposium on Theory of
  Computing}}},\ \bibinfo {series and number} {STOC 2020}\ (\bibinfo
  {publisher} {Association for Computing Machinery},\ \bibinfo {address} {New
  York, NY, USA},\ \bibinfo {year} {2020})\ p.\ \bibinfo {pages}
  {738–751}\BibitemShut {NoStop}%
\bibitem [{\citenamefont {Borgs}\ \emph {et~al.}(2022)\citenamefont {Borgs},
  \citenamefont {Chayes}, \citenamefont {Helmuth}, \citenamefont {Perkins},\
  and\ \citenamefont {Tetali}}]{borgs2022}%
  \BibitemOpen
  \bibfield  {author} {\bibinfo {author} {\bibfnamefont {C.}~\bibnamefont
  {Borgs}}, \bibinfo {author} {\bibfnamefont {J.}~\bibnamefont {Chayes}},
  \bibinfo {author} {\bibfnamefont {T.}~\bibnamefont {Helmuth}}, \bibinfo
  {author} {\bibfnamefont {W.}~\bibnamefont {Perkins}},\ and\ \bibinfo {author}
  {\bibfnamefont {P.}~\bibnamefont {Tetali}},\ }\href
  {https://arxiv.org/abs/1909.09298} {\bibinfo {title} {Efficient sampling and
  counting algorithms for the potts model on $\mathbb z^d$ at all
  temperatures}} (\bibinfo {year} {2022}),\ \Eprint
  {https://arxiv.org/abs/1909.09298} {arXiv:1909.09298 [math.PR]} \BibitemShut
  {NoStop}%
\bibitem [{\citenamefont {Mann}\ and\ \citenamefont {Minko}(2024)}]{Mann2024}%
  \BibitemOpen
  \bibfield  {author} {\bibinfo {author} {\bibfnamefont {R.~L.}\ \bibnamefont
  {Mann}}\ and\ \bibinfo {author} {\bibfnamefont {R.~M.}\ \bibnamefont
  {Minko}},\ }\bibfield  {title} {\bibinfo {title} {Algorithmic cluster
  expansions for quantum problems},\ }\href
  {https://doi.org/10.1103/PRXQuantum.5.010305} {\bibfield  {journal} {\bibinfo
   {journal} {PRX Quantum}\ }\textbf {\bibinfo {volume} {5}},\ \bibinfo {pages}
  {010305} (\bibinfo {year} {2024})}\BibitemShut {NoStop}%
\bibitem [{\citenamefont {Wild}\ and\ \citenamefont
  {Alhambra}(2023)}]{Wild2023}%
  \BibitemOpen
  \bibfield  {author} {\bibinfo {author} {\bibfnamefont {D.~S.}\ \bibnamefont
  {Wild}}\ and\ \bibinfo {author} {\bibfnamefont {A.~M.}\ \bibnamefont
  {Alhambra}},\ }\bibfield  {title} {\bibinfo {title} {Classical simulation of
  short-time quantum dynamics},\ }\href
  {https://doi.org/10.1103/PRXQuantum.4.020340} {\bibfield  {journal} {\bibinfo
   {journal} {PRX Quantum}\ }\textbf {\bibinfo {volume} {4}},\ \bibinfo {pages}
  {020340} (\bibinfo {year} {2023})}\BibitemShut {NoStop}%
\bibitem [{Note1()}]{Note1}%
  \BibitemOpen
  \bibinfo {note} {Technically, to show this we need to account for \protect
  \emph {strings} that can terminate on the observable insertion and may not
  vanish, and establish their decay as well. Usually, the decay of loops and
  the decay of these strings go hand in hand; see~\cite {Midha_Sommers_BP} for
  details.}\BibitemShut {Stop}%
\bibitem [{\citenamefont {Kliesch}\ \emph {et~al.}(2014)\citenamefont
  {Kliesch}, \citenamefont {Gogolin}, \citenamefont {Kastoryano}, \citenamefont
  {Riera},\ and\ \citenamefont {Eisert}}]{Kliesch2014}%
  \BibitemOpen
  \bibfield  {author} {\bibinfo {author} {\bibfnamefont {M.}~\bibnamefont
  {Kliesch}}, \bibinfo {author} {\bibfnamefont {C.}~\bibnamefont {Gogolin}},
  \bibinfo {author} {\bibfnamefont {M.~J.}\ \bibnamefont {Kastoryano}},
  \bibinfo {author} {\bibfnamefont {A.}~\bibnamefont {Riera}},\ and\ \bibinfo
  {author} {\bibfnamefont {J.}~\bibnamefont {Eisert}},\ }\bibfield  {title}
  {\bibinfo {title} {Locality of temperature},\ }\href
  {https://doi.org/10.1103/PhysRevX.4.031019} {\bibfield  {journal} {\bibinfo
  {journal} {Phys. Rev. X}\ }\textbf {\bibinfo {volume} {4}},\ \bibinfo {pages}
  {031019} (\bibinfo {year} {2014})}\BibitemShut {NoStop}%
\bibitem [{\citenamefont {Harley}\ \emph {et~al.}(2025)\citenamefont {Harley},
  \citenamefont {Witteveen},\ and\ \citenamefont
  {Malz}}]{harley2025computationalcomplexityinjectiveprojected}%
  \BibitemOpen
  \bibfield  {author} {\bibinfo {author} {\bibfnamefont {D.}~\bibnamefont
  {Harley}}, \bibinfo {author} {\bibfnamefont {F.}~\bibnamefont {Witteveen}},\
  and\ \bibinfo {author} {\bibfnamefont {D.}~\bibnamefont {Malz}},\ }\href
  {https://arxiv.org/abs/2509.19963} {\bibinfo {title} {Computational
  complexity of injective projected entangled pair states}} (\bibinfo {year}
  {2025}),\ \Eprint {https://arxiv.org/abs/2509.19963} {arXiv:2509.19963
  [quant-ph]} \BibitemShut {NoStop}%
\bibitem [{\citenamefont {P\'erez-Garc\'{\i}a}\ \emph
  {et~al.}(2008)\citenamefont {P\'erez-Garc\'{\i}a}, \citenamefont
  {Verstraete}, \citenamefont {Cirac},\ and\ \citenamefont
  {Wolf}}]{PerezGarcia2008}%
  \BibitemOpen
  \bibfield  {author} {\bibinfo {author} {\bibfnamefont {D.}~\bibnamefont
  {P\'erez-Garc\'{\i}a}}, \bibinfo {author} {\bibfnamefont {F.}~\bibnamefont
  {Verstraete}}, \bibinfo {author} {\bibfnamefont {J.~I.}\ \bibnamefont
  {Cirac}},\ and\ \bibinfo {author} {\bibfnamefont {M.~M.}\ \bibnamefont
  {Wolf}},\ }\bibfield  {title} {\bibinfo {title} {{PEPS} as unique ground
  states of local {H}amiltonians},\ }\href@noop {} {\bibfield  {journal}
  {\bibinfo  {journal} {Quantum Inf. Comput.}\ }\textbf {\bibinfo {volume}
  {8}},\ \bibinfo {pages} {650} (\bibinfo {year} {2008})},\ \Eprint
  {https://arxiv.org/abs/0707.2260} {arXiv:0707.2260} \BibitemShut {NoStop}%
\bibitem [{\citenamefont {Schuch}\ \emph {et~al.}(2011)\citenamefont {Schuch},
  \citenamefont {P\'erez-Garc\'{\i}a},\ and\ \citenamefont
  {Cirac}}]{schuch2011classifying}%
  \BibitemOpen
  \bibfield  {author} {\bibinfo {author} {\bibfnamefont {N.}~\bibnamefont
  {Schuch}}, \bibinfo {author} {\bibfnamefont {D.}~\bibnamefont
  {P\'erez-Garc\'{\i}a}},\ and\ \bibinfo {author} {\bibfnamefont
  {I.}~\bibnamefont {Cirac}},\ }\bibfield  {title} {\bibinfo {title}
  {Classifying quantum phases using matrix product states and projected
  entangled pair states},\ }\href {https://doi.org/10.1103/PhysRevB.84.165139}
  {\bibfield  {journal} {\bibinfo  {journal} {Phys. Rev. B}\ }\textbf {\bibinfo
  {volume} {84}},\ \bibinfo {pages} {165139} (\bibinfo {year}
  {2011})}\BibitemShut {NoStop}%
\bibitem [{\citenamefont {Tatikonda}\ and\ \citenamefont
  {Jordan}(2002)}]{Tatikonda2002}%
  \BibitemOpen
  \bibfield  {author} {\bibinfo {author} {\bibfnamefont {S.~C.}\ \bibnamefont
  {Tatikonda}}\ and\ \bibinfo {author} {\bibfnamefont {M.~I.}\ \bibnamefont
  {Jordan}},\ }\bibfield  {title} {\bibinfo {title} {{Loopy belief propagation
  and Gibbs measures}},\ }\href {https://arxiv.org/abs/1301.0605} {\bibfield
  {journal} {\bibinfo  {journal} {Proceedings of the 18th Conference on
  Uncertainty in Artificial Intelligence (UAI 2002)}\ ,\ \bibinfo {pages}
  {493}} (\bibinfo {year} {2002})}\BibitemShut {NoStop}%
\bibitem [{\citenamefont {Heskes}(2004)}]{heskes2004uniqueness}%
  \BibitemOpen
  \bibfield  {author} {\bibinfo {author} {\bibfnamefont {T.}~\bibnamefont
  {Heskes}},\ }\bibfield  {title} {\bibinfo {title} {On the uniqueness of loopy
  belief propagation fixed points},\ }\href
  {https://ieeexplore.ieee.org/document/6788554/} {\bibfield  {journal}
  {\bibinfo  {journal} {Neural Computation}\ }\textbf {\bibinfo {volume}
  {16}},\ \bibinfo {pages} {2379} (\bibinfo {year} {2004})}\BibitemShut
  {NoStop}%
\bibitem [{\citenamefont {Mooij}\ and\ \citenamefont
  {Kappen}(2005)}]{Mooij2005}%
  \BibitemOpen
  \bibfield  {author} {\bibinfo {author} {\bibfnamefont {J.~M.}\ \bibnamefont
  {Mooij}}\ and\ \bibinfo {author} {\bibfnamefont {H.~J.}\ \bibnamefont
  {Kappen}},\ }\bibfield  {title} {\bibinfo {title} {{Sufficient conditions for
  convergence of Loopy Belief Propagation}},\ }\href
  {https://arxiv.org/abs/1207.1405} {\bibfield  {journal} {\bibinfo  {journal}
  {Proceedings of the 21st Conference on Uncertainty in Artificial
  Intelligence, UAI 2005}\ ,\ \bibinfo {pages} {396}} (\bibinfo {year}
  {2005})}\BibitemShut {NoStop}%
\bibitem [{\citenamefont {Anshu}\ \emph {et~al.}(2024)\citenamefont {Anshu},
  \citenamefont {Breuckmann},\ and\ \citenamefont {Nguyen}}]{Anshu_2024}%
  \BibitemOpen
  \bibfield  {author} {\bibinfo {author} {\bibfnamefont {A.}~\bibnamefont
  {Anshu}}, \bibinfo {author} {\bibfnamefont {N.~P.}\ \bibnamefont
  {Breuckmann}},\ and\ \bibinfo {author} {\bibfnamefont {Q.~T.}\ \bibnamefont
  {Nguyen}},\ }\bibfield  {title} {\bibinfo {title} {Circuit-to-hamiltonian
  from tensor networks and fault tolerance},\ }in\ \href
  {https://doi.org/10.1145/3618260.3649690} {\emph {\bibinfo {booktitle}
  {Proceedings of the 56th Annual ACM Symposium on Theory of Computing}}},\
  \bibinfo {series and number} {STOC ’24}\ (\bibinfo  {publisher} {ACM},\
  \bibinfo {year} {2024})\ p.\ \bibinfo {pages} {585–595}\BibitemShut
  {NoStop}%
\bibitem [{\citenamefont {Harrow}\ \emph {et~al.}(2020)\citenamefont {Harrow},
  \citenamefont {Mehraban},\ and\ \citenamefont {Soleimanifar}}]{Harrow2020}%
  \BibitemOpen
  \bibfield  {author} {\bibinfo {author} {\bibfnamefont {A.~W.}\ \bibnamefont
  {Harrow}}, \bibinfo {author} {\bibfnamefont {S.}~\bibnamefont {Mehraban}},\
  and\ \bibinfo {author} {\bibfnamefont {M.}~\bibnamefont {Soleimanifar}},\
  }\bibfield  {title} {\bibinfo {title} {Classical algorithms, correlation
  decay, and complex zeros of partition functions of quantum many-body
  systems},\ }in\ \href {https://doi.org/10.1145/3357713.3384322} {\emph
  {\bibinfo {booktitle} {Proceedings of the 52nd Annual ACM SIGACT Symposium on
  Theory of Computing (STOC '20)}}}\ (\bibinfo  {publisher} {ACM},\ \bibinfo
  {address} {New York, NY, USA},\ \bibinfo {year} {2020})\ pp.\ \bibinfo
  {pages} {378--386}\BibitemShut {NoStop}%
\bibitem [{\citenamefont {Mortier}\ \emph {et~al.}(2025)\citenamefont
  {Mortier}, \citenamefont {Devos}, \citenamefont {Burgelman}, \citenamefont
  {Vanhecke}, \citenamefont {Bultinck}, \citenamefont {Verstraete},
  \citenamefont {Haegeman},\ and\ \citenamefont
  {Vanderstraeten}}]{Mortier2025Fermionic}%
  \BibitemOpen
  \bibfield  {author} {\bibinfo {author} {\bibfnamefont {Q.}~\bibnamefont
  {Mortier}}, \bibinfo {author} {\bibfnamefont {L.}~\bibnamefont {Devos}},
  \bibinfo {author} {\bibfnamefont {L.}~\bibnamefont {Burgelman}}, \bibinfo
  {author} {\bibfnamefont {B.}~\bibnamefont {Vanhecke}}, \bibinfo {author}
  {\bibfnamefont {N.}~\bibnamefont {Bultinck}}, \bibinfo {author}
  {\bibfnamefont {F.}~\bibnamefont {Verstraete}}, \bibinfo {author}
  {\bibfnamefont {J.}~\bibnamefont {Haegeman}},\ and\ \bibinfo {author}
  {\bibfnamefont {L.}~\bibnamefont {Vanderstraeten}},\ }\bibfield  {title}
  {\bibinfo {title} {Fermionic tensor network methods},\ }\href
  {https://doi.org/10.21468/SciPostPhys.18.1.012} {\bibfield  {journal}
  {\bibinfo  {journal} {SciPost Phys.}\ }\textbf {\bibinfo {volume} {18}},\
  \bibinfo {pages} {012} (\bibinfo {year} {2025})}\BibitemShut {NoStop}%
\bibitem [{\citenamefont {Gao}\ \emph {et~al.}(2025)\citenamefont {Gao},
  \citenamefont {Zhai}, \citenamefont {Gray}, \citenamefont {Peng},
  \citenamefont {Park}, \citenamefont {Liu}, \citenamefont {Kj{\o{}}nstad},\
  and\ \citenamefont {Chan}}]{Gao2025Fermionic}%
  \BibitemOpen
  \bibfield  {author} {\bibinfo {author} {\bibfnamefont {Y.}~\bibnamefont
  {Gao}}, \bibinfo {author} {\bibfnamefont {H.}~\bibnamefont {Zhai}}, \bibinfo
  {author} {\bibfnamefont {J.}~\bibnamefont {Gray}}, \bibinfo {author}
  {\bibfnamefont {R.}~\bibnamefont {Peng}}, \bibinfo {author} {\bibfnamefont
  {G.}~\bibnamefont {Park}}, \bibinfo {author} {\bibfnamefont {W.-Y.}\
  \bibnamefont {Liu}}, \bibinfo {author} {\bibfnamefont {E.~F.}\ \bibnamefont
  {Kj{\o{}}nstad}},\ and\ \bibinfo {author} {\bibfnamefont {G.~K.-L.}\
  \bibnamefont {Chan}},\ }\bibfield  {title} {\bibinfo {title} {Fermionic
  tensor network contraction for arbitrary geometries},\ }\href
  {https://doi.org/10.1103/PhysRevResearch.7.023193} {\bibfield  {journal}
  {\bibinfo  {journal} {Phys. Rev. Res.}\ }\textbf {\bibinfo {volume} {7}},\
  \bibinfo {pages} {023193} (\bibinfo {year} {2025})}\BibitemShut {NoStop}%
\bibitem [{ITe()}]{ITensorNetworks}%
  \BibitemOpen
  \href@noop {} {\bibinfo {title} {{ITensorNetworks.jl}}},\ \bibinfo
  {howpublished} {\url{https://github.com/ITensor/ITensorNetworks.jl}},\
  \bibinfo {note} {julia package}\BibitemShut {NoStop}%
\bibitem [{TNQ()}]{TNQS}%
  \BibitemOpen
  \href@noop {} {\bibinfo {title} {{TensorNetworkQuantumSimulator.jl}}},\
  \bibinfo {howpublished}
  {\url{https://github.com/JoeyT1994/TensorNetworkQuantumSimulator.jl}},\
  \bibinfo {note} {julia package}\BibitemShut {NoStop}%
\bibitem [{\citenamefont {Fishman}\ \emph {et~al.}(2022)\citenamefont
  {Fishman}, \citenamefont {White},\ and\ \citenamefont
  {Stoudenmire}}]{Fishman2022ITensor}%
  \BibitemOpen
  \bibfield  {author} {\bibinfo {author} {\bibfnamefont {M.}~\bibnamefont
  {Fishman}}, \bibinfo {author} {\bibfnamefont {S.~R.}\ \bibnamefont {White}},\
  and\ \bibinfo {author} {\bibfnamefont {E.~M.}\ \bibnamefont {Stoudenmire}},\
  }\bibfield  {title} {\bibinfo {title} {The {ITensor} software library for
  tensor network calculations},\ }\href
  {https://doi.org/10.21468/SciPostPhysCodeb.4} {\bibfield  {journal} {\bibinfo
   {journal} {SciPost Physics Codebases}\ ,\ \bibinfo {pages} {4}} (\bibinfo
  {year} {2022})}\BibitemShut {NoStop}%
\bibitem [{\citenamefont {Brehmer}\ \emph {et~al.}(2026)\citenamefont
  {Brehmer}, \citenamefont {Burgelman}, \citenamefont {Yue}, \citenamefont
  {Fedorovich}, \citenamefont {Haegeman},\ and\ \citenamefont
  {Devos}}]{Brehmer2026PEPSKit}%
  \BibitemOpen
  \bibfield  {author} {\bibinfo {author} {\bibfnamefont {P.}~\bibnamefont
  {Brehmer}}, \bibinfo {author} {\bibfnamefont {L.}~\bibnamefont {Burgelman}},
  \bibinfo {author} {\bibfnamefont {Z.-Y.}\ \bibnamefont {Yue}}, \bibinfo
  {author} {\bibfnamefont {G.}~\bibnamefont {Fedorovich}}, \bibinfo {author}
  {\bibfnamefont {J.}~\bibnamefont {Haegeman}},\ and\ \bibinfo {author}
  {\bibfnamefont {L.}~\bibnamefont {Devos}},\ }\href
  {https://doi.org/10.48550/arXiv.2605.19960} {\bibinfo {title} {{PEPSKit.jl}:
  A {J}ulia package for projected entangled-pair state simulations}} (\bibinfo
  {year} {2026}),\ \Eprint {https://arxiv.org/abs/2605.19960} {arXiv:2605.19960
  [cond-mat.str-el]} \BibitemShut {NoStop}%
\bibitem [{\citenamefont {Bradbury}\ \emph {et~al.}(2018)\citenamefont
  {Bradbury}, \citenamefont {Frostig}, \citenamefont {Hawkins}, \citenamefont
  {Johnson}, \citenamefont {Katariya}, \citenamefont {Leary}, \citenamefont
  {Maclaurin}, \citenamefont {Necula}, \citenamefont {Paszke}, \citenamefont
  {Vander{P}las}, \citenamefont {Wanderman-{M}ilne},\ and\ \citenamefont
  {Zhang}}]{jax2018github}%
  \BibitemOpen
  \bibfield  {author} {\bibinfo {author} {\bibfnamefont {J.}~\bibnamefont
  {Bradbury}}, \bibinfo {author} {\bibfnamefont {R.}~\bibnamefont {Frostig}},
  \bibinfo {author} {\bibfnamefont {P.}~\bibnamefont {Hawkins}}, \bibinfo
  {author} {\bibfnamefont {M.~J.}\ \bibnamefont {Johnson}}, \bibinfo {author}
  {\bibfnamefont {Y.}~\bibnamefont {Katariya}}, \bibinfo {author}
  {\bibfnamefont {C.}~\bibnamefont {Leary}}, \bibinfo {author} {\bibfnamefont
  {D.}~\bibnamefont {Maclaurin}}, \bibinfo {author} {\bibfnamefont
  {G.}~\bibnamefont {Necula}}, \bibinfo {author} {\bibfnamefont
  {A.}~\bibnamefont {Paszke}}, \bibinfo {author} {\bibfnamefont
  {J.}~\bibnamefont {Vander{P}las}}, \bibinfo {author} {\bibfnamefont
  {S.}~\bibnamefont {Wanderman-{M}ilne}},\ and\ \bibinfo {author}
  {\bibfnamefont {Q.}~\bibnamefont {Zhang}},\ }\href
  {http://github.com/jax-ml/jax} {\bibinfo {title} {{JAX}: composable
  transformations of {P}ython+{N}um{P}y programs}} (\bibinfo {year}
  {2018})\BibitemShut {NoStop}%
\bibitem [{\citenamefont {King}\ \emph {et~al.}(2025)\citenamefont {King} \emph
  {et~al.}}]{King2025}%
  \BibitemOpen
  \bibfield  {author} {\bibinfo {author} {\bibfnamefont {A.~D.}\ \bibnamefont
  {King}} \emph {et~al.},\ }\bibfield  {title} {\bibinfo {title}
  {Beyond-classical computation in quantum simulation},\ }\href
  {https://doi.org/10.1126/science.ado6285} {\bibfield  {journal} {\bibinfo
  {journal} {Science}\ }\textbf {\bibinfo {volume} {388}},\ \bibinfo {pages}
  {199} (\bibinfo {year} {2025})}\BibitemShut {NoStop}%
\bibitem [{\citenamefont {Kim}\ \emph {et~al.}(2023)\citenamefont {Kim},
  \citenamefont {Eddins} \emph {et~al.}}]{Kim2023}%
  \BibitemOpen
  \bibfield  {author} {\bibinfo {author} {\bibfnamefont {Y.}~\bibnamefont
  {Kim}}, \bibinfo {author} {\bibfnamefont {A.}~\bibnamefont {Eddins}}, \emph
  {et~al.},\ }\bibfield  {title} {\bibinfo {title} {Evidence for the utility of
  quantum computing before fault tolerance},\ }\href
  {https://doi.org/10.1038/s41586-023-06096-3} {\bibfield  {journal} {\bibinfo
  {journal} {Nature}\ }\textbf {\bibinfo {volume} {618}},\ \bibinfo {pages}
  {500} (\bibinfo {year} {2023})}\BibitemShut {NoStop}%
\bibitem [{\citenamefont {Lerose}\ \emph {et~al.}(2021)\citenamefont {Lerose},
  \citenamefont {Sonner},\ and\ \citenamefont {Abanin}}]{Lerose2021Influence}%
  \BibitemOpen
  \bibfield  {author} {\bibinfo {author} {\bibfnamefont {A.}~\bibnamefont
  {Lerose}}, \bibinfo {author} {\bibfnamefont {M.}~\bibnamefont {Sonner}},\
  and\ \bibinfo {author} {\bibfnamefont {D.~A.}\ \bibnamefont {Abanin}},\
  }\bibfield  {title} {\bibinfo {title} {Influence matrix approach to many-body
  {Floquet} dynamics},\ }\href {https://doi.org/10.1103/PhysRevX.11.021040}
  {\bibfield  {journal} {\bibinfo  {journal} {Phys. Rev. X}\ }\textbf {\bibinfo
  {volume} {11}},\ \bibinfo {pages} {021040} (\bibinfo {year}
  {2021})}\BibitemShut {NoStop}%
\bibitem [{\citenamefont {Ye}\ and\ \citenamefont {Chan}(2021)}]{Ye2021IF}%
  \BibitemOpen
  \bibfield  {author} {\bibinfo {author} {\bibfnamefont {E.}~\bibnamefont
  {Ye}}\ and\ \bibinfo {author} {\bibfnamefont {G.~K.-L.}\ \bibnamefont
  {Chan}},\ }\bibfield  {title} {\bibinfo {title} {Constructing tensor network
  influence functionals for general quantum dynamics},\ }\href
  {https://doi.org/10.1063/5.0047260} {\bibfield  {journal} {\bibinfo
  {journal} {The Journal of Chemical Physics}\ }\textbf {\bibinfo {volume}
  {155}},\ \bibinfo {pages} {044104} (\bibinfo {year} {2021})}\BibitemShut
  {NoStop}%
\bibitem [{\citenamefont {Luchnikov}\ \emph {et~al.}(2024)\citenamefont
  {Luchnikov}, \citenamefont {Tiunov}, \citenamefont {Haug},\ and\
  \citenamefont {Aolita}}]{Luchnikov2024}%
  \BibitemOpen
  \bibfield  {author} {\bibinfo {author} {\bibfnamefont {I.~A.}\ \bibnamefont
  {Luchnikov}}, \bibinfo {author} {\bibfnamefont {E.~S.}\ \bibnamefont
  {Tiunov}}, \bibinfo {author} {\bibfnamefont {T.}~\bibnamefont {Haug}},\ and\
  \bibinfo {author} {\bibfnamefont {L.}~\bibnamefont {Aolita}},\ }\href@noop {}
  {\bibinfo {title} {Large-scale quantum annealing simulation with tensor
  networks and belief propagation}} (\bibinfo {year} {2024}),\ \Eprint
  {https://arxiv.org/abs/2409.12240} {arXiv:2409.12240} \BibitemShut {NoStop}%
\bibitem [{\citenamefont {Robledo-Moreno}\ \emph {et~al.}(2025)\citenamefont
  {Robledo-Moreno}, \citenamefont {Motta}, \citenamefont {Haas}, \citenamefont
  {Javadi-Abhari}, \citenamefont {Jurcevic}, \citenamefont {Kirby},
  \citenamefont {Martiel}, \citenamefont {Sharma}, \citenamefont {Sharma},
  \citenamefont {Shirakawa}, \citenamefont {Sitdikov}, \citenamefont {Sun},
  \citenamefont {Sung}, \citenamefont {Takita}, \citenamefont {Tran},
  \citenamefont {Yunoki},\ and\ \citenamefont {Mezzacapo}}]{RobledoMoreno2025}%
  \BibitemOpen
  \bibfield  {author} {\bibinfo {author} {\bibfnamefont {J.}~\bibnamefont
  {Robledo-Moreno}}, \bibinfo {author} {\bibfnamefont {M.}~\bibnamefont
  {Motta}}, \bibinfo {author} {\bibfnamefont {H.}~\bibnamefont {Haas}},
  \bibinfo {author} {\bibfnamefont {A.}~\bibnamefont {Javadi-Abhari}}, \bibinfo
  {author} {\bibfnamefont {P.}~\bibnamefont {Jurcevic}}, \bibinfo {author}
  {\bibfnamefont {W.}~\bibnamefont {Kirby}}, \bibinfo {author} {\bibfnamefont
  {S.}~\bibnamefont {Martiel}}, \bibinfo {author} {\bibfnamefont
  {K.}~\bibnamefont {Sharma}}, \bibinfo {author} {\bibfnamefont
  {S.}~\bibnamefont {Sharma}}, \bibinfo {author} {\bibfnamefont
  {T.}~\bibnamefont {Shirakawa}}, \bibinfo {author} {\bibfnamefont
  {I.}~\bibnamefont {Sitdikov}}, \bibinfo {author} {\bibfnamefont {R.-Y.}\
  \bibnamefont {Sun}}, \bibinfo {author} {\bibfnamefont {K.~J.}\ \bibnamefont
  {Sung}}, \bibinfo {author} {\bibfnamefont {M.}~\bibnamefont {Takita}},
  \bibinfo {author} {\bibfnamefont {M.~C.}\ \bibnamefont {Tran}}, \bibinfo
  {author} {\bibfnamefont {S.}~\bibnamefont {Yunoki}},\ and\ \bibinfo {author}
  {\bibfnamefont {A.}~\bibnamefont {Mezzacapo}},\ }\bibfield  {title} {\bibinfo
  {title} {Chemistry beyond the scale of exact diagonalization on a
  quantum-centric supercomputer},\ }\href
  {https://doi.org/10.1126/sciadv.adu9991} {\bibfield  {journal} {\bibinfo
  {journal} {Sci. Adv.}\ }\textbf {\bibinfo {volume} {11}},\ \bibinfo {pages}
  {eadu9991} (\bibinfo {year} {2025})}\BibitemShut {NoStop}%
\bibitem [{\citenamefont {Rudolph}\ and\ \citenamefont
  {Tindall}(2026)}]{Rudolph2026Sampling}%
  \BibitemOpen
  \bibfield  {author} {\bibinfo {author} {\bibfnamefont {M.~S.}\ \bibnamefont
  {Rudolph}}\ and\ \bibinfo {author} {\bibfnamefont {J.}~\bibnamefont
  {Tindall}},\ }\bibfield  {title} {\bibinfo {title} {Simulating and sampling
  from quantum circuits with {2D} tensor networks},\ }\bibfield  {journal}
  {\bibinfo  {journal} {npj Quantum Inf.}\ }\href
  {https://doi.org/10.1038/s41534-026-01372-2} {10.1038/s41534-026-01372-2}
  (\bibinfo {year} {2026}),\ \Eprint {https://arxiv.org/abs/2507.11424}
  {arXiv:2507.11424 [quant-ph]} \BibitemShut {NoStop}%
\bibitem [{\citenamefont {Gharibyan}\ \emph {et~al.}(2025)\citenamefont
  {Gharibyan}, \citenamefont {Mullath}, \citenamefont {Sherman}, \citenamefont
  {Su}, \citenamefont {Tepanyan},\ and\ \citenamefont {Zhang}}]{Gharibyan2025}%
  \BibitemOpen
  \bibfield  {author} {\bibinfo {author} {\bibfnamefont {H.}~\bibnamefont
  {Gharibyan}}, \bibinfo {author} {\bibfnamefont {M.~Z.}\ \bibnamefont
  {Mullath}}, \bibinfo {author} {\bibfnamefont {N.~E.}\ \bibnamefont
  {Sherman}}, \bibinfo {author} {\bibfnamefont {V.~P.}\ \bibnamefont {Su}},
  \bibinfo {author} {\bibfnamefont {H.}~\bibnamefont {Tepanyan}},\ and\
  \bibinfo {author} {\bibfnamefont {Y.}~\bibnamefont {Zhang}},\ }\href@noop {}
  {\bibinfo {title} {Heuristic quantum advantage with peaked circuits}}
  (\bibinfo {year} {2025}),\ \Eprint {https://arxiv.org/abs/2510.25838}
  {arXiv:2510.25838} \BibitemShut {NoStop}%
\bibitem [{\citenamefont {Kshetrimayum}\ \emph {et~al.}(2026)\citenamefont
  {Kshetrimayum}, \citenamefont {Jahromi}, \citenamefont {Singh},\ and\
  \citenamefont {Or{\'u}s}}]{Kshetrimayum2026}%
  \BibitemOpen
  \bibfield  {author} {\bibinfo {author} {\bibfnamefont {A.}~\bibnamefont
  {Kshetrimayum}}, \bibinfo {author} {\bibfnamefont {S.~S.}\ \bibnamefont
  {Jahromi}}, \bibinfo {author} {\bibfnamefont {S.}~\bibnamefont {Singh}},\
  and\ \bibinfo {author} {\bibfnamefont {R.}~\bibnamefont {Or{\'u}s}},\
  }\href@noop {} {\bibinfo {title} {Quantum advantage: a tensor network
  perspective}} (\bibinfo {year} {2026}),\ \Eprint
  {https://arxiv.org/abs/2603.18825} {arXiv:2603.18825 [quant-ph]} \BibitemShut
  {NoStop}%
\bibitem [{\citenamefont {Barron}\ \emph {et~al.}(2026)\citenamefont {Barron},
  \citenamefont {Mitchell}, \citenamefont {Tripathi}, \citenamefont {Grieco},
  \citenamefont {Rosen}, \citenamefont {Pietracaprina}, \citenamefont
  {Materia}, \citenamefont {Seif}, \citenamefont {Wanisch}, \citenamefont
  {Panad{\'e}s-Barrueta}, \citenamefont {van~den Berg}, \citenamefont {Chung},
  \citenamefont {Eddins}, \citenamefont {Ferracin}, \citenamefont
  {Garc{\'i}a-P{\'e}rez}, \citenamefont {Goold}, \citenamefont {Govia},
  \citenamefont {Haas}, \citenamefont {Hincks}, \citenamefont {Hoke},
  \citenamefont {Holmes}, \citenamefont {Lee}, \citenamefont {Kim},
  \citenamefont {Majumder}, \citenamefont {Maniscalco}, \citenamefont
  {Montangero}, \citenamefont {Puzzuoli}, \citenamefont {Prosen}, \citenamefont
  {Raftery}, \citenamefont {Rivera~Cardoso}, \citenamefont {Rossmannek},
  \citenamefont {Rudolph}, \citenamefont {Saxberg}, \citenamefont {Shirizly},
  \citenamefont {Siva}, \citenamefont {Skanes-Norman}, \citenamefont {Siloi},
  \citenamefont {Smith}, \citenamefont {Sokolov}, \citenamefont {Takita},
  \citenamefont {Teng}, \citenamefont {Tan}, \citenamefont {Tindall},
  \citenamefont {Zimbor{\'a}s}, \citenamefont {Rossi}, \citenamefont {Tran},
  \citenamefont {Filippov},\ and\ \citenamefont {Kandala}}]{Barron2026}%
  \BibitemOpen
  \bibfield  {author} {\bibinfo {author} {\bibfnamefont {S.~V.}\ \bibnamefont
  {Barron}}, \bibinfo {author} {\bibfnamefont {B.}~\bibnamefont {Mitchell}},
  \bibinfo {author} {\bibfnamefont {V.}~\bibnamefont {Tripathi}}, \bibinfo
  {author} {\bibfnamefont {F.}~\bibnamefont {Grieco}}, \bibinfo {author}
  {\bibfnamefont {I.}~\bibnamefont {Rosen}}, \bibinfo {author} {\bibfnamefont
  {F.}~\bibnamefont {Pietracaprina}}, \bibinfo {author} {\bibfnamefont
  {D.}~\bibnamefont {Materia}}, \bibinfo {author} {\bibfnamefont
  {A.}~\bibnamefont {Seif}}, \bibinfo {author} {\bibfnamefont {D.}~\bibnamefont
  {Wanisch}}, \bibinfo {author} {\bibfnamefont {R.~L.}\ \bibnamefont
  {Panad{\'e}s-Barrueta}}, \bibinfo {author} {\bibfnamefont {E.}~\bibnamefont
  {van~den Berg}}, \bibinfo {author} {\bibfnamefont {J.-U.}\ \bibnamefont
  {Chung}}, \bibinfo {author} {\bibfnamefont {A.}~\bibnamefont {Eddins}},
  \bibinfo {author} {\bibfnamefont {S.}~\bibnamefont {Ferracin}}, \bibinfo
  {author} {\bibfnamefont {G.}~\bibnamefont {Garc{\'i}a-P{\'e}rez}}, \bibinfo
  {author} {\bibfnamefont {J.}~\bibnamefont {Goold}}, \bibinfo {author}
  {\bibfnamefont {L.~C.~G.}\ \bibnamefont {Govia}}, \bibinfo {author}
  {\bibfnamefont {H.}~\bibnamefont {Haas}}, \bibinfo {author} {\bibfnamefont
  {I.}~\bibnamefont {Hincks}}, \bibinfo {author} {\bibfnamefont {J.~C.}\
  \bibnamefont {Hoke}}, \bibinfo {author} {\bibfnamefont {Z.}~\bibnamefont
  {Holmes}}, \bibinfo {author} {\bibfnamefont {S.-u.}\ \bibnamefont {Lee}},
  \bibinfo {author} {\bibfnamefont {Y.}~\bibnamefont {Kim}}, \bibinfo {author}
  {\bibfnamefont {S.}~\bibnamefont {Majumder}}, \bibinfo {author}
  {\bibfnamefont {S.}~\bibnamefont {Maniscalco}}, \bibinfo {author}
  {\bibfnamefont {S.}~\bibnamefont {Montangero}}, \bibinfo {author}
  {\bibfnamefont {D.}~\bibnamefont {Puzzuoli}}, \bibinfo {author}
  {\bibfnamefont {T.}~\bibnamefont {Prosen}}, \bibinfo {author} {\bibfnamefont
  {J.}~\bibnamefont {Raftery}}, \bibinfo {author} {\bibfnamefont
  {R.}~\bibnamefont {Rivera~Cardoso}}, \bibinfo {author} {\bibfnamefont
  {M.}~\bibnamefont {Rossmannek}}, \bibinfo {author} {\bibfnamefont
  {M.}~\bibnamefont {Rudolph}}, \bibinfo {author} {\bibfnamefont
  {B.}~\bibnamefont {Saxberg}}, \bibinfo {author} {\bibfnamefont
  {L.}~\bibnamefont {Shirizly}}, \bibinfo {author} {\bibfnamefont
  {K.}~\bibnamefont {Siva}}, \bibinfo {author} {\bibfnamefont {J.}~\bibnamefont
  {Skanes-Norman}}, \bibinfo {author} {\bibfnamefont {I.}~\bibnamefont
  {Siloi}}, \bibinfo {author} {\bibfnamefont {K.~C.}\ \bibnamefont {Smith}},
  \bibinfo {author} {\bibfnamefont {B.}~\bibnamefont {Sokolov}}, \bibinfo
  {author} {\bibfnamefont {M.}~\bibnamefont {Takita}}, \bibinfo {author}
  {\bibfnamefont {Y.}~\bibnamefont {Teng}}, \bibinfo {author} {\bibfnamefont
  {M.~T.}\ \bibnamefont {Tan}}, \bibinfo {author} {\bibfnamefont
  {J.}~\bibnamefont {Tindall}}, \bibinfo {author} {\bibfnamefont
  {Z.}~\bibnamefont {Zimbor{\'a}s}}, \bibinfo {author} {\bibfnamefont
  {M.~A.~C.}\ \bibnamefont {Rossi}}, \bibinfo {author} {\bibfnamefont {M.~C.}\
  \bibnamefont {Tran}}, \bibinfo {author} {\bibfnamefont {S.~N.}\ \bibnamefont
  {Filippov}},\ and\ \bibinfo {author} {\bibfnamefont {A.}~\bibnamefont
  {Kandala}},\ }\href@noop {} {\bibinfo {title} {Observable estimation in the
  absence of classical verification}} (\bibinfo {year} {2026}),\ \Eprint
  {https://arxiv.org/abs/2607.25998} {arXiv:2607.25998 [quant-ph]} \BibitemShut
  {NoStop}%
\bibitem [{\citenamefont {Switzer}\ \emph {et~al.}(2026)\citenamefont
  {Switzer}, \citenamefont {Robertson}, \citenamefont {Keenan}, \citenamefont
  {Rodr{\'i}guez}, \citenamefont {D'Urbano}, \citenamefont {Pokharel},
  \citenamefont {Rahman}, \citenamefont {Shtanko}, \citenamefont {Zhuk},\ and\
  \citenamefont {Lorente}}]{Switzer2026}%
  \BibitemOpen
  \bibfield  {author} {\bibinfo {author} {\bibfnamefont {E.~D.}\ \bibnamefont
  {Switzer}}, \bibinfo {author} {\bibfnamefont {N.}~\bibnamefont {Robertson}},
  \bibinfo {author} {\bibfnamefont {N.}~\bibnamefont {Keenan}}, \bibinfo
  {author} {\bibfnamefont {{\'A}.}\ \bibnamefont {Rodr{\'i}guez}}, \bibinfo
  {author} {\bibfnamefont {A.}~\bibnamefont {D'Urbano}}, \bibinfo {author}
  {\bibfnamefont {B.}~\bibnamefont {Pokharel}}, \bibinfo {author}
  {\bibfnamefont {T.~S.}\ \bibnamefont {Rahman}}, \bibinfo {author}
  {\bibfnamefont {O.}~\bibnamefont {Shtanko}}, \bibinfo {author} {\bibfnamefont
  {S.}~\bibnamefont {Zhuk}},\ and\ \bibinfo {author} {\bibfnamefont
  {N.}~\bibnamefont {Lorente}},\ }\bibfield  {title} {\bibinfo {title}
  {Realization of two-dimensional discrete time crystals with anisotropic
  {H}eisenberg coupling},\ }\href {https://doi.org/10.1038/s41467-025-67787-1}
  {\bibfield  {journal} {\bibinfo  {journal} {Nat. Commun.}\ }\textbf {\bibinfo
  {volume} {17}},\ \bibinfo {pages} {605} (\bibinfo {year} {2026})}\BibitemShut
  {NoStop}%
\bibitem [{\citenamefont {Pelofske}\ \emph {et~al.}(2026)\citenamefont
  {Pelofske}, \citenamefont {Rams}, \citenamefont {B{\"a}rtschi}, \citenamefont
  {Czarnik}, \citenamefont {Braccia}, \citenamefont {Cincio},\ and\
  \citenamefont {Eidenbenz}}]{Pelofske2026}%
  \BibitemOpen
  \bibfield  {author} {\bibinfo {author} {\bibfnamefont {E.}~\bibnamefont
  {Pelofske}}, \bibinfo {author} {\bibfnamefont {M.}~\bibnamefont {Rams}},
  \bibinfo {author} {\bibfnamefont {A.}~\bibnamefont {B{\"a}rtschi}}, \bibinfo
  {author} {\bibfnamefont {P.}~\bibnamefont {Czarnik}}, \bibinfo {author}
  {\bibfnamefont {P.}~\bibnamefont {Braccia}}, \bibinfo {author} {\bibfnamefont
  {L.}~\bibnamefont {Cincio}},\ and\ \bibinfo {author} {\bibfnamefont
  {S.}~\bibnamefont {Eidenbenz}},\ }\bibfield  {title} {\bibinfo {title}
  {Evaluating the limits of {QAOA} parameter transfer at high-rounds on sparse
  {I}sing models with geometrically local cubic terms},\ }\href
  {https://doi.org/10.1103/p2lg-z4kn} {\bibfield  {journal} {\bibinfo
  {journal} {Phys. Rev. Research}\ }\textbf {\bibinfo {volume} {8}},\ \bibinfo
  {pages} {023023} (\bibinfo {year} {2026})}\BibitemShut {NoStop}%
\bibitem [{\citenamefont {Leviatan}\ \emph {et~al.}(2026)\citenamefont
  {Leviatan}, \citenamefont {Watad}, \citenamefont {Perry}, \citenamefont
  {Broers} \emph {et~al.}}]{Leviatan2026}%
  \BibitemOpen
  \bibfield  {author} {\bibinfo {author} {\bibfnamefont {E.}~\bibnamefont
  {Leviatan}}, \bibinfo {author} {\bibfnamefont {T.}~\bibnamefont {Watad}},
  \bibinfo {author} {\bibfnamefont {R.}~\bibnamefont {Perry}}, \bibinfo
  {author} {\bibfnamefont {L.}~\bibnamefont {Broers}}, \emph {et~al.},\
  }\href@noop {} {\bibinfo {title} {Resolving structure in prethermal {Floquet}
  dynamics with precision quantum computation}} (\bibinfo {year} {2026}),\
  \Eprint {https://arxiv.org/abs/2607.24937} {arXiv:2607.24937 [quant-ph]}
  \BibitemShut {NoStop}%
\bibitem [{\citenamefont {{Google Quantum AI and
  Collaborators}}(2025)}]{GoogleOTOC2025}%
  \BibitemOpen
  \bibfield  {author} {\bibinfo {author} {\bibnamefont {{Google Quantum AI and
  Collaborators}}},\ }\bibfield  {title} {\bibinfo {title} {Observation of
  constructive interference at the edge of quantum ergodicity},\ }\bibfield
  {journal} {\bibinfo  {journal} {Nature}\ }\href
  {https://doi.org/10.1038/s41586-025-09526-6} {10.1038/s41586-025-09526-6}
  (\bibinfo {year} {2025})\BibitemShut {NoStop}%
\bibitem [{\citenamefont {Mendes-Santos}\ \emph {et~al.}(2026)\citenamefont
  {Mendes-Santos} \emph {et~al.}}]{MendesSantos2026}%
  \BibitemOpen
  \bibfield  {author} {\bibinfo {author} {\bibfnamefont {T.}~\bibnamefont
  {Mendes-Santos}} \emph {et~al.},\ }\href@noop {} {\bibinfo {title} {Exploring
  the relaxation landscape of a {2D} quantum magnet on a 256-qubit processor}}
  (\bibinfo {year} {2026}),\ \Eprint {https://arxiv.org/abs/2608.07178}
  {arXiv:2608.07178 [quant-ph]} \BibitemShut {NoStop}%
\bibitem [{\citenamefont {Bermejo}\ \emph {et~al.}(2026)\citenamefont
  {Bermejo}, \citenamefont {Villalonga}, \citenamefont {Ware}, \citenamefont
  {Vidal},\ and\ \citenamefont {Szasz}}]{Bermejo2026}%
  \BibitemOpen
  \bibfield  {author} {\bibinfo {author} {\bibfnamefont {P.}~\bibnamefont
  {Bermejo}}, \bibinfo {author} {\bibfnamefont {B.}~\bibnamefont {Villalonga}},
  \bibinfo {author} {\bibfnamefont {B.}~\bibnamefont {Ware}}, \bibinfo {author}
  {\bibfnamefont {G.}~\bibnamefont {Vidal}},\ and\ \bibinfo {author}
  {\bibfnamefont {A.}~\bibnamefont {Szasz}},\ }\href@noop {} {\bibinfo {title}
  {Tensor networks with belief propagation cannot feasibly simulate {Google's}
  quantum echoes experiment}} (\bibinfo {year} {2026}),\ \Eprint
  {https://arxiv.org/abs/2604.15427} {arXiv:2604.15427 [quant-ph]} \BibitemShut
  {NoStop}%
\bibitem [{\citenamefont {Andersen}\ \emph {et~al.}(2026)\citenamefont
  {Andersen}, \citenamefont {Astrakhantsev}, \citenamefont {Martinez},
  \citenamefont {Morong}, \citenamefont {Motruk}, \citenamefont {Rossi} \emph
  {et~al.}}]{Andersen2026Precision}%
  \BibitemOpen
  \bibfield  {author} {\bibinfo {author} {\bibfnamefont {T.~I.}\ \bibnamefont
  {Andersen}}, \bibinfo {author} {\bibfnamefont {N.}~\bibnamefont
  {Astrakhantsev}}, \bibinfo {author} {\bibfnamefont {J.}~\bibnamefont
  {Martinez}}, \bibinfo {author} {\bibfnamefont {W.}~\bibnamefont {Morong}},
  \bibinfo {author} {\bibfnamefont {J.}~\bibnamefont {Motruk}}, \bibinfo
  {author} {\bibfnamefont {D.}~\bibnamefont {Rossi}}, \emph {et~al.},\ }\href
  {https://doi.org/10.48550/arXiv.2607.13301} {\bibinfo {title} {Precision
  quantum simulation of magnon spectra and interactions}} (\bibinfo {year}
  {2026}),\ \Eprint {https://arxiv.org/abs/2607.13301} {arXiv:2607.13301
  [quant-ph]} \BibitemShut {NoStop}%
\bibitem [{\citenamefont {Lopez-Bezanilla}\ \emph {et~al.}(2026)\citenamefont
  {Lopez-Bezanilla}, \citenamefont {Bernoudy}, \citenamefont {Boothby},
  \citenamefont {Raymond}, \citenamefont {Nocera},\ and\ \citenamefont
  {King}}]{LopezBezanilla2025}%
  \BibitemOpen
  \bibfield  {author} {\bibinfo {author} {\bibfnamefont {A.}~\bibnamefont
  {Lopez-Bezanilla}}, \bibinfo {author} {\bibfnamefont {W.}~\bibnamefont
  {Bernoudy}}, \bibinfo {author} {\bibfnamefont {K.}~\bibnamefont {Boothby}},
  \bibinfo {author} {\bibfnamefont {J.}~\bibnamefont {Raymond}}, \bibinfo
  {author} {\bibfnamefont {A.}~\bibnamefont {Nocera}},\ and\ \bibinfo {author}
  {\bibfnamefont {A.~D.}\ \bibnamefont {King}},\ }\bibfield  {title} {\bibinfo
  {title} {Quantum dynamics in frustrated {I}sing fullerenes},\ }\href
  {https://doi.org/10.1140/epjqt/s40507-026-00536-5} {\bibfield  {journal}
  {\bibinfo  {journal} {EPJ Quantum Technol.}\ }\textbf {\bibinfo {volume}
  {13}},\ \bibinfo {pages} {98} (\bibinfo {year} {2026})}\BibitemShut {NoStop}%
\bibitem [{\citenamefont {Begu{\v s}i{\'c}}\ and\ \citenamefont
  {Chan}(2025)}]{Begusic2025SPD}%
  \BibitemOpen
  \bibfield  {author} {\bibinfo {author} {\bibfnamefont {T.}~\bibnamefont
  {Begu{\v s}i{\'c}}}\ and\ \bibinfo {author} {\bibfnamefont {G.~K.-L.}\
  \bibnamefont {Chan}},\ }\bibfield  {title} {\bibinfo {title} {Real-time
  operator evolution in two and three dimensions via sparse {Pauli} dynamics},\
  }\href {https://doi.org/10.1103/PRXQuantum.6.020302} {\bibfield  {journal}
  {\bibinfo  {journal} {PRX Quantum}\ }\textbf {\bibinfo {volume} {6}},\
  \bibinfo {pages} {020302} (\bibinfo {year} {2025})}\BibitemShut {NoStop}%
\bibitem [{\citenamefont {Loizeau}\ \emph {et~al.}(2025)\citenamefont
  {Loizeau}, \citenamefont {Peacock},\ and\ \citenamefont
  {Sels}}]{Loizeau2025PauliStrings}%
  \BibitemOpen
  \bibfield  {author} {\bibinfo {author} {\bibfnamefont {N.}~\bibnamefont
  {Loizeau}}, \bibinfo {author} {\bibfnamefont {J.~C.}\ \bibnamefont
  {Peacock}},\ and\ \bibinfo {author} {\bibfnamefont {D.}~\bibnamefont
  {Sels}},\ }\bibfield  {title} {\bibinfo {title} {Quantum many-body
  simulations with {PauliStrings.jl}},\ }\bibfield  {journal} {\bibinfo
  {journal} {SciPost Phys. Codebases}\ }\textbf {\bibinfo {volume} {54}},\
  \href {https://doi.org/10.21468/SciPostPhysCodeb.54}
  {10.21468/SciPostPhysCodeb.54} (\bibinfo {year} {2025})\BibitemShut {NoStop}%
\bibitem [{\citenamefont {Rudolph}\ \emph {et~al.}(2026)\citenamefont
  {Rudolph}, \citenamefont {Jones}, \citenamefont {Teng}, \citenamefont
  {Angrisani},\ and\ \citenamefont {Holmes}}]{Rudolph2026PauliPropagation}%
  \BibitemOpen
  \bibfield  {author} {\bibinfo {author} {\bibfnamefont {M.~S.}\ \bibnamefont
  {Rudolph}}, \bibinfo {author} {\bibfnamefont {T.}~\bibnamefont {Jones}},
  \bibinfo {author} {\bibfnamefont {Y.}~\bibnamefont {Teng}}, \bibinfo {author}
  {\bibfnamefont {A.}~\bibnamefont {Angrisani}},\ and\ \bibinfo {author}
  {\bibfnamefont {Z.}~\bibnamefont {Holmes}},\ }\bibfield  {title} {\bibinfo
  {title} {Pauli propagation: A computational framework for simulating quantum
  systems},\ }\href {https://doi.org/10.1103/6vd7-l9bn} {\bibfield  {journal}
  {\bibinfo  {journal} {PRX Quantum}\ }\textbf {\bibinfo {volume} {7}},\
  \bibinfo {pages} {032001} (\bibinfo {year} {2026})}\BibitemShut {NoStop}%
\bibitem [{\citenamefont {Orfi}\ \emph {et~al.}(2026)\citenamefont {Orfi},
  \citenamefont {Kille}, \citenamefont {Peacock}, \citenamefont {Dunham},\ and\
  \citenamefont {Devos}}]{Orfi2026}%
  \BibitemOpen
  \bibfield  {author} {\bibinfo {author} {\bibfnamefont {A.}~\bibnamefont
  {Orfi}}, \bibinfo {author} {\bibfnamefont {A.}~\bibnamefont {Kille}},
  \bibinfo {author} {\bibfnamefont {J.~C.}\ \bibnamefont {Peacock}}, \bibinfo
  {author} {\bibfnamefont {J.}~\bibnamefont {Dunham}},\ and\ \bibinfo {author}
  {\bibfnamefont {L.}~\bibnamefont {Devos}},\ }\href@noop {} {\bibinfo {title}
  {Scalable {Pauli} propagation through $\mathbb{F}_2$-linear partitioning}}
  (\bibinfo {year} {2026}),\ \Eprint {https://arxiv.org/abs/2611.17262}
  {arXiv:2611.17262 [quant-ph]} \BibitemShut {NoStop}%
\bibitem [{\citenamefont {Rudolph}\ and\ \citenamefont
  {Holmes}(2026)}]{Rudolph2026Markov}%
  \BibitemOpen
  \bibfield  {author} {\bibinfo {author} {\bibfnamefont {M.~S.}\ \bibnamefont
  {Rudolph}}\ and\ \bibinfo {author} {\bibfnamefont {Z.}~\bibnamefont
  {Holmes}},\ }\href@noop {} {\bibinfo {title} {Exploiting system geometry and
  spatial {Markovianity} to simulate quantum circuits}} (\bibinfo {year}
  {2026}),\ \Eprint {https://arxiv.org/abs/2612.06180} {arXiv:2612.06180
  [quant-ph]} \BibitemShut {NoStop}%
\bibitem [{\citenamefont {Ghosh}\ and\ \citenamefont
  {Mila}(2026)}]{Ghosh2026Ruby}%
  \BibitemOpen
  \bibfield  {author} {\bibinfo {author} {\bibfnamefont {P.}~\bibnamefont
  {Ghosh}}\ and\ \bibinfo {author} {\bibfnamefont {F.}~\bibnamefont {Mila}},\
  }\bibfield  {title} {\bibinfo {title} {Simplex crystal ground state and
  magnetization plateaus in the spin-$1/2$ {Heisenberg} model on the ruby
  lattice},\ }\href {https://doi.org/10.1103/h4xq-s7wp} {\bibfield  {journal}
  {\bibinfo  {journal} {Phys. Rev. B}\ }\textbf {\bibinfo {volume} {114}},\
  \bibinfo {pages} {074435} (\bibinfo {year} {2026})}\BibitemShut {NoStop}%
\bibitem [{\citenamefont {Jeschke}\ \emph {et~al.}(2026)\citenamefont
  {Jeschke}, \citenamefont {Guterding},\ and\ \citenamefont
  {Ghosh}}]{Jeschke2026Ruby}%
  \BibitemOpen
  \bibfield  {author} {\bibinfo {author} {\bibfnamefont {H.~O.}\ \bibnamefont
  {Jeschke}}, \bibinfo {author} {\bibfnamefont {D.}~\bibnamefont {Guterding}},\
  and\ \bibinfo {author} {\bibfnamefont {P.}~\bibnamefont {Ghosh}},\
  }\href@noop {} {\bibinfo {title} {Realization of the ruby lattice
  antiferromagnet in layered transition-metal fluorides}} (\bibinfo {year}
  {2026}),\ \Eprint {https://arxiv.org/abs/2605.28821} {arXiv:2605.28821
  [cond-mat.str-el]} \BibitemShut {NoStop}%
\bibitem [{\citenamefont {Chen}\ \emph {et~al.}(2025)\citenamefont {Chen},
  \citenamefont {Fan}, \citenamefont {Zhan}, \citenamefont {Hu}, \citenamefont
  {Liu}, \citenamefont {Ji}, \citenamefont {Wang}, \citenamefont {Liao},\ and\
  \citenamefont {Xiang}}]{Chen2025Hubbard}%
  \BibitemOpen
  \bibfield  {author} {\bibinfo {author} {\bibfnamefont {J.-L.}\ \bibnamefont
  {Chen}}, \bibinfo {author} {\bibfnamefont {Z.}~\bibnamefont {Fan}}, \bibinfo
  {author} {\bibfnamefont {B.}~\bibnamefont {Zhan}}, \bibinfo {author}
  {\bibfnamefont {J.}~\bibnamefont {Hu}}, \bibinfo {author} {\bibfnamefont
  {T.}~\bibnamefont {Liu}}, \bibinfo {author} {\bibfnamefont {J.}~\bibnamefont
  {Ji}}, \bibinfo {author} {\bibfnamefont {K.}~\bibnamefont {Wang}}, \bibinfo
  {author} {\bibfnamefont {H.-J.}\ \bibnamefont {Liao}},\ and\ \bibinfo
  {author} {\bibfnamefont {T.}~\bibnamefont {Xiang}},\ }\bibfield  {title}
  {\bibinfo {title} {Thermodynamics of the {H}ubbard model on the {B}ethe
  lattice},\ }\href {https://doi.org/10.1103/1gx9-wcf6} {\bibfield  {journal}
  {\bibinfo  {journal} {Phys. Rev. B}\ }\textbf {\bibinfo {volume} {112}},\
  \bibinfo {pages} {125130} (\bibinfo {year} {2025})}\BibitemShut {NoStop}%
\bibitem [{\citenamefont {Grimm}\ and\ \citenamefont
  {Lindsey}(2026)}]{Grimm2026}%
  \BibitemOpen
  \bibfield  {author} {\bibinfo {author} {\bibfnamefont {R.~T.}\ \bibnamefont
  {Grimm}}\ and\ \bibinfo {author} {\bibfnamefont {M.}~\bibnamefont
  {Lindsey}},\ }\href@noop {} {\bibinfo {title} {Foundation tensor networks
  generalize across lattice {H}amiltonians}} (\bibinfo {year} {2026}),\ \Eprint
  {https://arxiv.org/abs/2611.17655} {arXiv:2611.17655} \BibitemShut {NoStop}%
\bibitem [{\citenamefont {Chubb}\ and\ \citenamefont
  {Flammia}(2021)}]{Chubb_Flammia}%
  \BibitemOpen
  \bibfield  {author} {\bibinfo {author} {\bibfnamefont {C.~T.}\ \bibnamefont
  {Chubb}}\ and\ \bibinfo {author} {\bibfnamefont {S.~T.}\ \bibnamefont
  {Flammia}},\ }\bibfield  {title} {\bibinfo {title} {Statistical mechanical
  models for quantum codes with correlated noise},\ }\href
  {https://doi.org/10.4171/aihpd/105} {\bibfield  {journal} {\bibinfo
  {journal} {Annales de l’Institut Henri Poincaré D, Combinatorics, Physics
  and their Interactions}\ }\textbf {\bibinfo {volume} {8}},\ \bibinfo {pages}
  {269–321} (\bibinfo {year} {2021})}\BibitemShut {NoStop}%
\bibitem [{\citenamefont {Kaufmann}\ and\ \citenamefont
  {Arad}(2025)}]{Kaufmann2025}%
  \BibitemOpen
  \bibfield  {author} {\bibinfo {author} {\bibfnamefont {A.}~\bibnamefont
  {Kaufmann}}\ and\ \bibinfo {author} {\bibfnamefont {I.}~\bibnamefont
  {Arad}},\ }\bibfield  {title} {\bibinfo {title} {A block{BP} decoder for the
  surface code},\ }\href {https://doi.org/10.1103/z2qt-smfb} {\bibfield
  {journal} {\bibinfo  {journal} {Phys. Rev. Research}\ }\textbf {\bibinfo
  {volume} {7}},\ \bibinfo {pages} {043025} (\bibinfo {year}
  {2025})}\BibitemShut {NoStop}%
\bibitem [{\citenamefont {Hillmann}\ \emph {et~al.}(2025)\citenamefont
  {Hillmann}, \citenamefont {Berent}, \citenamefont {Quintavalle},
  \citenamefont {Eisert}, \citenamefont {Wille},\ and\ \citenamefont
  {Roffe}}]{Hillmann_2025}%
  \BibitemOpen
  \bibfield  {author} {\bibinfo {author} {\bibfnamefont {T.}~\bibnamefont
  {Hillmann}}, \bibinfo {author} {\bibfnamefont {L.}~\bibnamefont {Berent}},
  \bibinfo {author} {\bibfnamefont {A.~O.}\ \bibnamefont {Quintavalle}},
  \bibinfo {author} {\bibfnamefont {J.}~\bibnamefont {Eisert}}, \bibinfo
  {author} {\bibfnamefont {R.}~\bibnamefont {Wille}},\ and\ \bibinfo {author}
  {\bibfnamefont {J.}~\bibnamefont {Roffe}},\ }\bibfield  {title} {\bibinfo
  {title} {Localized statistics decoding for quantum low-density parity-check
  codes},\ }\bibfield  {journal} {\bibinfo  {journal} {Nature Communications}\
  }\textbf {\bibinfo {volume} {16}},\ \href
  {https://doi.org/10.1038/s41467-025-63214-7} {10.1038/s41467-025-63214-7}
  (\bibinfo {year} {2025})\BibitemShut {NoStop}%
\bibitem [{\citenamefont {Old}\ and\ \citenamefont {Rispler}(2023)}]{Old_2023}%
  \BibitemOpen
  \bibfield  {author} {\bibinfo {author} {\bibfnamefont {J.}~\bibnamefont
  {Old}}\ and\ \bibinfo {author} {\bibfnamefont {M.}~\bibnamefont {Rispler}},\
  }\bibfield  {title} {\bibinfo {title} {Generalized belief propagation
  algorithms for decoding of surface codes},\ }\href
  {https://doi.org/10.22331/q-2023-06-07-1037} {\bibfield  {journal} {\bibinfo
  {journal} {Quantum}\ }\textbf {\bibinfo {volume} {7}},\ \bibinfo {pages}
  {1037} (\bibinfo {year} {2023})}\BibitemShut {NoStop}%
\bibitem [{\citenamefont {Hack}\ \emph {et~al.}(2024)\citenamefont {Hack},
  \citenamefont {Hitter}, \citenamefont {Mendl},\ and\ \citenamefont
  {Paler}}]{Hack2024}%
  \BibitemOpen
  \bibfield  {author} {\bibinfo {author} {\bibfnamefont {P.}~\bibnamefont
  {Hack}}, \bibinfo {author} {\bibfnamefont {J.}~\bibnamefont {Hitter}},
  \bibinfo {author} {\bibfnamefont {C.~B.}\ \bibnamefont {Mendl}},\ and\
  \bibinfo {author} {\bibfnamefont {A.}~\bibnamefont {Paler}},\ }\href@noop {}
  {\bibinfo {title} {Belief propagation for general graphical models with
  loops}} (\bibinfo {year} {2024}),\ \Eprint {https://arxiv.org/abs/2411.04957}
  {arXiv:2411.04957} \BibitemShut {NoStop}%
\bibitem [{\citenamefont {Crotti}\ \emph {et~al.}(2025)\citenamefont {Crotti},
  \citenamefont {Barthel},\ and\ \citenamefont {Braunstein}}]{Crotti2025}%
  \BibitemOpen
  \bibfield  {author} {\bibinfo {author} {\bibfnamefont {S.}~\bibnamefont
  {Crotti}}, \bibinfo {author} {\bibfnamefont {T.}~\bibnamefont {Barthel}},\
  and\ \bibinfo {author} {\bibfnamefont {A.}~\bibnamefont {Braunstein}},\
  }\bibfield  {title} {\bibinfo {title} {Nonequilibrium steady-state dynamics
  of {M}arkov processes on graphs},\ }\href
  {https://doi.org/10.21468/SciPostPhys.19.2.045} {\bibfield  {journal}
  {\bibinfo  {journal} {SciPost Phys.}\ }\textbf {\bibinfo {volume} {19}},\
  \bibinfo {pages} {045} (\bibinfo {year} {2025})}\BibitemShut {NoStop}%
\bibitem [{\citenamefont {Ye}\ \emph {et~al.}(2026)\citenamefont {Ye},
  \citenamefont {Shen},\ and\ \citenamefont {Zhang}}]{Ye2026TNDMP}%
  \BibitemOpen
  \bibfield  {author} {\bibinfo {author} {\bibfnamefont {C.}~\bibnamefont
  {Ye}}, \bibinfo {author} {\bibfnamefont {Z.-S.}\ \bibnamefont {Shen}},\ and\
  \bibinfo {author} {\bibfnamefont {P.}~\bibnamefont {Zhang}},\ }\href@noop {}
  {\bibinfo {title} {Tensor network dynamical message passing for epidemic
  models}} (\bibinfo {year} {2026}),\ \Eprint
  {https://arxiv.org/abs/2602.06497} {arXiv:2602.06497} \BibitemShut {NoStop}%
\bibitem [{\citenamefont {Wu}\ \emph {et~al.}(2024)\citenamefont {Wu},
  \citenamefont {Wang}, \citenamefont {Shen}, \citenamefont {Ye},\ and\
  \citenamefont {Zhang}}]{Wu2024SAT}%
  \BibitemOpen
  \bibfield  {author} {\bibinfo {author} {\bibfnamefont {Q.-H.}\ \bibnamefont
  {Wu}}, \bibinfo {author} {\bibfnamefont {Y.-J.}\ \bibnamefont {Wang}},
  \bibinfo {author} {\bibfnamefont {Z.-S.}\ \bibnamefont {Shen}}, \bibinfo
  {author} {\bibfnamefont {C.}~\bibnamefont {Ye}},\ and\ \bibinfo {author}
  {\bibfnamefont {P.}~\bibnamefont {Zhang}},\ }\bibfield  {title} {\bibinfo
  {title} {Counting the number of solutions in satisfiability problems with
  tensor-network message passing},\ }\href
  {https://doi.org/10.1103/PhysRevE.110.034126} {\bibfield  {journal} {\bibinfo
   {journal} {Phys. Rev. E}\ }\textbf {\bibinfo {volume} {110}},\ \bibinfo
  {pages} {034126} (\bibinfo {year} {2024})}\BibitemShut {NoStop}%
\bibitem [{\citenamefont {Pancotti}\ and\ \citenamefont
  {Gray}(2023)}]{Pancotti2023RSB}%
  \BibitemOpen
  \bibfield  {author} {\bibinfo {author} {\bibfnamefont {N.}~\bibnamefont
  {Pancotti}}\ and\ \bibinfo {author} {\bibfnamefont {J.}~\bibnamefont
  {Gray}},\ }\href@noop {} {\bibinfo {title} {One-step replica symmetry
  breaking in the language of tensor networks}} (\bibinfo {year} {2023}),\
  \Eprint {https://arxiv.org/abs/2306.15004} {arXiv:2306.15004} \BibitemShut
  {NoStop}%
\bibitem [{\citenamefont {Corboz}\ \emph {et~al.}(2018)\citenamefont {Corboz},
  \citenamefont {Czarnik}, \citenamefont {Kapteijns},\ and\ \citenamefont
  {Tagliacozzo}}]{Corboz2018FCLS}%
  \BibitemOpen
  \bibfield  {author} {\bibinfo {author} {\bibfnamefont {P.}~\bibnamefont
  {Corboz}}, \bibinfo {author} {\bibfnamefont {P.}~\bibnamefont {Czarnik}},
  \bibinfo {author} {\bibfnamefont {G.}~\bibnamefont {Kapteijns}},\ and\
  \bibinfo {author} {\bibfnamefont {L.}~\bibnamefont {Tagliacozzo}},\
  }\bibfield  {title} {\bibinfo {title} {Finite correlation length scaling with
  infinite projected entangled-pair states},\ }\href
  {https://doi.org/10.1103/PhysRevX.8.031031} {\bibfield  {journal} {\bibinfo
  {journal} {Phys. Rev. X}\ }\textbf {\bibinfo {volume} {8}},\ \bibinfo {pages}
  {031031} (\bibinfo {year} {2018})}\BibitemShut {NoStop}%
\bibitem [{\citenamefont {Rader}\ and\ \citenamefont
  {L{\"a}uchli}(2018)}]{Rader2018FCLS}%
  \BibitemOpen
  \bibfield  {author} {\bibinfo {author} {\bibfnamefont {M.}~\bibnamefont
  {Rader}}\ and\ \bibinfo {author} {\bibfnamefont {A.~M.}\ \bibnamefont
  {L{\"a}uchli}},\ }\bibfield  {title} {\bibinfo {title} {Finite correlation
  length scaling in {L}orentz-invariant gapless {iPEPS} wave functions},\
  }\href {https://doi.org/10.1103/PhysRevX.8.031030} {\bibfield  {journal}
  {\bibinfo  {journal} {Phys. Rev. X}\ }\textbf {\bibinfo {volume} {8}},\
  \bibinfo {pages} {031030} (\bibinfo {year} {2018})}\BibitemShut {NoStop}%
\bibitem [{\citenamefont {K{\"u}hne}\ and\ \citenamefont
  {Mendl}(2026)}]{Kuhne2026BPDMRG}%
  \BibitemOpen
  \bibfield  {author} {\bibinfo {author} {\bibfnamefont {H.}~\bibnamefont
  {K{\"u}hne}}\ and\ \bibinfo {author} {\bibfnamefont {C.~B.}\ \bibnamefont
  {Mendl}},\ }\href@noop {} {\bibinfo {title} {{DMRG} using belief
  propagation}} (\bibinfo {year} {2026}),\ \Eprint
  {https://arxiv.org/abs/2609.02361} {arXiv:2609.02361 [quant-ph]} \BibitemShut
  {NoStop}%
\bibitem [{\citenamefont {Vanderstraeten}\ \emph {et~al.}(2016)\citenamefont
  {Vanderstraeten}, \citenamefont {Haegeman}, \citenamefont {Corboz},\ and\
  \citenamefont {Verstraete}}]{Vanderstraeten2016}%
  \BibitemOpen
  \bibfield  {author} {\bibinfo {author} {\bibfnamefont {L.}~\bibnamefont
  {Vanderstraeten}}, \bibinfo {author} {\bibfnamefont {J.}~\bibnamefont
  {Haegeman}}, \bibinfo {author} {\bibfnamefont {P.}~\bibnamefont {Corboz}},\
  and\ \bibinfo {author} {\bibfnamefont {F.}~\bibnamefont {Verstraete}},\
  }\bibfield  {title} {\bibinfo {title} {Gradient methods for variational
  optimization of projected entangled-pair states},\ }\href
  {https://doi.org/10.1103/PhysRevB.94.155123} {\bibfield  {journal} {\bibinfo
  {journal} {Physical Review B}\ }\textbf {\bibinfo {volume} {94}},\ \bibinfo
  {pages} {155123} (\bibinfo {year} {2016})}\BibitemShut {NoStop}%
\bibitem [{\citenamefont {Tu}\ \emph {et~al.}(2021)\citenamefont {Tu},
  \citenamefont {Wu}, \citenamefont {Schuch}, \citenamefont {Kawashima},\ and\
  \citenamefont {Chen}}]{Tu2021GF}%
  \BibitemOpen
  \bibfield  {author} {\bibinfo {author} {\bibfnamefont {W.-L.}\ \bibnamefont
  {Tu}}, \bibinfo {author} {\bibfnamefont {H.-K.}\ \bibnamefont {Wu}}, \bibinfo
  {author} {\bibfnamefont {N.}~\bibnamefont {Schuch}}, \bibinfo {author}
  {\bibfnamefont {N.}~\bibnamefont {Kawashima}},\ and\ \bibinfo {author}
  {\bibfnamefont {J.-Y.}\ \bibnamefont {Chen}},\ }\bibfield  {title} {\bibinfo
  {title} {Generating function for tensor network diagrammatic summation},\
  }\href {https://doi.org/10.1103/PhysRevB.103.205155} {\bibfield  {journal}
  {\bibinfo  {journal} {Physical Review B}\ }\textbf {\bibinfo {volume}
  {103}},\ \bibinfo {pages} {205155} (\bibinfo {year} {2021})}\BibitemShut
  {NoStop}%
\bibitem [{\citenamefont {Tu}\ \emph {et~al.}(2024)\citenamefont {Tu},
  \citenamefont {Vanderstraeten}, \citenamefont {Schuch}, \citenamefont {Lee},
  \citenamefont {Kawashima},\ and\ \citenamefont {Chen}}]{Tu2024GFPEPS}%
  \BibitemOpen
  \bibfield  {author} {\bibinfo {author} {\bibfnamefont {W.-L.}\ \bibnamefont
  {Tu}}, \bibinfo {author} {\bibfnamefont {L.}~\bibnamefont {Vanderstraeten}},
  \bibinfo {author} {\bibfnamefont {N.}~\bibnamefont {Schuch}}, \bibinfo
  {author} {\bibfnamefont {H.-Y.}\ \bibnamefont {Lee}}, \bibinfo {author}
  {\bibfnamefont {N.}~\bibnamefont {Kawashima}},\ and\ \bibinfo {author}
  {\bibfnamefont {J.-Y.}\ \bibnamefont {Chen}},\ }\bibfield  {title} {\bibinfo
  {title} {Generating function for projected entangled-pair states},\ }\href
  {https://doi.org/10.1103/PRXQuantum.5.010335} {\bibfield  {journal} {\bibinfo
   {journal} {PRX Quantum}\ }\textbf {\bibinfo {volume} {5}},\ \bibinfo {pages}
  {010335} (\bibinfo {year} {2024})}\BibitemShut {NoStop}%
\bibitem [{\citenamefont {Barthel}\ \emph {et~al.}(2009)\citenamefont
  {Barthel}, \citenamefont {Pineda},\ and\ \citenamefont
  {Eisert}}]{Barthel2009}%
  \BibitemOpen
  \bibfield  {author} {\bibinfo {author} {\bibfnamefont {T.}~\bibnamefont
  {Barthel}}, \bibinfo {author} {\bibfnamefont {C.}~\bibnamefont {Pineda}},\
  and\ \bibinfo {author} {\bibfnamefont {J.}~\bibnamefont {Eisert}},\
  }\bibfield  {title} {\bibinfo {title} {Contraction of fermionic operator
  circuits and the simulation of strongly correlated fermions},\ }\href
  {https://doi.org/10.1103/PhysRevA.80.042333} {\bibfield  {journal} {\bibinfo
  {journal} {Phys. Rev. A}\ }\textbf {\bibinfo {volume} {80}},\ \bibinfo
  {pages} {042333} (\bibinfo {year} {2009})}\BibitemShut {NoStop}%
\bibitem [{\citenamefont {Kraus}\ \emph {et~al.}(2010)\citenamefont {Kraus},
  \citenamefont {Schuch}, \citenamefont {Verstraete},\ and\ \citenamefont
  {Cirac}}]{Kraus2010FPEPS}%
  \BibitemOpen
  \bibfield  {author} {\bibinfo {author} {\bibfnamefont {C.~V.}\ \bibnamefont
  {Kraus}}, \bibinfo {author} {\bibfnamefont {N.}~\bibnamefont {Schuch}},
  \bibinfo {author} {\bibfnamefont {F.}~\bibnamefont {Verstraete}},\ and\
  \bibinfo {author} {\bibfnamefont {J.~I.}\ \bibnamefont {Cirac}},\ }\bibfield
  {title} {\bibinfo {title} {Fermionic projected entangled pair states},\
  }\href {https://doi.org/10.1103/PhysRevA.81.052338} {\bibfield  {journal}
  {\bibinfo  {journal} {Phys. Rev. A}\ }\textbf {\bibinfo {volume} {81}},\
  \bibinfo {pages} {052338} (\bibinfo {year} {2010})}\BibitemShut {NoStop}%
\bibitem [{\citenamefont {Bultinck}\ \emph {et~al.}(2017)\citenamefont
  {Bultinck}, \citenamefont {Williamson}, \citenamefont {Haegeman},\ and\
  \citenamefont {Verstraete}}]{Bultinck2017FPEPS}%
  \BibitemOpen
  \bibfield  {author} {\bibinfo {author} {\bibfnamefont {N.}~\bibnamefont
  {Bultinck}}, \bibinfo {author} {\bibfnamefont {D.~J.}\ \bibnamefont
  {Williamson}}, \bibinfo {author} {\bibfnamefont {J.}~\bibnamefont
  {Haegeman}},\ and\ \bibinfo {author} {\bibfnamefont {F.}~\bibnamefont
  {Verstraete}},\ }\bibfield  {title} {\bibinfo {title} {Fermionic projected
  entangled-pair states and topological phases},\ }\href
  {https://doi.org/10.1088/1751-8121/aa99cc} {\bibfield  {journal} {\bibinfo
  {journal} {J. Phys. A: Math. Theor.}\ }\textbf {\bibinfo {volume} {51}},\
  \bibinfo {pages} {025202} (\bibinfo {year} {2017})}\BibitemShut {NoStop}%
\bibitem [{\citenamefont {Xu}\ \emph {et~al.}(2025)\citenamefont {Xu},
  \citenamefont {Kendrick}, \citenamefont {Kale}, \citenamefont {Gang},
  \citenamefont {Feng}, \citenamefont {Zhang}, \citenamefont {Young},
  \citenamefont {Lebrat},\ and\ \citenamefont {Greiner}}]{Xu2025Cryogenic}%
  \BibitemOpen
  \bibfield  {author} {\bibinfo {author} {\bibfnamefont {M.}~\bibnamefont
  {Xu}}, \bibinfo {author} {\bibfnamefont {L.~H.}\ \bibnamefont {Kendrick}},
  \bibinfo {author} {\bibfnamefont {A.}~\bibnamefont {Kale}}, \bibinfo {author}
  {\bibfnamefont {Y.}~\bibnamefont {Gang}}, \bibinfo {author} {\bibfnamefont
  {C.}~\bibnamefont {Feng}}, \bibinfo {author} {\bibfnamefont {S.}~\bibnamefont
  {Zhang}}, \bibinfo {author} {\bibfnamefont {A.~W.}\ \bibnamefont {Young}},
  \bibinfo {author} {\bibfnamefont {M.}~\bibnamefont {Lebrat}},\ and\ \bibinfo
  {author} {\bibfnamefont {M.}~\bibnamefont {Greiner}},\ }\bibfield  {title}
  {\bibinfo {title} {A neutral-atom {H}ubbard quantum simulator in the
  cryogenic regime},\ }\href {https://doi.org/10.1038/s41586-025-09112-w}
  {\bibfield  {journal} {\bibinfo  {journal} {Nature}\ }\textbf {\bibinfo
  {volume} {642}},\ \bibinfo {pages} {909} (\bibinfo {year}
  {2025})}\BibitemShut {NoStop}%
\bibitem [{\citenamefont {Kendrick}\ \emph {et~al.}(2026)\citenamefont
  {Kendrick}, \citenamefont {Kale}, \citenamefont {Gang}, \citenamefont
  {Deters}, \citenamefont {Lebrat}, \citenamefont {Young},\ and\ \citenamefont
  {Greiner}}]{Kendrick2026Pseudogap}%
  \BibitemOpen
  \bibfield  {author} {\bibinfo {author} {\bibfnamefont {L.~H.}\ \bibnamefont
  {Kendrick}}, \bibinfo {author} {\bibfnamefont {A.}~\bibnamefont {Kale}},
  \bibinfo {author} {\bibfnamefont {Y.}~\bibnamefont {Gang}}, \bibinfo {author}
  {\bibfnamefont {A.~D.}\ \bibnamefont {Deters}}, \bibinfo {author}
  {\bibfnamefont {M.}~\bibnamefont {Lebrat}}, \bibinfo {author} {\bibfnamefont
  {A.~W.}\ \bibnamefont {Young}},\ and\ \bibinfo {author} {\bibfnamefont
  {M.}~\bibnamefont {Greiner}},\ }\bibfield  {title} {\bibinfo {title}
  {Pseudogap in a {F}ermi-{H}ubbard quantum simulator},\ }\href
  {https://doi.org/10.1038/s41586-026-10875-z} {\bibfield  {journal} {\bibinfo
  {journal} {Nature}\ }\textbf {\bibinfo {volume} {656}},\ \bibinfo {pages}
  {602} (\bibinfo {year} {2026})}\BibitemShut {NoStop}%
\bibitem [{\citenamefont {Chalopin}\ \emph {et~al.}(2026)\citenamefont
  {Chalopin}, \citenamefont {Bojovi{\'c}}, \citenamefont {Wang}, \citenamefont
  {Franz}, \citenamefont {Sinha}, \citenamefont {Wang}, \citenamefont
  {Bourgund}, \citenamefont {Obermeyer}, \citenamefont {Grusdt}, \citenamefont
  {Bohrdt}, \citenamefont {Pollet}, \citenamefont {Wietek}, \citenamefont
  {Georges}, \citenamefont {Hilker},\ and\ \citenamefont
  {Bloch}}]{Chalopin2026Pseudogap}%
  \BibitemOpen
  \bibfield  {author} {\bibinfo {author} {\bibfnamefont {T.}~\bibnamefont
  {Chalopin}}, \bibinfo {author} {\bibfnamefont {P.}~\bibnamefont
  {Bojovi{\'c}}}, \bibinfo {author} {\bibfnamefont {S.}~\bibnamefont {Wang}},
  \bibinfo {author} {\bibfnamefont {T.}~\bibnamefont {Franz}}, \bibinfo
  {author} {\bibfnamefont {A.}~\bibnamefont {Sinha}}, \bibinfo {author}
  {\bibfnamefont {Z.}~\bibnamefont {Wang}}, \bibinfo {author} {\bibfnamefont
  {D.}~\bibnamefont {Bourgund}}, \bibinfo {author} {\bibfnamefont
  {J.}~\bibnamefont {Obermeyer}}, \bibinfo {author} {\bibfnamefont
  {F.}~\bibnamefont {Grusdt}}, \bibinfo {author} {\bibfnamefont
  {A.}~\bibnamefont {Bohrdt}}, \bibinfo {author} {\bibfnamefont
  {L.}~\bibnamefont {Pollet}}, \bibinfo {author} {\bibfnamefont
  {A.}~\bibnamefont {Wietek}}, \bibinfo {author} {\bibfnamefont
  {A.}~\bibnamefont {Georges}}, \bibinfo {author} {\bibfnamefont
  {T.}~\bibnamefont {Hilker}},\ and\ \bibinfo {author} {\bibfnamefont
  {I.}~\bibnamefont {Bloch}},\ }\bibfield  {title} {\bibinfo {title}
  {Observation of emergent scaling of spin-charge correlations at the onset of
  the pseudogap},\ }\href {https://doi.org/10.1073/pnas.2525539123} {\bibfield
  {journal} {\bibinfo  {journal} {Proc. Natl. Acad. Sci. U.S.A.}\ }\textbf
  {\bibinfo {volume} {123}},\ \bibinfo {pages} {e2525539123} (\bibinfo {year}
  {2026})}\BibitemShut {NoStop}%
\bibitem [{\citenamefont {Wainwright}\ \emph {et~al.}(2005)\citenamefont
  {Wainwright}, \citenamefont {Jaakkola},\ and\ \citenamefont
  {Willsky}}]{Wainwright2005}%
  \BibitemOpen
  \bibfield  {author} {\bibinfo {author} {\bibfnamefont {M.~J.}\ \bibnamefont
  {Wainwright}}, \bibinfo {author} {\bibfnamefont {T.~S.}\ \bibnamefont
  {Jaakkola}},\ and\ \bibinfo {author} {\bibfnamefont {A.~S.}\ \bibnamefont
  {Willsky}},\ }\bibfield  {title} {\bibinfo {title} {A new class of upper
  bounds on the log partition function},\ }\href
  {https://doi.org/10.1109/TIT.2005.850091} {\bibfield  {journal} {\bibinfo
  {journal} {IEEE Transactions on Information Theory}\ }\textbf {\bibinfo
  {volume} {51}},\ \bibinfo {pages} {2313} (\bibinfo {year}
  {2005})}\BibitemShut {NoStop}%
\bibitem [{\citenamefont {Bravyi}\ \emph {et~al.}(2014)\citenamefont {Bravyi},
  \citenamefont {Suchara},\ and\ \citenamefont {Vargo}}]{Bravyi2014MPSDecoder}%
  \BibitemOpen
  \bibfield  {author} {\bibinfo {author} {\bibfnamefont {S.}~\bibnamefont
  {Bravyi}}, \bibinfo {author} {\bibfnamefont {M.}~\bibnamefont {Suchara}},\
  and\ \bibinfo {author} {\bibfnamefont {A.}~\bibnamefont {Vargo}},\ }\bibfield
   {title} {\bibinfo {title} {Efficient algorithms for maximum likelihood
  decoding in the surface code},\ }\href
  {https://doi.org/10.1103/PhysRevA.90.032326} {\bibfield  {journal} {\bibinfo
  {journal} {Phys. Rev. A}\ }\textbf {\bibinfo {volume} {90}},\ \bibinfo
  {pages} {032326} (\bibinfo {year} {2014})}\BibitemShut {NoStop}%
\bibitem [{\citenamefont {Chubb}(2021)}]{Chubb2021}%
  \BibitemOpen
  \bibfield  {author} {\bibinfo {author} {\bibfnamefont {C.~T.}\ \bibnamefont
  {Chubb}},\ }\href@noop {} {\bibinfo {title} {General tensor network decoding
  of {2D} {Pauli} codes}} (\bibinfo {year} {2021}),\ \Eprint
  {https://arxiv.org/abs/2101.04125} {arXiv:2101.04125 [quant-ph]} \BibitemShut
  {NoStop}%
\bibitem [{\citenamefont {Midha}\ and\ \citenamefont
  {Abanin}(2026)}]{midha2026localautonomousinferencemachines}%
  \BibitemOpen
  \bibfield  {author} {\bibinfo {author} {\bibfnamefont {S.}~\bibnamefont
  {Midha}}\ and\ \bibinfo {author} {\bibfnamefont {D.~A.}\ \bibnamefont
  {Abanin}},\ }\href {https://arxiv.org/abs/2609.38139} {\bibinfo {title}
  {Local autonomous inference machines for quantum ldpc codes}} (\bibinfo
  {year} {2026}),\ \Eprint {https://arxiv.org/abs/2609.38139} {arXiv:2609.38139
  [quant-ph]} \BibitemShut {NoStop}%
\end{thebibliography}%

\end{document}